\documentclass[11pt, fleqn, a4paper]{article}

\usepackage{amsmath}
\usepackage{enumitem}
\usepackage{amssymb}
\usepackage{amsfonts}
\usepackage{xparse}

\usepackage{amsthm}
\usepackage{thmtools}
\usepackage{thm-restate}

\input{input/fonts.tex}
\usepackage{dsfont}

\usepackage{xifthen}
\usepackage{textcomp}
\usepackage{algorithm}
\usepackage{authblk}
\usepackage[noend]{algpseudocode}
\usepackage{mathtools}
\usepackage{xspace}
\usepackage{xargs}
\usepackage[usenames, dvipsnames, svgnames, table]{xcolor}
\usepackage[margin = 2cm, includefoot, footskip = 30pt]{geometry}
\usepackage{faktor}
\let\lang\undefined

\usepackage[classfont = bold]{complexity}

\usepackage{upgreek}
\usepackage{tikz}
\usepackage{caption}
\usepackage{tabularx}
\usepackage{enumitem}
\usepackage{bussproofs}
\usepackage{todonotes}
\usepackage{tcolorbox}
\usepackage{etoolbox}
\usepackage{xargs}
\usepackage{xparse}
\usepackage{subfig}
\usepackage[subfigure]{tocloft}
\usepackage[style = alphabetic, maxbibnames = 99, backend = biber]{biblatex}
\usepackage{lineno}

\usetikzlibrary{
    babel,
    arrows,
	calc,
	patterns,
	intersections,
    backgrounds,
    trees,
    mindmap,
    fadings,
	decorations.pathreplacing,
	decorations.pathmorphing,
	decorations.text,
	decorations.markings,
    scopes,
	shapes,
    snakes,
    shapes,
	positioning,
    arrows.meta,
    patterns,
    patterns.meta,
    angles,
    quotes,
    math
}

\tcbuselibrary{skins, many, theorems}

\newcommand{\alg}[1]{\mathrm{#1}}

\newcommand{\roBP}[1][]{
    \ifthenelse{\isempty{#1}}{%
        1\text{-}\alg{BP}%
    }{%
        (1, +{#1})\text{-}\alg{BP}%
    }%
}

\newcommand{\neig}{\mathrm{N}}

\newcommand{\commentt}[1]{}

\newlang{\Circuit}{\lang{Circuit}}
\newlang{\EQ}{\lang{EQ}}
\newlang{\GT}{\lang{GT}}
\newlang{\Parity}{\lang{Parity}}
\newlang{\BPRG}{\lang{PRG}}
\newlang{\PHP}{\lang{PHP}}
\newlang{\GPHP}{\lang{G\text{-}PHP}}
\newlang{\GFPHP}{\lang{G\text{-}FPHP}}
\newlang{\GNI}{\lang{GNI}}
\newlang{\MAJ}{\lang{MAJ}}
\newlang{\TS}{\lang{TS}}
\newlang{\Flow}{\lang{Flow}}
\newlang{\Search}{\lang{Search}}
\newlang{\msize}{\lang{MSize}}
\renewlang{\deg}{\lang{deg}}

\newcommand{\Img}{\mathop{\mathrm{Im}}}

\DeclareMathOperator*{\Exp}{\mathbb{E}}

\newcommand{\size}[1]{\mathrm{size}}

\newcommand{\set}[2][ ]{\{#2 \ifthenelse{\equal{#1}{ }}{ }{~|~#1}\}}

\newcommand{\deftext}[1]{\textbf{#1}}

\NewDocumentCommand{\DHam}{O{}O{}}{
    \ifthenelse{\isempty{#1}}{\lang{dSC}^{#2}}{\lang{#1}\text{-}\lang{dSC}^{#2}}
}
\NewDocumentCommand{\IHam}{O{}O{}}{
    \ifthenelse{\isempty{#1}}{\lang{iSC}^{#2}}{\lang{#1}\text{-}\lang{iSC}^{#2}}
}
\NewDocumentCommand{\THam}{O{}O{}}{
    \ifthenelse{\isempty{#1}}{\lang{tsSC}^{#2}}{\lang{#1}\text{-}\lang{tsSC}^{#2}}
}

\newcommand{\dir}{D}
\newcommand{\inv}{I}
\newcommand{\map}{\varphi}
\newcommand{\mapinv}{\varphi^{-1}}
\newcommand{\numb}{\mathrm{Z}}

\NewDocumentCommand{\surp}{O{D}}{R_{\scriptscriptstyle #1}}
\newcommand{\ERd}{\mathrm{G}}

\NewDocumentCommand{\Mdist}{O{m}}{\overset{\to}{\mathrm{d}}_{#1}}
\NewDocumentCommand{\Mundist}{O{m}}{\mathrm{d}_{#1}}

\newcommand{\newauthor}[3]{
    \newcounter{#1comment}
    \setcounter{#1comment}{1}
    \expandafter\newcommand\csname #1comment\endcsname[1]{%
            \par\noindent
            \todo[inline, size = \small, backgroundcolor = {#3}, caption = {}]{
                \arabic{#1comment}:
                {##1} --~\textbf{#2}
            }
            \addtocounter{#1comment}{1}
    }
    \expandafter\newcommand\csname #1changed\endcsname[1]{%
        \ifdraft
            \colorbox{#3}{
                ##1
            }%
        \else
            ##1%
        \fi
    }
}

\definecolor{Orange}{RGB}{255, 140, 0}

\usepackage[framemethod = tikz]{mdframed}

\mdfdefinestyle{mdthm}{
    linewidth = 1,
    innertopmargin = 1pt,
    innerbottommargin = 6pt,
    innerleftmargin = 6pt,
    innerrightmargin = 6pt,
    roundcorner = 1pt
}

\declaretheoremstyle[
    spaceabove = \parsep,
    spacebelow = \parsep,
    headfont = {\bf\color{Navy!90!black}},
    bodyfont = \normalfont,
    notefont = \normalfont,
    notebraces = {(}{)},
    postheadspace = 0.5em,
    mdframed = {
        style = mdthm,
        linecolor = Navy!80!black,
        backgroundcolor = Navy!4
    }]{thmstyle}

\declaretheoremstyle[
    spaceabove = \parsep,
    spacebelow = \parsep,
    headfont = {\bf\color{DarkGreen!90!black}},
    bodyfont = \normalfont,
    notefont = \normalfont,
    notebraces = {(}{)},
    postheadspace = 0.5em,
    mdframed = {
        style = mdthm,
        linecolor = DarkGreen!80!black,
        backgroundcolor = DarkGreen!4
    }]{defstyle}

\declaretheorem[
    name = Theorem,
    parent = section,
    style = thmstyle
    ]{theorem}
    
\declaretheorem[
    name = Lemma,
    sibling = theorem,
    style = thmstyle
    ]{lemma}

\declaretheorem[
    name = Corollary,
    sibling = theorem,
    style = thmstyle
    ]{corollary}

\declaretheorem[
    name = Proposition,
    sibling = theorem,
    style = thmstyle
    ]{proposition}

\declaretheorem[
    name = Claim,
    sibling = theorem,
    style = thmstyle
    ]{claim}

\declaretheorem[
    name = Fact,
    sibling = theorem,
    style = thmstyle
    ]{fact}

\declaretheorem[
    name = Problem,
    sibling = theorem,
    style = thmstyle
    ]{problem}

\declaretheorem[
    name = Definition,
    sibling = theorem,
    style = defstyle
    ]{definition}

\declaretheorem[
    name = Theorem,
    numbered = no,
    style = thmstyle
]{theorem*}

\declaretheorem[
    name = Claim,
    numbered = no,
    style = thmstyle
]{claim*}
\tikzset{
    >=latex,
    graph-vert/.style 2 args = {
        draw,
        color = #1!70!black,
        circle,
        thick,
        inner sep = 0pt,
        minimum size = #2,
        fill = #1!50,
        fill opacity = 0.5
    },
    graph-vert/.default = {RoyalBlue}{0.15cm},
    good-path/.style = {
        VioletRed,
        thick,
        decorate,
        decoration = {snake, segment length = 1mm, amplitude = 0.3mm}
    },
    triangle/.style 2 args = {
        #1!70!black,
        fill = #1!30,
        fill opacity = #2
    },
    universe-rect/.pic = {
        \fill[black!10, rounded corners = 3pt] (-0.1, 0.1) rectangle (#1 + 0.1, -#1 - 0.1);
        \fill[white] (0, 0) rectangle (#1, -#1);
        \draw[step = 0.2, black!10] (0, 0) grid (#1, -#1);
        \draw[thick] (-0, 0) rectangle (#1, -#1);
    },
    pics/af-tree/.style n args = {2}{
    code = {
        \def\h{1.55}
        \node[graph-vert = {RoyalBlue}{#2}] (#1) at (0, 0) {};
        
        \foreach \i in {1, 2}{
            \path (#1) -- ++({-4.5 * (\i - 1.5)}, -\h)
                node[graph-vert = {RoyalBlue}{#2}] (#1\i) {};
        }

        \foreach \i in {1, 2}{
            \foreach \j in {1, 2}{
                \path (#1\i) -- ++({-2 * (\j - 1.5)}, -\h)
                    node[graph-vert = {RoyalBlue}{#2}] (#1\i\j) {};
            }
        }

        \foreach \i in {1, 2}{
            \foreach \j in {1, 2}{
                \foreach \k in {1, 2}{
                    \ifnum\i\j\k=111
                    \else
                        \path (#1\i\j) -- ++({-1.2 * (\k - 1.5)}, -\h)
                            node[graph-vert = {RoyalBlue}{#2}] (#1\i\j\k) {};
                    \fi
                }
            }
        }
    }
},
    vert/.style = {
        draw,
        thick,
        rectangle,
        rounded corners = 2pt,
    },
    semisim/.style = {
        ->,
        blue,
        dashed,
        decorate,
        decoration = {
            snake,
            amplitude = 0.5,
            segment length = 2
        }
    }
}

\usepackage{tocloft}
\usepackage[nottoc]{tocbibind} 

\hypersetup{
	colorlinks=true,
	urlcolor=MidnightBlue,
	linkcolor=MidnightBlue,
	citecolor=MidnightBlue,
	unicode
}

\begin{document}

    \begin{center}
        {\huge 
        Resolution Proofs of Hamiltonian-type Problems in Expanders
        } \\[1cm]
        \large

        \setlength\tabcolsep{1.2em}
        \begin{tabular}{ccc}
          Alexander Shekhovtsov
            & Dmitry Sokolov
            & Georgii Zakharov \\
            \small\slshape Columbia University
            & \small\slshape Universit{\'{e}} de Montr{\'{e}}al
            & \small\slshape University of Oxford
        \end{tabular}
    \end{center}

    \begin{abstract}
        We prove that resolution requires size $2^{n / \polylog(n)}$  to refute both the existence of a cycle of length $n
+ 1$ in expander graphs with $n$ vertices and the existence of a cycle of even length $n$ in unbalanced bipartite expander graphs with $n$ vertices. Our technique for proving this lower bound requires a new tool for
graph embeddings. We generalise the Friedman--Pippenger embedding technique with rollbacks from recent paper
of  Dragani{\'{c}}, Krivelevich, and Nenadov \cite{DKN21} (based on results of Friedman and Pippenger
\cite{FriPipP87}, and Aggarwal et al. \cite{ABCRSS96}) and we equip it with additional operation: add any
specified vertex to the image of the embedding. 
    \end{abstract}


    \setlength{\cftbeforesecskip}{0pt}
    \renewcommand\cftsecfont{\mdseries}
    \renewcommand{\cftsecpagefont}{\normalfont}
    \renewcommand{\cftsecleader}{\cftdotfill{\cftdotsep}}
    \setcounter{tocdepth}{3}
    {
        \hypersetup{
            colorlinks = true,
            linkcolor = VioletRed!60!black
        }
        \tableofcontents
    }

    \newpage

    \section{Introduction}
Consider a computational \deftext{Cycle} problem: for a given graph $G$ on $n$ vertices and a positive
integer $m$ output \textsc{Yes} if there is a simple cycle of length $m$ in $G$ and \textsc{No}
otherwise. For $m \coloneqq n$ the problem is equivalent to checking the existence of a Hamiltonian
cycle in $G$ which is one of the classical problems of both combinatorics \cite{Posa76} and computer
science, as it is one of the famous $\NP$-complete problems \cite{Karp72}. We study the following closely
related problem: for a given graph can one \emph{efficiently} certify that there is no simple cycle of
length $m$? We address this problem from the proof complexity point of view. Namely, we introduce three
natural encodings (see~Section~\ref{sec:intro-formula} and~Section~\ref{sec:path-formula}) of an unsatisfiable
formula that states:
\emph{In a given graph $G$ on $n$ vertices there is a simple cycle of length $m$}. As a main result of
this paper we show the following lower bound for the most powerful version of the encodings.

\begin{theorem}[Informal]
\label{th:main-res-informal}
    Let $G$ be an $n$-vertex graph and $m \geq 2$ be an integer defined as follows:
    \begin{itemize}
        \item $G$ is a strong enough \emph{expander}\footnotemark ~graph and $m = n+1$, or
        \item $G$ is a strong enough \emph{unbalanced}\footnotemark ~bipartite expander graph and $m = n$ is even.
    \end{itemize}
    Then, every
    resolution proof of the fact that there is no simple cycle of length $m$ in $G$ has size at least 
    $2^{n / \log^{O(1)}(n)}$.
\end{theorem}
\footnotetext{In particular, this strong expansion condition is satisfied by certain families of
    constant-degree expanders.}
\footnotetext{Unbalanced means that the parts of $G$ have unequal sizes.}

Note that there is no simple cycle of length $n + 1$ in an $n$-vertex graph, and there is no simple cycle of length $n$ in an unbalanced bipartite graph with even number of vertices because the sizes of the parts of $G$ differ by at least $2$. Thus, both of the formulas from~\autoref{th:main-res-informal} are unsatisfiable. Note that it is important that the number of vertices is even in the bipartite case. If the number of vertices is odd, then an easy parity check shows that there is a polynomially-sized resolution refutation of the existence of a Hamiltonian cycle. We also remark that Theorem~\ref{th:main-res-informal} holds if we replace cycles with paths because a formula encoding a path has strictly less axioms than a formula encoding a cycle, and, hence, it is harder to refute it. Note that the case of Hamiltonian paths differs from the case of Hamiltonian cycles when the number of vertices in the bipartite graph is odd. Namely, one can adapt our technique to prove the same lower bound on the size of a resolution refutation of the Hamiltonian path for odd $n$. 


Expanders are classical objects of graph theory and will be defined formally in~Section~\ref{sec:prelim}. Our result also holds for some Erd{\H{o}}s--R{\'{e}}nyi random graphs. We formalize~\autoref{th:main-res-informal} below after introducing the encoding for the existence of a
cycle formula that we consider in this work.

The usage of $\mathrm{SAT}$-solvers (generic algorithms for an $\NP$-complete problem) is one of the
natural approaches for attacking the Cycle problem and was studied in practice, for example, in
\cite{Zhou24}. Our result gives an exponential lower bound on the running time for the algorithms based
on the resolution proof system, such as $\mathrm{CDCL}$ solvers \cite{SAT-book-BN21}.

The proof of the main~\autoref{th:main-res-informal} is based on Friedman--Pippenger embedding
technique with rollbacks from~\cite{DKN21}. We further develop the embedding technique: roughly, we
introduce an additional operation that adds any chosen vertex to the image of the embedding. This
technique might be of independent interest and will be described in more details in~Section~\ref{sec:graph-framework}. 

In~Section~\ref{sec:intro-formula}, we present the intuition behind our Boolean formula encoding of the
Cycle problem. In~Section~\ref{sec:motivation-comp-comb}, we motivate the study of resolution lower bounds
for these formulas and discuss the combinatorial significance of our graph embedding techniques. We give
an outline of the proof of the~Section~\ref{th:main-res-informal} in~Section~\ref{sec:proofoutline}. We
conclude the introduction by highlighting open problems in~Section~\ref{sec:openproblems} and outlining
the organization of the rest of the paper in~Section~\ref{sec:organisation}. 


\subsection{Cycle as Formulas}
\label{sec:intro-formula}


To encode the {\deftext{Cycle}} problem, we start with a graph $G \coloneqq (V, E)$ and a set of
positions $M \coloneqq [m]$, {where $m \geq 2$}. Since we consider the cycle problem, we say that two positions $i, j \in M$ are adjacent if and only if $|i - j| = 1$ or $\{i,j\}=\{1, m\}$. For each vertex $v \in V$ we introduce a pointer that points to some element
of $M$. Similarly, for each $i \in M$ we introduce a pointer to some element of $V$. The {\deftext{Cycle}} formula states that these pointers define an enumeration of 
the vertices that forms a simple cycle. More precisely, 
\begin{itemize}
    \item \emph{pointer consistency}: a vertex $v \in V$ points to a position $i \in M$ if and only if the 
        position $i$ points back to $v$;
    \item \emph{graph consistency}: if two vertices $u, v \in V$ point to adjacent positions $i, i + 1 \in M$ or $1, m \in M$,
        then the edge $(u, v)$ lies in $E$.
\end{itemize}



In a partial assignment, pointers are defined only for a subset of vertices and positions, while the remaining vertices and positions have unassigned pointers. It is convenient to think about partial assignments in terms of graph embeddings. Whenever a partial assignment
satisfies pointer consistency, we can construct an auxiliary graph $F \coloneqq (V_F, E_F)$ where: 
\begin{itemize}
    \item there is a bijection $\numb$ between vertices $v_i \in V_F$ and positions $i \in M$ that
        currently have an assigned pointer;
    \item an edge $(v_{i}, v_{j}) \in E_{F}$ exists if and only if their corresponding positions are adjacent,
        namely $|i - j| = 1$ or $\{i, j\} = \{1, m\}$.
\end{itemize}

The partial assignment naturally defines an embedding $\varphi\colon F \hookrightarrow G$. This embedding
is formed by mapping $\map(v_{i}) \coloneqq u$ if and only if position $i$ points to vertex $u$. 

\begin{figure}[h]
    \centering
    \begin{tikzpicture}
    \def\b{5}
    \def\h{3}
    
    \begin{scope}[yshift=3cm]
        \draw[thick, xscale = 0.9, yscale = 0.5, shift = {(-0.75, 0)}]
            plot[smooth, tension = 0.7]
            coordinates {
                (-3.5, 0.5) (-3, 2.5) (-1, 3.5) (1.5, 3)
                (4, 3.5) (5, 2.5) (5, 0.5) (2.5, -2)
                (0, -0.5) (-3, -2) (-3.5, 0.5)
            };
        \node at (-3, 1) {$G$};

        \node[graph-vert] (a1) at (-3, 0) {};
        \node[graph-vert] (a2) at (-2, 0.7) {};
        \node[graph-vert] (a3) at (-1.2, 0.3) {};

        \node[graph-vert] (a4) at (2.6, 0.8) {};
        \node[graph-vert] (a5) at (1.8, 0.3) {};

        \node[graph-vert] (a6) at (0.4, 0.2) {};

        \draw[thick, RoyalBlue] (a1) -- (a2);
        \draw[thick, RoyalBlue] (a2) -- (a3);
        \draw[thick, RoyalBlue] (a4) -- (a5);

        \draw[thick, dashed, RoyalBlue, path fading = north]
           (a1) -- ++(-0.6, 0.6);
        \draw[thick, dashed, RoyalBlue, path fading = north]
           (a3) -- ++(-0.4, 0.6);
        \draw[thick, dashed, RoyalBlue, path fading = north]
           (a3) -- ++(0.2, 0.6);
           
        \draw[thick, dashed, RoyalBlue, path fading = north]
           (a4) -- ++(-0.4, 0.6);
        \draw[thick, dashed, RoyalBlue, path fading = south]
           (a4) -- ++(0.6, -0.4);

        \draw[thick, dashed, RoyalBlue, path fading = north]
           (a5) -- ++(-0.5, 0.5);
        \draw[thick, dashed, RoyalBlue, path fading = south]
           (a5) -- ++(-0.4, -0.6);

        \draw[thick, dashed, RoyalBlue, path fading = north]
           (a6) -- ++(-0.3, 0.7);
    \end{scope}

    \node[graph-vert = {ForestGreen}{0.15cm}] (f1) at (-3.75, 0) {};
    \node[graph-vert = {ForestGreen}{0.15cm}] (f2) at (-3.25, 0) {};
    \node[graph-vert = {ForestGreen}{0.15cm}] (f3) at (-2.75, 0) {};

    \node[graph-vert = {ForestGreen}{0.15cm}] (f4) at (3.25, 0) {};
    \node[graph-vert = {ForestGreen}{0.15cm}] (f5) at (2.75, 0) {};

    \node[graph-vert = {ForestGreen}{0.15cm}] (f6) at (0.25, 0) {};

    \draw[thick, ForestGreen] (f1) -- (f2);
    \draw[thick, ForestGreen] (f2) -- (f3);
    \draw[thick, ForestGreen] (f4) -- (f5);

    \path (-\b - 0.4, 0) node {$F$};

    \node[below=4pt] at (-\b - 0.4, 0) {$M$};

    \node[below=4pt] at (f1) {$2$};
    \node[below=4pt] at (f2) {$3$};
    \node[below=4pt] at (f3) {$4$};
    
    \node[below=4pt] at (f6) {$13$};
    
    \node[below=4pt] at (f5) {$20$};
    \node[below=4pt] at (f4) {$21$};

    \foreach \i in {1, 2, ..., 6}{
        \draw[
            VioletRed,
            thick,
            decorate,
            decoration = {snake, segment length = 3mm, amplitude = 0.1mm},
            <->] (f\i) -- (a\i);
    }

\end{tikzpicture}
    \caption{The image depicts the partial assignment of pointers. The injection $\varphi$: $V_F \to V_G$ preserves edges, while the injection $Z : V_F \to M$ maps neighbouring vertices to adjacent positions. This naturally defines a partial assignment $\varphi \circ Z^{-1}$ that maps adjacent positions to neighbouring vertices in $G$. The graph $F$ is a union of disjoint paths.}
    \label{fig:intro-formula}
\end{figure}
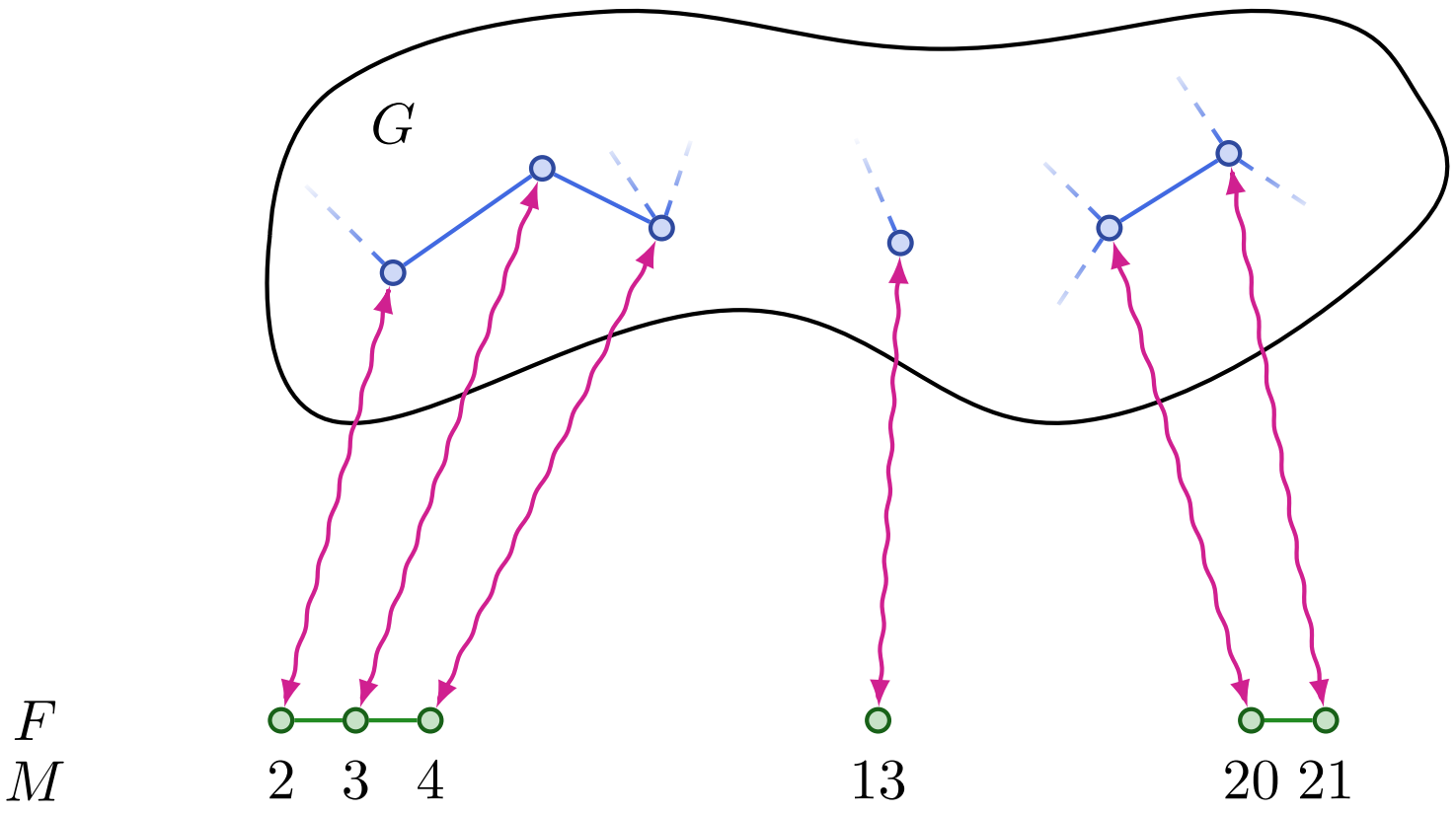

We define $\THam[G][m]$ to be the {\deftext{Cycle}} formula described above, in which pointers are encoded
in a binary form. In total, there are $n \cdot \lceil \log_2 m \rceil + m \cdot \lceil \log_2 n \rceil$ Boolean variables in $\THam[G][m]$, where $n$ is the number of vertices in the graph $G$. {We omit $G$ and $m$ from $\THam[G][m]$ if they are clear from the context.}

For $r, c>0$, we call $G$ an {\it $(r, c)$-vertex expander} iff for any subset of vertices $X \subseteq V_G$ of size at
most $r$, the size of the exterior neighbourhood of $X$ in $G$ is at least
$c \cdot |X|$. Now, we are
ready to formalise the first statement of~\autoref{th:main-res-informal}.

\begin{restatable}[Formalization of~\autoref{th:main-res-informal}]{theorem}{largepathexpander}
    \label{th:main-res-lower-bound}
    Let $G \coloneqq (V, E)$ be a $(10^{-4} \cdot n, 3 \cdot 10^{3})$-vertex expander. Moreover, suppose that
    there is an edge between any two subsets of vertices of size at least $10^{-5} \cdot n$. Then,
    every resolution {refutation} of $\THam[][n + 1]$ has size $2^{\Omega(n / \log^5 n)}$. 
\end{restatable}

Note that every strong enough expander admits a Hamiltonian cycle as shown by the work of
\cite{DMMPS24}. Therefore, for such expanders, the formula $\THam[][m]$ is satisfiable for $m = 
n$. Consequently, in~\autoref{th:main-res-lower-bound} we consider $m = n+1$, thus making $\THam[][m]$ formula
unsatisfiable and ensuring the existence of a refutation.

One can easily verify that our encoding of $\THam[][n + 1]$ (given in Section~\ref{sec:formulas-proofs}) contains the encoding of the Binary Pigeonhole Principle as a subset. So, in particular,~\autoref{th:main-res-lower-bound} re-proves an exponential lower bound on the resolution refutation of the Binary Pigeonhole Principle, which {follows from the results of the} classical paper~\cite{BW01}.

Recall that a $\Delta$-regular graph $G$ is called $\alpha$-algebraic expander if its second {largest absolute} eigenvalue is at most $\alpha
\cdot \Delta$. \autoref{th:main-res-lower-bound} can be applied to several classical families of graphs as given by the following corollary.

\begin{corollary}
    Every resolution proof of $\THam[G][n+1]$ has size $2^{\Omega(n / \log^5 n)}$ for the following families of graphs $G$:
    \begin{itemize}
        \item $10^{-6}$-algebraic expanders;
        \item $G \sim G(n, \frac{C\ln n}{n})$ whp, where $C>0$ is large;
        \item uniformly random $C$-regular graphs whp, where $C>0$ is large integer and $Cn$ is even.
    \end{itemize}
     
\end{corollary}
 
This corollary 
will be shown in \autoref{lm:alg-to-comb-expansion}, \autoref{lm:random-to-comb-expansion}, and \autoref{lm:random-regular-expansion} in~\autoref{sec:expander-graphs}.


We now formalise the second statement of~\autoref{th:main-res-informal}: there is an exponential lower bound on the size of the resolution refutation of {the existence of a} Hamiltonian cycle in every strong enough unbalanced bipartite expander {with even number of vertices}. {Note that since the graph is unbalanced, and the number of vertices is even, there is no Hamiltonian cycle.}
\begin{theorem}
    \label{th:ham-path-bipartie-res-lower-bound}
    Let $n$ be even. Let $G \coloneqq (V, E)$ be an unbalanced bipartite $(10^{-4} \cdot n, 3 \cdot 10^{3})$-vertex expander on $n$ vertices. Moreover, suppose that there is an edge between any subsets $X, Y \subseteq V(G)$ that lie in different parts of $G$ and have size at least $10^{-5} \cdot n$. Then,
    every resolution refutation of $\THam[][n]$ has size at least $2^{\Omega(n / \log^5 n)}$.
\end{theorem}

The proof of~\autoref{th:ham-path-bipartie-res-lower-bound} will be adapted from the proof of~\autoref{th:main-res-lower-bound}. In~\autoref{th:ham-path-bipartie-res-lower-bound}, the requirement of $n$ being even is crucial. Indeed, for odd $n$ and for every bipartite graph $G$ on $n$ vertices, the size of the resolution refutation of $\THam[G][n]$ is polynomial --- that will be shown in Corollary~\ref{cor:oddpolysize}.

Theorem~\ref{th:ham-path-bipartie-res-lower-bound} can be applied to achieve lower bounds for the following families of graphs.

\begin{corollary}
    The formula $\THam[G][n]$ is unsatisfiable and all its resolution refutations have size $2^{\Omega(n / \log^5 n)}$ for the following families of graphs $G$:
    \begin{itemize}
        \item $(\Delta_1, \Delta_2)$-biregular unbalanced bipartite graphs on $n$ vertices with second largest eigenvalue at most $10^{-6} \cdot \sqrt{\Delta_1 \Delta_2}$, with each part having size at least $\frac13 n$, and with even $n$;
        \item $G \sim G(\delta n, (1 - \delta)n,  \frac{C\ln n}{n})$ whp, where $C>0$ is large, $\delta \in [\frac13, \frac23] \setminus \{\frac12\}$, and $n$ is even.
    \end{itemize}
\end{corollary}

The corollary is proved in Lemma~\ref{lem:bipcalc} and \autoref{lm:random-to-comb-expansion-bipartite}. We construct examples of bipartite graphs from the first item in Theorem~\ref{thm:example} and Theorem~\ref{thm:blowup}.

\subsection{Related Work}

In \cite{1925663}, the author also studies proof complexity of Hamiltonian cycle problem. The author considers several encodings of the cycle formula that are similar to our encodings in the following sense: there are axioms that allow us to obtain both the position of a given vertex, and the vertex on a given position. We, however, consider encodings in binary form, while in \cite{1925663} the author considers unary encodings. The author studies two families of graphs: a complete graph on $n - 1$ vertices plus an additional isolated vertex $K_n^*$, and a union of two complete graphs on $n/2$ vertices $G_{n/2, n/2}$. The author observes that some encoding of $K_n^*$ is equivalent to a pigeonhole principle (Theorem $11.2.1$), yielding an exponential lower bound on the size of the refutation due to \cite{BT88}. Note that both graphs $K_n^*$ and $G_{n/2, n/2}$ are disconnected and, in our binary case, by Corollary~\ref{cor:discon} the formula $\THam$ admits a polynomial size resolution refutation for them. 


\subsection{Different Views on cycle Problem}
\label{sec:motivation-comp-comb}

\subsubsection{Computational Viewpoint}

There are two natural regimes for studying the hardness of cycle formulas: in the \emph{worst-case}
scenario the graph $G$ is chosen in order to maximize the complexity of $\THam[G][\textcolor{blue}{m}]$, and in the
\emph{average-case} scenario --- when the graph is randomly sampled from some natural distribution. Several
breakthrough results on the average-case hardness of graph properties have recently appeared in
the proof complexity literature: the existence of a clique \cite{ABRLNR21, RPR23}, graph colouring
\cite{RomLev24, CRNPR23}, matchings \cite{AusRis22, ArNe25}, etc. Our research is inspired by this line
of work. 


From an algorithmic perspective, let us consider the state-of-{the}-art algorithms for propositional
satisfiability, such as conflict-driven clause learning \cite{BayS97, MMZZM01} which are based on
resolution proof system \cite{SAT-book-BN21}.
Since a CDCL execution protocol acts as a resolution proof, the running time of these solvers on
$\THam[G][m]$ formulas is strictly lower bounded by their minimum resolution proof size. Therefore, our
exponential lower bound on the size of a resolution refutation of $\THam[G][{m}]$ implies exponential
running time for the solvers.

\subsubsection{Combinatorial Viewpoint}
\label{sec:combinatorial_viewpoint}

As a part of proving main theorem we study the existence of certain structures in expander
graphs. Finding structures in both expanders and random graphs $\ERd(n, p)$ has received an extensive
study. The study dates back to the classical work by P{\'{o}}sa \cite{Posa76}, where the authors show
that, for $p \ge \polylog(n) / n$, the random graph $\ERd(n, p)$ is Hamiltonian with high
probability. The bound was later improved to $p = (\ln n + \ln \ln n + \omega(1)) / n$ due to
\cite{Kor76, Bol84, KomSze83}. Additionally, the uniformly random $r$-regular graph is Hamiltonian with high
probability for every $r \in \{3, \ldots, n - 1\}$ \cite{CFR02, KSVW01}. 

Extending Hamiltonicity to strong enough expander graphs has received a lot of attention. P{\'{o}}sa
showed the existence of a path of linear length in every strong enough expander \cite{Posa76}. Later, for
every $D > 0$, Friedman and Pippenger proved the existence of every tree of linear size with degree
bounded by $D$ in every strong expander \cite{FriPipP87}. The ideas of P{\'{o}}sa, and
Friedman--Pippenger were successfully generalized and used to show many results in graph theory:
\begin{itemize}
    \item the existence of all linearly-sized trees of bounded degree in expanders \cite{FriPipP87};
    \item efficient online algorithm for matching \cite{ABCRSS96} (see also \cite{DelK08});
    \item existence of topological minors in regular graphs \cite{FKO09};
    \item vertex-disjoint paths between $\Omega(n / \log n)$ pairs of vertices \cite{DKN21};
    \item Hamiltonicity of expanders \cite{DMMPS24}, etc.
\end{itemize}

We propose a framework for maintaining online embeddings in expander graphs that extends the techniques
developed in~\cite{FriPipP87} and~\cite{DKN21}. The works of~\cite{FriPipP87} and~\cite{DKN21} developed
a framework which can maintain an embedding $\map\colon F \hookrightarrow G$ of a graph $F \coloneqq
(V_F, E_F)$ into an expander $G \coloneqq (V, E)$ and perform the following operations.
\begin{enumerate}
    \item Add a new isolated vertex to $F$ and extend $\map$ to it.
    \item Given $v \in V_F$ of small degree, extend $\map$ by attaching a leaf to $v$.
    \item Given a leaf $v \in V_F$, remove $v$ from $F$, contracting the embedding $\map$
        correspondingly.
    \item Given two vertices $v, u \in V_F$, whose images are connected by an edge $(\map(v), \map(u)) \in E_G$, add the
        edge $(v, u)$ to the graph $F$.
\end{enumerate}
It was shown in~\cite{DKN21} that applying these three operations in a specific sequence one can connect
two given vertices from $V_F$ of small degree by a logarithmic path. 

For our needs, these operations are not enough. Operation~$1$ and Operation~$2$ from~\cite{DKN21} allows us to extend the embedding $\map$. However, these operations might not guarantee that a specific vertex is added to the image of the embedding. Consequently, we develop the following operation that allows to add any specified vertex of $G$ to $\Img \map$. 

\begin{itemize}
    \item[5.] Given $v \in V$, find a graph $F' \supseteq F$ and an extension $\map'$ of
        $\map$ to $F'$ such that $v \in \Img \map'$. 
\end{itemize}

This operation is powerful as it allows us to associate \emph{any} given vertex of $G$ with some vertex of
$F$ but this power comes at a cost. Note that this operation may add additional vertices and edges to
$F$. That is unavoidable. Indeed, imagine a situation when one applies Operation~$5$ to some vertex $v
\in V$ and, then, to all neighbours of $v$. If no other edge or vertex is added to $F$, $F$ is a set
of vertices of degree $0$. However, Operation~$2$ cannot be applied to $v$ now, as it does not have any
neighbours outside of $\map(F)$.


In order to achieve Operation~5, we generalize the invariant from~\cite{DKN21}. Roughly,
between any two consecutive applications of Operation~$5$, there is a fixed large vertex subset $U
\subseteq V$ such that we can apply Operations~$1$,~$2$,~$3$ and~$4$ within $G|_{U}$ as usual. We believe that this
generalized invariant may be of independent interest for extending the framework of~\cite{DKN21} with
further novel operations.

We also develop an operation that allows us to delete from $F$ some vertices that are not necessarily leaves.

\begin{itemize}
    \item[6.] There is a set $S \subseteq V_F$, $|S| = \Omega(|V_F|)$, such that we can delete any small subset of $ S$ from $F$.
\end{itemize}


\subsection{Proof Outline}
\label{sec:proofoutline}

In this section we outline the proofs of~\autoref{th:main-res-lower-bound} and~\autoref{th:ham-path-bipartie-res-lower-bound}. 



To establish the size lower bound for $\THam$, we rely on the classical result of Ben-Sasson and
Wigderson~\cite{BW01}, which demonstrates that it suffices to prove a sufficiently strong lower bound on
the minimal resolution \emph{width}. Furthermore, establishing this width lower bound is equivalent up
to a logarithmic factor to devising a winning strategy for Delayer in a Prover--Delayer game where Prover is restricted to memory $w = O(n / \log^2 n)$ \cite{Pud00, AD08}. We briefly outline the rules
of this game below and defer a more detailed formalization to~Section~\ref{sec:prover--delayer}.

\paragraph{Prover--Delayer game for $\THam$.} There are two
players: Prover and Delayer. The game has a single integer parameter $w$, which is the size of Prover's
memory. Prover can store up to $w$ pointers $(v, i)$ in his memory, where $v \in V$ and $i \in M$ and can perform
the following two types of queries: 
\begin{enumerate}
    \item Specify a vertex $v \in V$ and query the position of $v$;
    \item Specify a position $i \in M$ and query the vertex with position $i$.
\end{enumerate}
Delayer replies to the first query with $i\in M$ and to the second query with $v \in V$. Then, the pointer $(v, i)$ is stored in Prover's memory.  Prover may forget previous answers and his memory size is limited
by $w$. Prover wins if his memory certifies a local violation of one of the constraints of
$\THam$ (i.e. either pointer {consistencies} or {graph consistencies} from~Section~\ref{sec:intro-formula}). Delayer wins if she can indefinitely answer Prover's queries without letting him win.

\paragraph{The Delayer's Winning Strategy via Graph Embeddings.}

First we consider the Prover-Delayer game on $G$ from~\autoref{th:main-res-lower-bound}. Delayer dynamically maintains an auxiliary graph $F$, an embedding $\map\colon F \hookrightarrow G$ and a labelling $\numb: V_F \to M$ that satisfy partial assignment consistency as given in~Section~\ref{sec:intro-formula}. Delayer uses $(F, \varphi, Z)$ to reply to Prover's queries. Namely, suppose that Prover makes Query~1 for $v \in V$ and suppose that there exists $h \in V_F$ satisfying $\map(h) = v$. Then Delayer simply replies $\numb(h)$ to the query. Similarly, if Prover makes Query~2 for $i \in M$ and there exists $h \in V_F$ satisfying $\numb(h) = i$, then Delayer replies $\map(h)$ to the query. In particular, Delayer maintains $\map$ and $\numb$ consistent with Prover's memory in the following sense: if $(v, i)$ is in Prover's memory, then there exists $h \in V_F$ satisfying $\map(h) = v$ and $\numb(h) = i$. As the game proceeds, Prover makes queries and
sometimes forgets pairs stored in his memory. During every query, in order to avoid any local constraints violations, Delayer updates her framework using Operations $1, 2, 3, 4, 5$, and $6$ defined in~Section~\ref{sec:combinatorial_viewpoint} in a way that is roughly described below.
\begin{itemize}
    \item Suppose that Prover makes Query~2 for $i \in M$. Then, with the help of Operations~$1, 2, 3,$ and~$4$, Delayer either adds an isolated vertex, or attaches a path of at most logarithmic length to $F$. Then, Delayer extends the labelling $\numb$ in a natural way, so that one of the added vertices $h$ satisfies $\numb(h) = i$. 

    \item Suppose Prover makes Query~1 for $v \in V$. In that case, Delayer will use our Operation~$5$, extending $\map$ in a way that captures $v \in \Img\varphi$. Extending the labelling $\numb$ will require a small additional work. 
    \item Prover can only remember $w$ pairs at a time. When the Prover forgets some pair $(v, i)$ freeing up {his} memory, Delayer no longer needs to enforce existence of a vertex $h \in V_F$ satisfying $\map(h) = v$ and $\numb(h) = i$. To prevent the graph $F$ from growing indefinitely, Delayer routinely applies Operation $6$ to safely delete ``forgotten'' vertices from $F$. This ensures the size of $F$ is small, which is compulsory for Operations $1 , 2 , 3 , 4, 5$ , and $6$ to be used in the future.
\end{itemize}

Lastly, consider Prover-Delayer game on $G$ from~\autoref{th:ham-path-bipartie-res-lower-bound}. We would like to apply the same strategy for Delayer as in the proof of~\autoref{th:main-res-lower-bound} described above. However, the graph $G$ satisfies a slightly weaker condition: there is an edge between two subsets of size at least $10^{-5} \cdot n$ only if they lie in different parts of $G$. To work with this weaker condition, we maintain an additional property throughout the game: for a vertex $h \in V_F$ the position $\numb(h)$ is an odd number iff $\map(h)$ lies in the first part of $G$. We will show that as long as this invariant holds, the sets, between which we need to find an edge, will be in different parts of $G$.

\subsection{Open Problems}
\label{sec:openproblems}


A possible direction for research is proving lower bounds against other proof systems. For example,
the lower bounds for the cycle and path formulas in algebraic proof systems are widely open. On the one 
hand, it may be interesting since these proof systems may capture algorithms for the Hamiltonian Cycle
problem based on algebraic reasoning. On the other hand, it seems that lower bounds on the algebraic
proofs of the considered formulas will require new techniques. As a formal open problem we leave a
question about a lower bound on the proof in Nullstellensatz proof system \cite{CEI96Groebner}.

\begin{problem}
    For graphs $G$ with no cycle of length $m$, what is the size and degree complexity of Nullstellensatz proofs of $\THam[G][m]$?
\end{problem}

\subsection{Organization of the Paper}
\label{sec:organisation}

The rest of this paper is organized as follows. In Section~\ref{sec:prelim} we present basic
notation. Section~\ref{sec:formulas-proofs} consists of several versions of formal encodings for our main
formulas that represent the existence of a cycle in a graph. Also in Section~\ref{sec:formulas-proofs} we
revisit the definition of the resolution proof system, and give a definition of Prover--Delayer games that
characterizes resolution proofs. In Section~\ref{sec:strategy-idea} we informally explain some ideas and
technical challenges that we need to solve for construction of Delayer's strategy. Section~\ref{sec:graph-framework} is devoted to the description of our extension of the Friedman--Pippenger framework with rollbacks. 
Using the methods from Section~\ref{sec:graph-framework-proofs}, we prove~\autoref{th:main-res-lower-bound} in Section~\ref{sec:proof-main-theorem}. Section~\ref{sec:graph-framework-proofs} is dedicated to the proofs of the results stated in Section~\ref{sec:graph-framework}. Section~\ref{sec:extended_theorem} is dedicated to the proof of Theorem~\ref{th:ham-path-bipartie-res-lower-bound}. In Section~\ref{sec:some-bounds} we explore classes of graphs for which our formulas admit efficient resolution refutations. 
    \section{Preliminaries}
\label{sec:prelim}

A \deftext{literal} over a Boolean variable $x$ is either the variable $x$ itself or its negation $\neg
x$. A \deftext{clause} is a disjunction of literals. A \deftext{CNF formula} is a conjunction of clauses. {For convenience, we also define CNF formulas by specifying several conjunctions or clauses, meaning that the resulting formula is the conjunction of all of them.}

We follow the standard notation from graph theory. Consider a graph $G \coloneqq (V, E)$. For $v \in V$
let $\neig(v)$ denote the neighbours of $v$ in $G$. For $X \subseteq V$ let $\Gamma_{G}(X) \coloneqq
\bigcup\limits_{v \in X}\neig(v)$ denote the neighbourhood of $X$ and  let $\neig_{G}(X) \coloneqq
\Gamma_G(X) \setminus X$ denote the external neighbourhood of $X$. Let $\deg_{G}(v)$ denote the degree of
a vertex $v$, i.e. the number of edges that are incident to $v$. We omit the index $G$ when it is clear from the
context. A \deftext{path-graph} is a graph that consists of paths, or equivalently, that is an acyclic
graph with maximum degree at most $2$.

Given subsets of vertices $A, B \subseteq V$, let $E(A, B) \coloneqq |\{(x, y) \in A \times B
\mid (x, y) \in E\}|$. Given graphs $F \coloneqq (V_F, E_F)$ and $G \coloneqq (V_G, E_G)$, we say that a
mapping $\map\colon V_F \to V_G$ is an \deftext{embedding} if it is injective and maps edges $F$ of to edges of
$G$, i.e.\ if $(u, v) \in E_F$ then $(\map(u), \map(v)) \in E_G$. We will also use notations $\map\colon F
\hookrightarrow G$, and, where the name of the embedding is not important, simply $F \hookrightarrow G$.

An \deftext{extension} of embedding $\map\colon F \hookrightarrow G$ on $F'$ where $F$ is a subgraph of
$F'$ is an embedding $\map'\colon F' \hookrightarrow G$ such that $\map'$ is an extension of $\map$ as a
function.

\begin{definition}
    We call a regular graph $G \coloneqq (V, E)$ an \deftext{$\alpha$-algebraic expander} if the second largest absolute normalized eigenvalue of its adjacency matrix is at most $\alpha$.
    
    We call a graph $G \coloneqq (V, E)$ an \deftext{$(r, c)$-expander} if for every subset $S
    \subseteq V$ of size at most $r$ we have $|\neig(S)| \ge c |S|$. 

    If $E(A, B) > 0$ for any two sets $A, B \subseteq V$ of size at least $\varepsilon |V|$, we say
    that $G$ is \deftext{$\varepsilon$-good}.
\end{definition}

Expanders are classical objects of graph theory and for further reading we refer to~\cite{HLW06}.

Let $\ERd(n, p)$ denote the Erd{\H{o}}s--R{\'{e}}nyi distribution on graphs on $n$ vertices where
each graph edge is sampled uniformly at random with probability $p$.

Let $F \coloneqq (V_F, E_F)$ be a path-graph and {$m \geq 2$} be an integer.  Let $\Mdist$ denote a \textbf{directed} distance on a cycle of length $m$, which can be defined as follows. {For $u, v \in [m]$, let $\operatorname{d^f}_m(u, v)$ be the number of steps required to reach $v$ from $u$ if we go in the forward direction: $u + 1, u + 2, \ldots$. (Note that after $m$ follows $1$.) Similarly, define $\operatorname{d^b}_m(u, v)$ as a number of steps required to reach $v$ from $u$ if we go in the backward direction: $u - 1, u - 2, \ldots.$ (After $1$ follows $m$). Define $\Mdist$ as follows}

$$
    \Mdist(u, v) \coloneqq
    \begin{cases}
      \operatorname{d^f}_m(u, v), & \text{ if } \operatorname{d^f}_m(u, v) \leq \operatorname{d^b}_m(u, v) \\
      -\operatorname{d^b}_m(u, v), &\text{ if } \operatorname{d^f}_m(u, v) > \operatorname{d^b}_m(u, v) 
    \end{cases}\,
$$

We define $\Mundist(u, v) := |\Mdist(u, v)|$ to be the undirected distance between $u$ and $v$. Notice that $\Mdist$ is not a metric function but $\Mundist$ is a metric function.

We call a map $\numb\colon V_F
\to [m]$ \deftext{labelling}. For integer $\ell>0$, we call labelling $\numb$ \deftext{$\ell$-proper} if the following holds:
\begin{itemize}
    \item $\numb$ is injective;
    \item $(u, v) \in E_F$ iff $\Mundist(Z(u), Z(v)) = 1$;
    \item if $u, v \in V_F$ belongs to different paths in $F$ then $\Mundist(u, v) \ge \ell$.
\end{itemize}

\section{Formulas and Proofs}
\label{sec:formulas-proofs}

In this section we extend and formalize the encodings of the {Cycle} problem from~Section~\ref{sec:intro-formula}. Also we
give a formal presentation of Prover--Delayer games.

\subsection{{Cycle} Formulas}
\label{sec:path-formula}

In this section, we define several encodings of \emph{{cycle} formulas}. We start by first expressing
it as a system of constraints.

Let $G \coloneqq (V, E)$ be a graph on $n$ vertices and $M \coloneqq [m]$ be a set of positions, {where $m \geq 2$}. We define two mappings $\dir\colon M \to V$ and $\inv\colon V \to M$. {For $i \in M$, define $\operatorname{next}(i)$ to be $i + 1$ if $i < m$ and $1$ if $i = m$.}

Given a mapping $\dir$ we define the following set of constraints, called axioms.
\begin{enumerate}[label=(A\arabic*), leftmargin = 5em, itemsep = 0pt, ref = {(A\arabic*)}]
    \item \label{item:dir-con-1} \emph{Edge consistency:} {$\{\dir(i), \dir(\operatorname{next}(i))\} \in E$}.
    \item \label{item:dir-con-2} \emph{Injectivity:} if $i \neq j$ then $\dir(i) \neq \dir(j)$.
\end{enumerate}

Given a mapping $\inv$ we define the following set of constraints, called axioms. 
\begin{enumerate}[label=(B\arabic*), leftmargin = 5em, itemsep = 0pt]
    \item \label{item:inv-con-1} \emph{Edge consistency:} {if $\inv(v) = i,$ $\inv(u) = \operatorname{next}(i)$ then
        $\{v, u\} \in E$.}
    \item \label{item:inv-con-2} \emph{Injectivity:} if $u \neq v$ then $\inv(u) \neq \inv(v)$.
\end{enumerate}

We also need a constraint ensuring $\dir$ and $\inv$ are consistent:

\begin{enumerate}[label=(C), leftmargin = 5em, itemsep = 0pt]
    \item \label{item:ts-cons} \emph{Agreement:} $\dir(i) = u$ iff $\inv(u) = i$.
\end{enumerate}

Let us translate the above axioms into a binary form. To encode the mapping $\dir$, we introduce binary variables $x_{i,j}$ for $i \in M, j \in [s]$, where $s = \lceil \log_2 |V| \rceil$. To encode the inverse mapping $\inv$, we introduce binary variables $y_{v,j}$ for $v \in V, j \in [t]$, where $t = \lceil \log_2 |M| \rceil$. Fix an arbitrary injections $\pi_M\colon M \to \{0, 1\}^t$ and $\pi_V\colon V \to \{0,
1\}^s$. 

Let us define formulas $\DHam[G][m]$ (direct encoding), $\IHam[G][m]$ (inverse encoding), and $\THam[G][m]$ (two-sided encoding). The formula $\DHam[G][m]$ will use variables $x$, the formula $\IHam[G][m]$ will use variables $y$, and $\THam[G][m]$ will use both. A formula is conjuction of disjunctions (clauses or axioms).  Let us describe which axioms included in each of three formulas. For $\alpha \in \{0, 1\}^s$ and an index $i \in M$, we abbreviate by $"x_i \neq \alpha"$ the disjunction $x_{i,1}^{\alpha_1} \lor \ldots \lor x_{i,s}^{\alpha_s}$, where $x_{i, j}^0 = x_{i, j}$ and $x^1_{i, j} = \neg x_{i, j}$. We use similar abbreviation for $y$ variables. For simplicity, we also abuse the notation and write $x_{m+1}$ for $x_1$.

\begin{enumerate}
    \item[0.] $\DHam[G][m]$ and $\THam[G][m]$ will include axioms that restrict the domain of $x$:\[
         \bigwedge_{i \in M} \bigwedge_{v \in (\{0, 1\}^s) \setminus \operatorname{Im} \pi_V} \left("x_i \neq v" \right).
    \]
    $\IHam[G][m]$ and $\THam[G][m]$ similarly will include axioms
    \[
         \bigwedge_{v \in V} \bigwedge_{i \in (\{0, 1\}^t) \setminus \operatorname{Im} \pi_M} \left("y_v \neq i" \right).
    \]
    \item[1.] $\DHam[G][m]$ and $\THam[G][m]$ have axioms that ensure edge consistency \ref{item:dir-con-1}:
        \[
            \bigwedge_{i=1}^{m} \bigwedge_{\{u,v\} \notin E} \left("x_i \neq \pi_V (u)" \right) \lor \left("x_{\operatorname{next}(i)} \neq \pi_V(v)" \right),
            \]
    
and injectivity \ref{item:dir-con-2}:
    \[
            \bigwedge_{i=1}^{m} \bigwedge_{j=i + 1}^{m} \bigwedge_{v \in \{0, 1\}^s} \left("x_i \neq v" \right) \lor \left("x_j \neq v" \right).
        \]
    \item[2.] Edge consistency axioms \ref{item:inv-con-1} for $\IHam[G][m], \THam[G][m]$ are
    \[
      \bigwedge_{i=1}^{m} \bigwedge_{\{u,v\} \notin E} \left("y_u \neq i" \right) \lor \left("y_v \neq \operatorname{next}(i)" \right).
        \]
    The injectivity \ref{item:inv-con-2} is ensured by axioms 
    \[
            \bigwedge_{u, v \in V, u \neq v}\bigwedge_{\alpha \in \{0, 1\}^t} \left("y_u \neq \alpha" \right) \lor \left("y_v \neq \alpha" \right).
        \]
    \item[3.] For $\THam[G][m]$, we also need axioms ensuring consistency between $x$ and $y$ variables \ref{item:ts-cons}:

        \[
            \bigwedge_{u \in V} \bigwedge_{i,j \in M, i \neq j} \left("x_i \neq \pi_V(u)" \right) \lor \left("y_u \neq \pi_M(j)" \right),
        \]
        \[
            \bigwedge_{i \in M} \bigwedge_{u, v \in V, u \neq v} \left("y_u \neq \pi_M(i)" \right) \lor \left("x_i \neq \pi_V(v)" \right).
        \]

\end{enumerate}

\subsection{Resolution Proofs and Prover--Delayer Games}
\label{sec:prover--delayer}

A \deftext{resolution refutation} $\pi$ of an unsatisfiable CNF formula~$\psi$, is a sequence of clauses: $\pi
\coloneqq (D_1, D_2, \dots, D_L)$ such that $D_{L} = \emptyset$ (a clause without any literal) and for
each $i \in [L]$ either $D_i$ is a clause from $\psi$ or there exist $j < i$ and $k < i$ such that $D_i$
is derived from $D_j$ and $D_k$ either by the \deftext{resolution rule}
$$
    \frac{A \lor x \hspace{1cm} B \lor \neg x}{A \lor B},
$$
where $D_j = A \lor x$, $D_k = B \lor \neg x$, and $D_i = A \lor B$, or by the \deftext{weakening rule}
$$
    \frac{D_j}{D_j \lor x},
$$
where $x$ is an arbitrary literal and $D_i = D_j \lor x$. We say that $L$ is the \deftext{size} of the
refutation.

Another useful measure is the \deftext{width}. A width of a clause is the number of literals in it. The
width of a CNF formula is the maximal width over all clauses in it, and the width of a resolution
refutation is also the maximal width over all clauses in it. The following seminal theorem shows that for our
purpose it is enough to show a sufficiently strong lower bound on the width of the resolution refutation.

\begin{theorem}[\cite{BW01}]
    \label{th:ben-sasson-wigderson}
    Let $\psi$ be a CNF formula on $n$ variables of width $w_0$. Let $w$ denote the minimum width of a resolution refutation of $\psi$. Then every resolution refutation of $\psi$ has size at least
    $2^{\Omega((w - w_0)^2 / n)}$. 
\end{theorem}

It is more convenient to think about the path formulas in terms of \deftext{index-width}. We define the
index-width of a clause over the variables of $\THam$ to be $w_{\dir} + w_{\inv}$, where $w_{\dir}$ is
the number of different positions $i$ such that some literal related to $\dir(i)$ is mentioned by the
clause, and $w_{\inv}$ is the number of different vertices $v$ such that some literal related to
$\inv(v)$ is mentioned by the clause.

The following Proposition shows the connection between the width and the index-width of the resolution
proofs. This connection is standard, and we refer the reader to the paper \cite{SBI-small-switching-04}.

\begin{proposition}
  \label{prop:index-width}
  If~$\THam$ (or $\DHam$, $\IHam$) admits an index-width-$w$ resolution refutation, then it admits a
  width-$O(\log n \cdot w)$ resolution {refutation} where $n$ is the number of vertices in the underlying graph
  of the considered formula. Also the index-width of a resolution refutation cannot exceed its width plus one.

\end{proposition}

Let $G$ be a graph on $n$ vertices and $m \in \{n, n + 1\}$. Recall that the width of the {formula $\THam[G][m]$} is $w_0 = O(\log n)$ and the number of Boolean variables in the encoding of $\THam[G][m]$ is $O(n \log n)$. Therefore, if we prove $\Omega(n/\log^2 n)$ lower bound on the index-width of a resolution refutation of $\THam[G][m]$, then \autoref{prop:index-width} and \autoref{th:ben-sasson-wigderson} imply an exponential lower bound on the size of a resolution refutation $2^{\Omega((w - w_0)^2/(n\log n))} = 2^{\Omega(n/\log^5 n)}$.

\paragraph{Game theoretic characterisation.}
For showing lower and upper bounds on the index-width of a proof we use the standard top-down language of \emph{Prover--Delayer games}~\cite{Pud00, AD08}. The minimal index width of a refutation is equivalent to the minimal amount of memory required for Prover to win the game. Let us start with a formal definition of the game.


The \deftext{Prover--Delayer game} for $\THam$ is played by two competing players, Prover and Delayer, and
proceeds in rounds. In each round, the state of the game is modelled by two partial mappings that are
represented by strings: $\rho_{\dir} \in (V \cup
\{*\})^{|M|}$ and $\rho_{\inv} \in (M \cup \{*\})^{|V|}$. In particular, the lengths of $\rho_D$ and $\rho_I$ are $|M|$ and $|V|$ respectively. At
the start of the game, $\rho_{\dir}\coloneqq *^{|M|}$ and $\rho_{\inv} \coloneqq *^{|V|}$. In each round,
Prover chooses one of the following four operations to happen.
\begin{itemize}
    \item \emph{Query a pointer $\dir$:} Prover specifies an index $i \in M$, and Delayer responds with
        a vertex $v \in V$. The state $\rho_{\dir}$ is updated by setting $\rho_{\dir}(i) \gets v$.
    \item \emph{Query a pointer $\inv$:} Prover specifies a vertex $v \in V$, and Delayer responds with
        a position $i \in M$. The state $\rho_{\inv}$ is updated by setting $\rho_{\inv}(v) \gets i$.
    \item \emph{Forget a pointer $\dir$:} Prover specifies an index $i \in M$ and we update $\rho_{\dir}(i)
        \gets *$.
    \item \emph{Forget a pointer $\inv$:} Prover specifies a vertex $v \in V$ and we update $\rho_{\inv}(v)
        \gets *$.
\end{itemize}
Note that Prover is allowed to requery pointers afresh if it was queried
and subsequently forgotten during past play. {However, Delayer may give a different response than he had given before.} The game ends when $\rho_{\dir}$ and $\rho_{\inv}$ falsify
some axiom of $\THam$: \ref{item:dir-con-1},
\ref{item:dir-con-2}, \ref{item:inv-con-1}, \ref{item:inv-con-2}, \ref{item:ts-cons}. Prover wins if he manages to end the game while keeping the memory size of $\rho_{\dir}$ and $\rho_{\inv}$ (number of
non-$*$ entries) at most $w$. If, otherwise, the game takes infinitely long then Delayer wins. Prover has a winning strategy with memory $w$ iff there exists a resolution
  refutation of $\THam$ of index-width $w$~\cite{Pud00, AD08}.

\paragraph{Special cases.}
The Prover--Delayer game for $\DHam$ is defined similarly to the game for $\THam$ with the following
difference. Partial mapping $\rho_I$ is removed and cannot be used to verify the condition of the end of
the game. Similarly, the Prover--Delayer game for $\IHam$ is the same as $\THam$ but with $\rho_D$
removed from the game.

\paragraph{Graph labellings.} For the formula $\THam$ wlog we assume that partial mappings $\rho_{\dir}$ and $\rho_{\inv}$ are
consistent, i.e.\ $\rho_{\dir}(i) = v$ iff $\rho_{\inv}(v) = i$, since otherwise it is a violation of
consistency constraints \ref{item:ts-cons} and Prover has already won. This observation allows us to \deftext{rephrase the game
    for $\THam$} in terms of graph labellings. Prover has a collection of pairs $T \subseteq V \times
M$. At the start of the game $T$ is empty. In each round, Prover chooses one of the following three operations to
happen.
\begin{itemize}
    \item \emph{Query a position:} Prover specifies an index $i \in M$, and Delayer responds with
        a vertex $v \in V$. The state $T$ is updated by setting $T \gets (v, i)$.
    \item \emph{Query a vertex:} Prover specifies a vertex $v \in V$, and Delayer responds with
        a position $i \in M$. The state $T$ is updated by setting $T \gets (v, i)$.
    \item \emph{Forget a pair:} Prover specifies a pair $(v, i) \in T$ and we remove this pair from $T$.
\end{itemize}

{Now, we proceed to potential strategies Prover can attempt to win the game.}

\section{Prover's Attacks and Delayer's Countermeasures}
\label{sec:strategy-idea}

In this section, we dive deeper into the main operations Delayer should be able to perform in order to win
the game. 
The section is organised as follows. First, we give overall rules Delayer follows. Lastly, we
give a list of items, each comprising: 
\begin{enumerate}
    \item a potential strategy for Prover,
    \item the Delayer’s intended response,
    \item an operation implementing that response, and
    \item additional properties Delayer maintains to carry out that response.
\end{enumerate}


Consider a graph $G \coloneqq (V, E)$ on $n$ vertices. Prover's memory $T$ of size $w$ consists
of at most $w$ pairs $(v, i) \in V \times M$. Delayer will maintain a path-graph $F \coloneqq (V_F, E_F)$ together
with labelling $\numb\colon V_F \to M$ and embedding $\map\colon F \hookrightarrow G$. Delayer keeps
these path-graph $F$, graph embedding $\map$, and labelling $\numb$ consistent with Prover's memory: if Prover’s memory
$T$ contains a pair $(v, i)$ then there exists a vertex $u \in V_F$ satisfying both $\numb(u) = i$ and $\map(u) = v$. Delayer answers Prover's queries in such a way that Prover's memory does not contradict any axioms of $\THam$.
Notice that Delayer is allowed to maintain vertices $v \in V_F$ that do not lie in Prover's memory $T$. In that case, the values of $\numb(v)$ and $\map(v)$ are not restricted by Prover and, hence, Delayer can choose any values to make her strategy work. In particular, the size of $F$ may be larger than the size of Prover's memory $w$.

Now we discuss some potential strategies for Prover and describe the modifications of the graph $F$, the
embedding $\map$, and the labeling $\numb$ that Delayer has to do in order to resist being caught in a local violation.

\begin{figure}[hbt]
\vspace{1em}
    \centering
    \subfloat[As $v$ has position $i$, no vertex can be assigned position $i + 1$;]{
        \begin{tikzpicture}
    \node[graph-vert = {VioletRed}{0.09cm}] (f0) at (0, 0) {};
    \foreach \p [count = \i] in {(-0.2, 1), (-1, 0.2), (-0.6, -0.5), (0.4, -0.7), (0.6, 0.1),
        (0.6, 0.7)}{
        \node[graph-vert = {black}{0.09cm}] (f\i) at \p {};
    }
    \node (f7) at (0.7, 1.5) {};
    
    \foreach \i in {0, 1, ..., 5}{
        \pgfmathtruncatemacro{\j}{\i + 1}
        \draw[thick] (f\i) -- (f\j);
    }
    \foreach \i in {2, 3, 4, 6}{
        \draw[dashed, RoyalBlue] (f0) -- (f\i);
    }

    \draw[thick, black, path fading = north] (f6) -- (f7);
    \draw[dashed, RoyalBlue, path fading = north] (f1) -- ++(-0.6, 0.6);
    \draw[dashed, RoyalBlue, path fading = west] (f2) -- ++(-0.6, 0);
    \draw[dashed, RoyalBlue, path fading = west] (f2) -- ++(-0.6, 0.2);
    \draw[dashed, RoyalBlue, path fading = west] (f3) -- ++(-0.6, -0.1);
    \draw[dashed, RoyalBlue, path fading = east] (f4) -- ++(0.6, 0);
    \draw[dashed, RoyalBlue, path fading = east] (f5) -- ++(0.6, -0.2);
    \draw[dashed, RoyalBlue, path fading = east] (f5) -- ++(0.6, 0.1);
    \draw[dashed, RoyalBlue, path fading = east] (f6) -- ++(0.6, -0.3);

    \node[right] at (f0) {\small $v$};

    \node at (-2.5, -1) {};
    \node at (2.5, 1.9) {};
\end{tikzpicture}
        \label{fig:prover-attacks-leaf}
    }
    \hspace{1cm}
    \subfloat[The only path of length $3$ between $\map(u)$ and $\map(v)$ is blocked, since $h \in \Img
        \map$;]{
        \begin{tikzpicture}
    \node[graph-vert = {black}{0.09cm}] (f0) at (-1.7, 0.5) {};
    \node[graph-vert = {black}{0.09cm}] (f5) at (1.1, 0.2) {};
    \foreach \p [count = \i] in {(-1.2, -0.1), (-0.7, -0.5), (0, -0.2), (0.7, -0.4)}{
        \node[graph-vert = {VioletRed}{0.09cm}] (f\i) at \p {};
    }
    \node[graph-vert = {black}{0.09cm}] (f6) at (-0.3, 0.2) {};
    \node[graph-vert = {black}{0.09cm}] (f7) at (0.3, 0.4) {};

    \draw[thick, black, path fading = north] (f0) -- ++(-0.6, 0.4);
    \draw[thick] (f1) -- (f0);
    \draw[thick, black, path fading = north] (f5) -- ++(0.6, 0.4);
    \draw[thick] (f4) -- (f5);
    \draw[thick] (f3) -- (f6);
    \draw[thick] (f3) -- (f7);
    \draw[thick, black, path fading = north] (f6) -- ++(-0.4, 0.7);
    \draw[thick, black, path fading = north] (f7) -- ++(0.4, 0.7);

    \draw[dashed, RoyalBlue, path fading = west] (f0) -- ++(-0.6, 0);
    \draw[dashed, RoyalBlue, path fading = west] (f1) -- ++(-0.6, 0);
    \draw[dashed, RoyalBlue, path fading = south] (f2) -- ++(-0.2, -0.6);
    \draw[dashed, RoyalBlue, path fading = south] (f3) -- ++(0, -0.8);
    \draw[dashed, RoyalBlue, path fading = east] (f4) -- ++(0.6, -0.1);
    \draw[dashed, RoyalBlue, path fading = east] (f5) -- ++(0.6, -0.2);
    \draw[dashed, RoyalBlue, path fading = east] (f5) -- ++(0.6, 0.1);
    \draw[dashed, RoyalBlue] (f0) -- (f6);
    \draw[dashed, RoyalBlue, path fading = north] (f7) -- ++(-0.4, 0.7);

    \draw[good-path, densely dashed, semithick] (f1) -- (f2);
    \draw[good-path, densely dashed, semithick] (f2) -- (f3);
    \draw[good-path, densely dashed, semithick] (f3) -- (f4);

    \node[below left] at (f1) {\small $\map(u)$};
    \node[below] at (f4) {\small $\map(v)$};
    \path (f3) -- ++(-0.16, -0.31) coordinate (a);
    \node at (a) {\small $h$};

    \node at (-2.5, -1) {};
    \node at (2.5, 1.9) {};
\end{tikzpicture}
        \label{fig:prover-attacks-path}
    }

    \subfloat[No space for a new path starting at $u$;]{
        \begin{tikzpicture}
    \node[graph-vert = {VioletRed}{0.09cm}] (f0) at (0, 0) {};
    \foreach \p [count = \i] in {(-0.2, 1), (-1, 0.2), (-0.6, -0.5), (0.4, -0.7), (0.6, 0.1),
        (0.6, 0.7)}{
        \node[graph-vert = {black}{0.09cm}] (f\i) at \p {};
    }
    \node (f7) at (0.7, 1.5) {};
    
    \foreach \i in {1, 2, 3, 4, 5}{
        \pgfmathtruncatemacro{\j}{\i + 1}
        \draw[thick] (f\i) -- (f\j);
    }
    \foreach \i in {1, 2, 3, 4, 6}{
        \draw[dashed, RoyalBlue] (f0) -- (f\i);
    }

    \draw[dashed, RoyalBlue] (f2) -- (f3);
    \draw[thick, black, path fading = north] (f6) -- (f7);
    \draw[thick, black, path fading = north] (f1) -- ++(-0.6, 0.6);
    \draw[dashed, RoyalBlue, path fading = west] (f2) -- ++(-0.6, 0);
    \draw[dashed, RoyalBlue, path fading = west] (f2) -- ++(-0.6, 0.2);
    \draw[dashed, RoyalBlue, path fading = west] (f3) -- ++(-0.6, -0.1);
    \draw[dashed, RoyalBlue, path fading = east] (f4) -- ++(0.6, 0);
    \draw[dashed, RoyalBlue, path fading = east] (f5) -- ++(0.6, -0.2);
    \draw[dashed, RoyalBlue, path fading = east] (f5) -- ++(0.6, 0.1);
    \draw[dashed, RoyalBlue, path fading = east] (f6) -- ++(0.6, -0.3);

    \node[right] at (f0) {\small $u$};

    \node at (-2.5, -1) {};
    \node at (2.5, 1.9) {};
\end{tikzpicture}
        \label{fig:prover-attacks-new}
    }
    \hspace{1cm}
    \subfloat[The $\numb$-images of the subpaths of $F$ that are split by $\mapinv(v)$ are too close.]{
        \begin{tikzpicture}
    \node[graph-vert = {VioletRed}{0.09cm}] (f0) at (0, 0) {};
    \foreach \p [count = \i] in {(-0.2, 1), (-1, 0.2), (-0.6, -0.5), (0.4, -0.7), (0.6, 0.1),
        (0.6, 0.7)}{
        \node[graph-vert = {black}{0.09cm}] (f\i) at \p {};
    }
    \node (f7) at (0.7, 1.5) {};
    
    \foreach \i in {1, 3, 4, 5}{
        \pgfmathtruncatemacro{\j}{\i + 1}
        \draw[thick] (f\i) -- (f\j);
    }
    \foreach \i in {1, 4, 6}{
        \draw[dashed, RoyalBlue] (f0) -- (f\i);
    }

    \draw[thick, black] (f2) -- (f0);
    \draw[thick, black] (f3) -- (f0);
    \draw[dashed, RoyalBlue] (f2) -- (f3);
    \draw[thick, black, path fading = north] (f6) -- (f7);
    \draw[thick, black, path fading = north] (f1) -- ++(-0.6, 0.6);
    \draw[dashed, RoyalBlue, path fading = west] (f2) -- ++(-0.6, 0);
    \draw[dashed, RoyalBlue, path fading = west] (f2) -- ++(-0.6, 0.2);
    \draw[dashed, RoyalBlue, path fading = west] (f3) -- ++(-0.6, -0.1);
    \draw[dashed, RoyalBlue, path fading = east] (f4) -- ++(0.6, 0);
    \draw[dashed, RoyalBlue, path fading = east] (f5) -- ++(0.6, -0.2);
    \draw[dashed, RoyalBlue, path fading = east] (f5) -- ++(0.6, 0.1);
    \draw[dashed, RoyalBlue, path fading = east] (f6) -- ++(0.6, -0.3);

    \node[right] at (f0) {\small $v$};

    \node at (-2.5, -1) {};
    \node at (2.5, 1.9) {};
\end{tikzpicture}
        \label{fig:prover-attacks-cleanup}
    }

    \caption{
        The images illustrate possible strategies for Prover. On the images, the path-graph $\map(F)$  is drawn above the graph $G$.
    }
    \label{fig:prover-attacks}
\end{figure}

\paragraph{Attach a leaf.} Delayer should be able to attach a leaf to a given vertex.

Suppose Prover has a vertex $v$ assigned to position $i$ in her memory, and suppose that Prover queries the adjacent position $i+1$. In her
response, Delayer needs to extend the path in $F$ by attaching a new leaf $h$ to $\mapinv(v)$, and map $\map(h)$ to
a valid, unoccupied neighbour of $v$ in $G$. Note that Delayer needs to avoid routing the path into a ``dead
end''; if $\deg(\mapinv(v)) < 2$ then $v$ should has at least one neighbour outside of $\map(V_F)$ (see\autoref{fig:prover-attacks-leaf}). This problem will be solved by ``Attach a leaf'' operation in~\autoref{sec:graph-framework-basic}.


\paragraph{Connect by a path.} Delayer should be able to connect two given vertices in the embedding by a short path. 

For small $\ell > 0$ and $i > 0$, suppose that Prover has pairs $(v_1, i)$ and $(v_2, i + \ell)$ stored
in his memory and suppose that $\mapinv(v_1)$ and $\mapinv(v_2)$ are leaves of different paths in $F$. Assume
that Prover queries all intermediate positions between $i$ and $i+\ell$. Hence, Delayer should add a path
of length $\ell$ to $F$ that connects $\mapinv(v_1)$ and $\mapinv(v_2)$. This problem will be solved with the help of
``Connect by a path'' operation {described} in~Section~\ref{sec:graph-framework-basic}.

In a strong enough expanders, there are many different paths of length $O(\log n)$ connecting two given
vertices. However, in some sparse expanders, say in a typical regular graph of a constant degree, one can show that there are $O(1)$ paths of length $\ell = o(\log n)$ between two given vertices. That means that we need to evade a situation when all possible paths between
$v_1$ and $v_2$ of length $\ell$ are occupied, as in Figure~\ref{fig:prover-attacks-path}. {These} facts
inspired us for the invariant Delayer maintains for $\numb$: as $F$ consists of disjoint paths, Delayer
maintains that, for every $h_1, h_2 \in V_F$ that belong to different paths, we have $\Mundist (\numb(h_1),
\numb(h_2)) \geq \ell$ for  $\ell = \Theta(\log n)$.  If $\numb$ satisfies this condition, we call it \textit{$\ell$-proper}.



\paragraph{Add a specified vertex to $\Img \map$.} Delayer should be able to add any specified vertex into the image of the embedding.

Prover can query an arbitrary vertex $u \in V \setminus \Img \map$ and Delayer needs to change $F$ and ${\varphi}$ in a way that $u \in \Img \map$. This problem will be solved by ``Add a specified vertex to $\Img \map$'' operation in~Section~\ref{sec:graph-framework-basic}. 

This Prover's attack is highly dangerous. Prover can maliciously query a vertex $u$ deep inside a ``cut-off'' {region. For example,} Prover can query a vertex $u$ such that all $\neig_G(u) \in \Img\varphi$. Then, a subsequent attempt to grow a leaf from $u$, as in the ``Attach a leaf'' strategy, will fail, as $u$ has no unoccupied neighbours, see Figure~\ref{fig:prover-attacks-new}. In order to tackle that problem Delayer maintains in advance that every vertex $u \in V \setminus \Img \map$ has at least two unoccupied neighbours. This will be a consequence of a stronger invariant that she maintains for $\map$. The invariant she maintains is our generalisation of the invariant for Friedman--Pippenger algorithm with rollbacks from~\cite{DKN21}, that we will describe in~Section~\ref{sec:graph-framework}.


\paragraph{Clean-up.} Delayer should keep the size of $F$ small.

Over some period of time in the game, Prover can query all vertices in $G$. Delayer, however, cannot store in $F$ as many vertices as $G$ has, since then $F$, $\map$, and $\numb$ will contradict some axioms of $\THam$. Hence, Delayer should clean her memory once in a while. Delayer, however, does not have to clean her memory every time Prover does. {She maintains her memory to be a superset of Prover's memory. The only requirement is that all responses that she gave to Prover, which he has not yet forgotten, are consistent with her memory.} Decreasing the size of $F$, Delayer should actually be careful as she needs to maintain $\numb$ to be $\ell$-proper, as described in the ``Connect by a path'' {paragraph}. {Consider a situation} when Delayer deletes just one vertex $\mapinv(v)$ from $F$, for some $v \in \Img \map$. Suppose that $\mapinv(v)$ was an inner vertex of some path in $F$. Then, the path splits into two subpaths that contradict $\numb$ being $\ell$-proper, as there now exist $h_1, h_2 \in V_F$ from different paths with $\Mundist(h_1, h_2) = 2 < \ell$, see Figure~\ref{fig:prover-attacks-cleanup}.
This problem will be solved with the help of ``Clean-up'' operation that will be {described} in~Section~\ref{sec:graph-framework-basic}.


We formalise the invariant and all operations described above in the next section.


\section{Graph Framework}
\label{sec:graph-framework}

In this section we do the preparatory work needed to describe Delayer's winning strategy. Namely, we first generalize Friedman--Pippenger invariant from~\cite{DKN21}, as well as give our intuition and related definitions. 
Lastly, we state theorems that encompass the basic operations that can be achieved by the graph embedding structure we develop in this paper. 


\subsection{Friedman--Pippenger with Roll-backs. Relaxed Version}

In this subsection we generalise some definitions based on the Friedman--Pippenger algorithm with
rollbacks from~\cite{DKN21}.

Let $G \coloneqq (V, E)$ be a graph. Let $F \coloneqq (V_F, E_F)$ be a graph with maximum degree at most
$D$ and let $\map\colon F \hookrightarrow G$ be an embedding. We consider the key measure
from~\cite{DKN21} the \deftext{$D$-surplus} (or just \deftext{surplus}) of the set $X \subseteq V$:
\[
    \surp[D, \map](X) \coloneqq |\Gamma_{G}(X) \setminus \map(V_F)| - \left(\sum_{v \in X} (D -
      \deg_F(\mapinv(v))) \right) - |\map(V_F) \cap X|.
\]
Here, if $\map^{-1}(v)$ is not defined (i.e. $v$ does not lie in the image $\map(V_F)$) we assume that $\deg_{F}(\map^{-1}(v)) = 0$. Intuitively, $\surp[D, \map](X)$ measures the number of neighbours of $X$ in the unembedded part of the graph, subtracting roughly $D \cdot |X|$. In particular, $\surp[D, \map](X) \geq 0$ means that $X$ has at least about $D \cdot |X|$ neighbours in the unembedded part of the graph if the degree of $F$ is small. When the embedding $\map$ is clear from the context, we may omit it. Alternatively, if we wish to emphasize the underlying graph $F$ while $\map\colon F \hookrightarrow G$ is implicitly understood, we write $\surp[D, F]$. 

In \cite{DKN21}, the authors studied embeddings satisfying $\surp(X) \ge 0$ for all subsets $X \subseteq V$ of bounded size, which they termed \emph{good} embeddings. Specifically, they proved that if $G$ is an expander graph, $F$ is a sufficiently small graph with a bounded maximum degree, and $\map$ is a good embedding, then one can apply any of the following three operations while preserving the ``good'' property: 
\begin{itemize}
    \item Extend $\map$ to some good enough supergraph $F' \supseteq F$;
    \item Delete a leaf from $F$;
    \item Connect two specified vertices with a path of a specified length from some range.
\end{itemize}

These framework helps to overcome some obstacles described in~\autoref{sec:strategy-idea} but it is not instantly clear whether it can be used to solve the \emph{Add a specified vertex to $\Img \map$} and \emph{Clean-up} scenarios. Developing a combinatorial framework that resolves these remaining issues is the graph-theoretic contribution of this paper. Broadly speaking, we achieve this by introducing two key modifications to the way we maintain the surplus invariant:
\begin{itemize} 
    \item Throughout the Delayer's strategy, we dynamically maintain a specific subset of vertices $U \subseteq V$, enforcing a lower bound on $\surp(X)$ only for subsets $X \subseteq U$; 
    \item For these subsets $X \subseteq U$, we also relax the strict non-negativity condition. Namely, instead of maintaining the invariant that $\surp(X) \geq 0$, we maintain that $\surp(X) \geq -d(X)$, where $d$ is a specific non-negative function.
\end{itemize}

We formalise our intuition in the following two definitions. 

\begin{definition}
    Let $p \ge 0$. For a set $V$ we say that a function $d\colon V \to \{0, 1, 2, \dots, p\}$ is a
    \deftext{$p$-defect}. We will also use the following notation
    \[
        d(X) \coloneqq \max\limits_{v \in X} d(v),
    \]
    where $X \subseteq V$. In particular, $d(\emptyset) \coloneqq 0$.
\end{definition}

\begin{definition}
\label{def:IPHI}
    Let $G \coloneqq (V, E)$ be a graph, let $p \ge 0$, and let $d$ be a $p$-defect. Let $F \coloneqq
    (V_F, E_F)$ be a graph with maximum degree at most $D$ and let $\map\colon F \hookrightarrow G$ be an
    embedding. For $r > 0$, the embedding $\map$ is called \deftext{$(r, D, U, d)$-acceptable} if and only if $\surp(X) \ge -d(X)$
    for all $X \subseteq U$ satisfying $|X| \le r$.

    For integer $s > 0$, we define
    \[
        I_{\map}^s \coloneqq \{w \in V \mid w \notin \Img \map\text{ or } \deg_F(\mapinv(w)) < s\}.
    \] The embedding $\map$ is called \deftext{$(r, D)$-acceptable} if and only if $\map$ is $(r, D, I_{\map}^2, 0)$-acceptable.
\end{definition}

{Note that $I_{\map}^s$ is the set of vertices that either do not lie in the embedding or have degree less than $s$ in it. In particular, $I^2_{\map}$ consists of isolated vertices and leafs of the embedding, as well as all vertices outside of the embedding.}  {To prove our main theorems, it is sufficient to work with maps that are $(r, D, I^2_{\map}, 0)$-acceptable. However, for future references, we give our main operations for the general case of $(r, D, I^s_{\map}, 0)$-acceptable maps where $s \in [D -p]$.}

Informally, these definitions enable us to perform the operations given below while ensuring that the embedding $\map$ remains $(r, D, U, d)$-acceptable. 

\begin{itemize}
    \item \emph{Add an isolated vertex:} add a new isolated vertex to $F$ and extend $\map$ correspondingly;
    \item \emph{Attach a leaf:} attach a new leaf to a vertex in $\mapinv(U)$ and extend $\map$ to include it;
\item \emph{Remove a leaf:} For a vertex from $\mapinv(U)$, remove its leaf neighbour from $F$ and restrict $\map$ to the resulting graph;
    \item \emph{Connect by a path:} connect any given pair of vertices in $\mapinv(U)$ with a sufficiently long path and extend $\map$ along this path;
    \item \emph{Add a specified vertex to the image of the embedding:} given a vertex $w \in V$, construct a supergraph $F' \supseteq F$ and extend $\map$ to $F'$ in a way that $w \in \Img \map$ and update $U = I_\map$;
    \item \emph{Clean-up:} remove \emph{almost arbitrary} vertex from $F$ and restrict $\map$ to the resulting subgraph and update $U = I_\map$.
\end{itemize}

{Note that only the bottom two operations require the change of $U$.}

All above-mentioned operations, except for ``Connect by a path'', correspond to the Operations~$1, 2, 3, 5,$ and~$6$ given in~Section~\ref{sec:combinatorial_viewpoint}. Operation~$4$ from~Section~\ref{sec:combinatorial_viewpoint} will be {used} as a part of ``Connect by a path'' operation.

\subsection{Basic operations}
\label{sec:graph-framework-basic}

In this {section} we state four basic operations comprising what can be achieved by using our graph structure. 

The following theorem adds a new isolated vertex to $F$.

\begin{restatable}[Add an isolated vertex]{theorem}{addisolatedvertex}
\label{th:extend_by_isolated_vertex}
    Let $r>0$ and $D \leq c - 4$ be integers satisfying $(2D+{9})r < n$. {Let $s > 0$ be an integer.} Let $G \coloneqq (V, E)$ be an $(r, c)$-expander on $n$ vertices. Let $F \coloneqq (V_F, E_F)$ be a
    graph of size at most $r - 1$ and maximum degree at most $D$ and let $\map\colon F
    \hookrightarrow G$ be an {$(r, D, I_{\map}^s, 0)$}-acceptable embedding. 
    
    Let $F'$ be constructed from $F$ by adding an isolated
    vertex. Then, there exists an extension $\map'$ of $\map$ to $F'$ that is {$(r, D, I^s_{\map'}, 0)$}-acceptable.
\end{restatable}

The following theorem shows that a leaf can be attached to an arbitrary vertex of $F$. The proof of the
theorem is based on the proof of similar statements from \cite{FriPipP87} and \cite{DKN21}.

\begin{restatable}[Attach a leaf]{theorem}{attachaleaf}
    \label{th:embedding-add-leaf}
    Let $r > 0$, $p \ge 0$, and $1 + p \leq D \le c - 3$ be integers. Let $G \coloneqq (V, E)$ be an $(r, c)$-expander and let 
    $d$ be a $p$-defect function. Let $F \coloneqq (V_F, E_F)$ be a graph of size at most $r$ and degree
    at most $D-p$, and $\map\colon F \hookrightarrow G$ be an $(r, D, U, d)$-acceptable embedding. 
    
    Let graph $F'$ be obtained from $F$ by attaching a leaf to some vertex from $\mapinv(U)\cap V_F$ with degree at most $D-p-1$ in $F$. Then, there
    exists an $(r, D, U, d)$-acceptable extension of $\map$ to $F'$.
\end{restatable}

The following operation shows that we can remove any leaf $v\in V_F$ from the embedding $F$. 
The proof of this theorem is the same as in \cite{DKN21}.

\begin{restatable}[Remove a leaf]{theorem}{deletealeaf}
    \label{thm:embedding-delete-leaf}
    Let $r > 0$, $p \ge 0$, and $1+p \leq D$ be integers. Let $G \coloneqq (V, E)$ be a graph and let $d$ be a
    $p$-defect function. Let $F \coloneqq (V_F, E_F)$ be a graph of size at most $r$ and degree at most
    $D$, and $\map\colon F \hookrightarrow G$ be an $(r, D, U, d)$-acceptable embedding.

    Let $v \in V_F, \deg_F v = 1$ and let graph $F'$ be obtained from $F$ by removing the leaf $v$. Then,
    $\map|_{V_{F'}}$ is $(r, D, U, d)$-acceptable.
\end{restatable}

The following theorem shows that one can add a path between two given vertices of $F$. The theorem will
be a corollary of~\autoref{th:embedding-add-leaf} and its proof is based on the proof of a similar
statement from~\cite{DKN21}. 

\begin{restatable}[Connect by a path]{theorem}{connectvertices}
    \label{th:embedding-add-path}
    Let $r > 0$, $p \ge 0$, and $3 + p \le D \leq c - 3$ be integers. Let $\varepsilon =
    \frac{r}{8n}$. Let $G \coloneqq (V, E)$ be an $\varepsilon$-good $(r, c)$-expander of size $n$ and
    let $d$ be a $p$-defect function. Let $F \coloneqq (V_F, E_F)$ be a graph of size
    at most $r / 8$ and degree at most $D - p$, and $\map\colon F \hookrightarrow G$ be
    a $(r, D, U, d)$-acceptable embedding for $U \subseteq V(G)$ satisfying $V(G) \setminus \map(V_F) \subseteq U$.

    Let $h \coloneqq \lceil \log_{D - p - 1} \varepsilon n \rceil$, let integer $z$ satisfy $2 h + 3 \leq z 
    \leq \varepsilon n$, and let $t, t' \in \mapinv(U)$ be distinct verticies satisfying $\deg_F t, \deg_F t' \leq D - p -1$. Let graph $F'$ be obtained
    from $F$ by adding a path of length $z$ between $t$ and $t'$. Then $\map$ has a $(r, D, U,
    d)$-acceptable extension $\map'\colon F' \hookrightarrow G$.
\end{restatable}

The following theorem allows us to add any vertex of $G$ to the embedded image of $F$.

\begin{restatable}[Add a specified vertex to $\Img\map$]{theorem}{addvertextoimage}
    \label{th:embedding-add-vertex}
    {Let $r > 0, s > 0$, $p \ge 3$ be integers, such that $3 + p \le D \leq c - 3s-8$ and $1 \leq s \leq D-p$}. Let graph $G \coloneqq (V, E)$ be
    an $(r, c)$-expander. Let $F \coloneqq (V_F, E_F)$ be a graph of size at most $r / 20 -s$ and degree at
    most $D - p$ and let $\map\colon F \hookrightarrow G$ be an {$(r, D, I_{\map}^s, 0)$}-acceptable embedding. 
    
    For every vertex $w \in V$, there exist a graph $F_w \coloneqq (V_{F_w}, E_{F_w})$ containing $F$ as
    induced subgraph and an extension $\map_w$ of $\map$ to $F_w$ such that
    \begin{itemize}
        \item $|V_{F_w}| \le 2 |V_{F}| + s$;
        \item $\map_w$ is {$(r, D, I_{\map_w}^s, 0)$}-acceptable;
        \item $w \in \Img \map_w$.
    \end{itemize}
\end{restatable}

In the proof of our main result,~\autoref{th:main-res-lower-bound}, we will need to extend the result of~\autoref{th:embedding-add-vertex} in way that also handle the labelling $\numb$. However, this will require to make a small change to the proof of~\autoref{th:embedding-add-vertex}. It will be convenient for us to explain this change right after the proof of~\autoref{th:embedding-add-vertex}. So, the following claim  describes the property we need and will be proved right after the proof of~\autoref{th:embedding-add-vertex}. 

\begin{restatable}[]{claim}{claddvertextoimage}
    \label{cl:embedding-add-vertex}
    In the statement of~\autoref{th:embedding-add-vertex}, let $n$ be large, let $s \coloneqq 2$, let
    $\ell \coloneqq \lceil 2 \log_2 n +5\rceil$, let $\ell \leq r /40$, and let $F$ be a path-graph of
    size at most $n / (20\ell)$. Let $\varepsilon = r/(8n)$ and let $G \coloneqq (V, E)$ be
    $\varepsilon$-good. Let $m \in \{n, n + 1\}$, let $M \coloneqq [m]$, and let $\numb\colon V_F \to M$
    be an $\ell$-proper labelling. Then, there is an $\ell$-proper extension of $\numb$ to $V_{F_w}$ under a
    {slightly} weaker condition $|V_{F_w}| \le 2 |V_{F}| + 2\ell$.
\end{restatable}

The following theorem shows the existence of a linearly large subset $S \subseteq V_F$ such that any
small enough subset of $S$ can be deleted from $F$.

\begin{restatable}[Clean-up]{theorem}{embeddingcleanup}
    \label{th:embedding-cleanup-framework}
    Let $r>0$, $k \geq 1$, $D \geq 3$, $c \geq 3(D + 1)^3 k$, and $1 \leq s \leq D$ be integers.
    Let graph $G \coloneqq (V, E)$ be an $(r, c)$-expander and let $F \coloneqq (V_F, E_F)$ be a
    graph of size at most $r$ and degree at most $D$. Let $\map\colon F \hookrightarrow G$ be an {$(r,
    D, I_{\map}^s, 0)$}-acceptable embedding. 
    
    For $A \subseteq V_F$, let $\map_A \colon F_A \hookrightarrow G$ denote the restriction of $\map$ to
    the graph constructed by deleting $A$ from $F$. Then, there exists $S \subseteq V_F$ of size at least 
    $0.9 \cdot |V_F|$ such that, for every $S' \subseteq S$ of size at most $k$, $\map_{S'}$ is {$(r, D, I_{\map_{S'}}^s, 0)$}-acceptable.
\end{restatable}

We postpone the proofs of the given statements to~Section~\ref{sec:graph-framework-proofs}.

\section{Proof of~\autoref{th:main-res-lower-bound}}
\label{sec:proof-main-theorem}

{In this section we prove Theorem~\ref{th:main-res-lower-bound}.}
{Recall that we have a $(10^{-4} \cdot n, 3 \cdot 10^3)$-vertex expander $G = (V, E)$. Moreover, there is an edge between any two subsets of vertices of size at least $10^{-5} \cdot n$. Our goal is to show $2^{\Omega(n/\log^5 n)}$ lower bound on the size of resolution refutation of the formula $\THam[G][n+1]$.}

Due to~\autoref{th:ben-sasson-wigderson} together with~\autoref{prop:index-width} it is sufficient for us to show a $\Omega(n/\log^2 n)$ lower bound on the index-width of the resolution proof. For that we show Delayer's strategy in Prover--Delayer game with large memory, as described at the end of~Section~\ref{sec:prover--delayer}. More precisely, we show that Delayer wins the Prover--Delayer game on
$G$ with memory $\frac{n}{500  \ell^2}$, where $\ell \coloneqq \lceil 2 \log n + 5\rceil$.


Throughout the game, Delayer maintains the following structures: a path-graph $F \coloneqq (V_F, E_F)$, a
labelling $\numb\colon V_F \to M$, and an embedding $\map\colon F \hookrightarrow G$. During the game
Delayer also maintains that at the end of every round the following properties hold:
\begin{itemize}
    \item[P1] $\numb$ and $\map$ are consistent with Prover's memory. Namely, if Prover's memory $T$ contains
        a pair $(v, i)$ then there exists a vertex $u \in V_F$ such that $\numb(u) = i$ and $\map(u) =
        v$;
    \item[P2] Labelling $\numb$ is $\ell$-proper;
    \item[P3] Embedding $\map$ is $(r, D)$-acceptable where $r \coloneqq \lfloor10^{-4} \cdot n\rfloor$, $D \coloneqq 6$;
    \item[P4] The size of $F$ is at most $\frac{n}{50  \ell}$.
\end{itemize}

By the definition of an $\ell$-proper labeling and its consistency with the Prover's memory, properties P1 and P2 ensure that at the end of each round, the Prover's memory does not contradict the axioms of $\THam$. Therefore, maintaining properties P1--P4 is sufficient for the Delayer to win the game.


Consider an arbitrary round in the game and suppose that at the start of the round P1---P4 hold. 
Recall that during the round Prover makes one of the three possible queries. In {her} turn, Delayer handles Prover's query in two phases:
\begin{itemize}
    \item a query-specific response and
    \item a final clean-up.
\end{itemize}
We will show that, during the query-specific response, Delayer will respond to the query while preserving P1, P2, and P3. We will also show that even if P4 breaks at this moment, the size of $F$ is still bounded from above. Then, we will prove that the final clean-up both restores property P4 and preserves P1, P2, and P3.

\subsection{Query-specific response}

Let us describe below Delayer's query-specific responses to the Prover's queries. 

\paragraph{Query a position.} Suppose that Prover specifies a position $i \in M$ in the query. If there is a vertex $v \in V_F$ satisfying
$\numb(v) = i$ then Delayer simply replies $\map(v)$ to the query and does not change $F$ at
all. Wlog we assume that such a vertex does not exist. 

Let us show that the following claim concludes this case.

\begin{claim}
    Delayer can construct a path-graph $F' \supseteq F$ of size at most ${|F| + 2\ell}$, an $(r, D)$-acceptable extension $\map'$ of $\map$ to $F'$, and an $\ell$-proper extension $\numb'$ of $\numb$ to $F'$ such that $i \in \Img \numb'$.
    \label{cl:embedding-add-path}
\end{claim}

Applying~\autoref{cl:embedding-add-path}, Delayer sets $F \coloneqq F'$, $\map \coloneqq \map'$, and $\numb \coloneqq \numb'$ and, hence, P2 and P3 hold. Then, Delayer gives $\map(\numb^{-1}(i))$ as a response to Prover's query and, thus, we conclude P1. Lastly, the size of $V_F$ increased by $O(\ell)$.

\begin{proof}[Proof of~\autoref{cl:embedding-add-path}]
    We consider two cases based on whether there exists $v \in V_F$ satisfying $\Mundist(\numb(v), i) <
    \ell$.

    First, suppose that there does not exist $v \in V_F$ satisfying  $\Mundist(\numb(v), i) < \ell$. Let
    $F'$ be the union of $F$ and an isolated vertex $h$. By~\autoref{th:extend_by_isolated_vertex}
    there exists $u \in V \setminus \map(V_F)$ such that the extension $\map_u$ of $\map$ to $F'$ given
    by $\map_u(h) = u$ is $(r, D)$-acceptable. So, we set $\map' \coloneqq \map_u$ and, as the extension
    $\numb'$ of $\numb$ to $F'$ defined by $\numb'(h) = i$ is trivially $\ell$-proper, we are done.

    Second, assume there is a vertex $v \in V_F$ such that $\Mundist(\numb(v), i) < \ell$. That means
    there either exists a path endpoint $a \in V_F$ satisfying $-\ell < \Mdist(i, \numb(a)) < 0$ or a path endpoint $b \in V_F$ satisfying $0 < \Mdist(i, \numb(b)) < \ell$. If $a$ exists, then we can assume that there is no vertex $a'
    \in V_F$  with $\Mdist(\numb(a), i) < \Mdist(\numb(a'), i) \leq 0$. Similarly, we can assume that
    there is no vertex $b' \in V_F$  with  $0 \leq \Mdist(\numb(b'), i) < \Mdist(\numb(b), i)$. Consider
    the three cases based on the existence of vertices $a$ and $b$.
    \begin{itemize}
        \item Suppose that both $a$ and $b$ described above exist. The definition of an $\ell$-proper labelling implies that $a$ and $b$ belong to distinct paths in $F$ and that their distance satisfies $\Mdist(\numb(a), \numb(b)) \ge \ell$. Let $F'$ be constructed by attaching a path $P$ of length $L \coloneqq \Mdist(\numb(a), \numb(b)) \in [\ell, 2\ell]$ between $a$ and $b$. As $a$ and $b$ are leaves in $F$, they lie in $I_{\map}^2$. Thus, applying Theorem~\ref{th:embedding-add-path} with $U \coloneqq I_\map^2$ and $d \coloneqq 0$ provides an $(r, D)$-acceptable extension $\map'$ of $\map$ to $F'$. 
    
To extend the labelling $\numb$ to an $\ell$-proper labelling $\numb'$ on $F'$, let the new path be denoted $P = (a, h_1, \ldots, h_{L-1}, b)$. For all $j \in [L-1]$, we set $\numb'(h_j)$ to be $\numb(a) + j$ and possibly subtracting $m$ in the case when $\numb(a) + j > m$ so the resulting value lies in $[M]$. In particular, $i \in \Img \numb'$, as needed. 

        \item Suppose $a$ exists but $b$ does not. We construct $F'$ by attaching a path $P$ of length $L \coloneqq \Mundist(\numb(a), i) \le \ell$ to $a$ in $F$. Since $a$ is a leaf, it lies in $I_{\map}^2$. Applying Theorem~\ref{th:embedding-add-leaf} with $U \coloneqq I_\map^2$ and $d \coloneqq 0$ sequentially $L$ times, we obtain an $(r,D)$-acceptable extension $\map'$ of $\map$ to $F'$. 
    
    Let the attached path be $P = (a, h_1, \ldots, h_L)$. For all $j \in [L]$, we extend the labelling by setting $\numb'(h_j)$ to be $\coloneqq \numb(a) + j$and possibly subtracting $m$ in the case when $\numb(a) + j > m$ so the resulting value lies in $[M]$. Consequently, $i \in \Img \numb'$, as needed.

        \item The case when $b$ exists and $a$ does not is symmetric to the previous one.
    \end{itemize}
\end{proof}

\paragraph{Query a vertex.} Suppose that Prover specifies a vertex $v \in V$ in the query. If there is a
vertex $u \in V_F$ satisfying $\map(u) = v$ then Delayer simply replies $\numb(u)$ to the query and does
not change $F$ at all. Wlog we assume that such a vertex does not exist.

By~\autoref{cl:embedding-add-vertex} applied for $w \coloneqq v$, Delayer can construct a path-graph
$F_w \supseteq F$, an $(r, D)$-acceptable extension $\map_w$ of $\map$ to $F_w$ such that $v \in
\Img(\map_w)$, and an $\ell$-proper extension $\numb_w$ of $\numb$ to $F_w$. Delayer sets $F \coloneqq
F_w$, $\map \coloneqq \map_{w}$, and $\numb \coloneqq \numb_w$ and, by~\autoref{cl:embedding-add-vertex}, P2 and P3 hold. Then, Delayer gives $\numb(\map^{-1}(v))$ as a
response to Prover's query and, thus, P1 is satisfied. Lastly, by~\autoref{cl:embedding-add-vertex}
during that response the size of $V_F$ at most doubled and, then, increased by $2\ell$.

\paragraph{Forget a pair.} Delayer does nothing, as the clean-up operation given below will keep the size of the embedding small.

\subsection{Final clean-up}

Now, let us show that Delayer's final clean-up restores P4.
{We assume that $n$ is sufficiently large $n \geq n_0$.}

If $|V_F| \le \frac{n}{50 \ell}$ then P4 holds and Delayer does nothing. Otherwise, we can assume
$\frac{n}{50\ell} < |V_F| \le \frac{n}{10 \ell} \leq r$, since during this round 
\begin{itemize}
    \item $|V_F|$ increases by ${2\ell}$ in the case of \emph{Query a position};
    \item {$|V_F|$ increases to at most $2|V_F| + 2\ell$} in the case of \emph{Query a vertex};
    \item $|V_F|$ does not change in the case of \emph{Forget a pair}.
\end{itemize}

Let us show that the following claim is sufficient to conclude P4.

\begin{claim}
    \label{cl:embedding-cleanup}
    Let $m \in \{n, n + 1\}$ and let $\frac{n}{50 \ell} < |V_F| \leq \frac{n}{10\ell}$. Then, for every subset $W \subseteq V_F$ of size at most $\frac{|V_F|}{10 \ell}$, there is
    a graph $H \coloneqq (V_H, E_H)$ that is {a} \emph{strictly} induced subgraph of $F$ and $\ell$-proper
    labelling $\numb_H\colon V_H \to M$ that satisfy the following properties:
    \begin{itemize}
        \item $W \subseteq V_H$;
        \item $\map|_{V_H}$ is $(r, D)$-acceptable;
        \item $\numb_{H}(v) = \numb(v)$ for all $v \in W$.
    \end{itemize}
\end{claim}

Let $W\subseteq V_F$ be the set of preimages $\map^{-1}(v)$ of the vertices $v \in V$ that are stored in Prover's memory, i.e. $(v, i)
\in T$ for some $i \in M$. {It holds that $|W| \leq \frac{n}{500 \ell^2} \leq \frac{|V_F|}{10 \ell}$, so the conditions of \autoref{cl:embedding-cleanup} are satisfied. Applying}~\autoref{cl:embedding-cleanup} for $W$ gives a
smaller graph $H \subseteq F$ so that the restrictions $\map|_{V_H}$ and $\numb|_{V_H}$ satisfy P1, P2,
and P3. Let Delayer repeatedly apply~\autoref{cl:embedding-cleanup} for as long as $\frac{n}{50 \ell} <
|V_F|$. After every application update $F\coloneqq H$, $\map \coloneqq \map|_{V_H}$, and $ \numb
\coloneqq \numb_H$. Due to~\autoref{cl:embedding-cleanup}, the properties P1---P3 are preserved
and the size of $F$ decreases after every application. Hence, in a finite number of steps Delayer
achieves property P4 and then, stops.

\begin{proof}[Proof of~\autoref{cl:embedding-cleanup}]
    By~\autoref{th:embedding-cleanup-framework} {with} $k = 2$, there exists a set $S \subseteq V_F$ of
    size at least $0.9 \cdot |V_F|$ such that deleting any $S' \subseteq S$ of size at most $2$ from $F$ and
    restricting $\map$ correspondingly keeps $\map$ $(r, D)$-acceptable. Wlog we can assume that $|S| =
    \lfloor 0.8 \cdot |V_F|\rfloor $ and $S \cap W = \emptyset$. Let $H_{S'}$ denote the graph $F$ after
    deleting $S' \subseteq S$. It remains for us to show that for some $S' \subseteq S$ of size at most
    $2$ there exists an $\ell$-proper labelling $\numb_{S'}\colon V_{H_{S'}} \to M$. Notice that
    $\numb_{S'}$ is not necessarily equal to $\numb|_{H_{S'}}$; $\numb_{S'}$ should coincide with $ \numb$ on $W$ but the other values of $\numb_{S'}$ are not restricted by $\numb$.

    For a vertex $h \in V_F$ let $P_h$  denote the path in $F$ containing $h$. Let $u_{h} \in V(P_h)$
    denote a vertex such that
    \begin{itemize}
        \item either $0 \leq \Mdist(h, u_h) < \ell$ and $u_h$ is a leaf in $P_h$,
        \item or $\Mdist(h, u_h) = \ell$.
    \end{itemize}
    Note that there always exists such a vertex. See Figure~\ref{fig:uhdef} for an illustration of the definition of $u_h$. Let $Q_h$ denote the subpath of $P_h$ between $h$ and $u_h$ excluding $h$ and including $u_h$ iff $u_h$ is a leaf of $P_h$. Notice that the external neighbourhood of $Q_h$ in $F$ is either $h$ or $\{h, u_h\}$ unless $Q_h$ is empty. Let $S'$ denote the external neighbourhood of $Q_h$ in the case it is not empty and let $S' = \{h\}$ in the case $Q_h = \varnothing$. Let us now show that there exists $h \in V_F$ such that 
    \begin{itemize}
        \item[R1] $S'$ lies in $S$ {($\neig_F(V(Q_h)) \setminus V(Q_h) \subseteq S$)};
        \item[R2] the vertices of $Q_h$ and $W$ are disjoint {($V(Q_h) \cap W = \varnothing$)}.
    \end{itemize}
    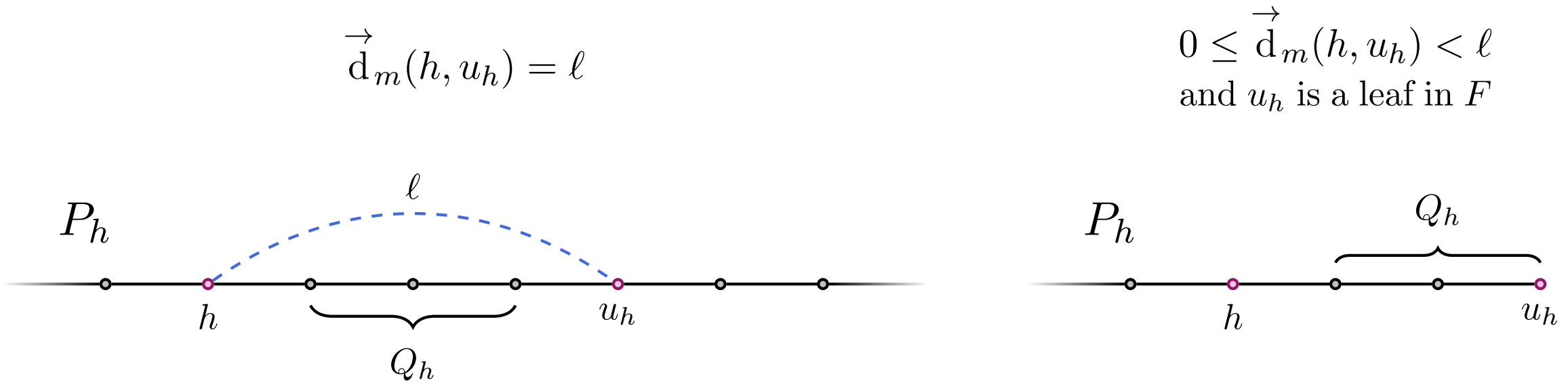
\begin{figure}[h]
    \label{fig:uhdef}
    \centering
    \begin{tikzpicture}
        \begin{scope}
            \node[align=center] at (3.5, 2.2) 
                {$\Mdist(h, u_h) = \ell$};
            
            \node[scale=1.2] at (-0.2, 0.6) {$P_h$};

            \foreach \i in {0,2,3,4,6,7} {
                \node[graph-vert = {black}{0.09cm}] (t\i) at (\i, 0) {};
            }
            \node[graph-vert = {VioletRed}{0.09cm}, label={-90:\small $h$}] (t1) at (1, 0) {};
            \node[graph-vert = {VioletRed}{0.09cm}, label={-90:\small $u_h$}] (t5) at (5, 0) {};

            \foreach \i in {0,...,6} {
                \pgfmathtruncatemacro{\j}{\i + 1}
                \draw[thick] (t\i) -- (t\j);
            }

            \draw[thick, path fading = west] (t0) -- ++(-1, 0);
            \draw[thick, path fading = east] (t7) -- ++(1, 0);

            \draw[dashed, RoyalBlue, thick] (t1) to[bend left=35] node[above, text=black] {\small $\ell$} (t5);

            \draw[black, thick, decorate, decoration={brace, amplitude=6pt, mirror}]
                ([yshift=-0.15cm]t2.south) -- ([yshift=-0.15cm]t4.south)
                node[midway, below=8pt] {\small $Q_h$};
        \end{scope}

        \begin{scope}[xshift=10cm] 
            \node[align=center] at (2, 2.2) 
                {$0 \leq \Mdist(h, u_h) < \ell$ \\ \small and $u_h$ is a leaf in $F$};

            \node[scale=1.2] at (-0.2, 0.6) {$P_h$};

            \foreach \i in {0,2,3} {
                \node[graph-vert = {black}{0.09cm}] (b\i) at (\i, 0) {};
            }
            \node[graph-vert = {VioletRed}{0.09cm}, label={-90:\small $h$}] (b1) at (1, 0) {};
            \node[graph-vert = {VioletRed}{0.09cm}, label={-90:\small $u_h$}] (b4) at (4, 0) {};

            \foreach \i in {0,...,3} {
                \pgfmathtruncatemacro{\j}{\i + 1}
                \draw[thick] (b\i) -- (b\j);
            }

            \draw[thick, path fading = west] (b0) -- ++(-1, 0);

            \draw[black, thick, decorate, decoration={brace, amplitude=4pt}]
                ([yshift=0.15cm]b2.north) -- ([yshift=0.15cm]b4.north)
                node[midway, above=6pt] {\small $Q_h$};
        \end{scope}

    \end{tikzpicture}
    \caption{There are two possible cases in the definition of the vertex $u_h$ and the inner path $Q_h$ along the path $P_h$, depicted on the left and right hand sides. \textbf{Left:} The distance from $h$ to the nearest leaf of $P_h$ in forward direction is at least $\ell$, so $u_h$ is chosen to be the vertex at distance $\ell$ from $h$ in forward direction (i.e. $\Mdist(h, u_h) = \ell$). Thus, $Q_h$ spans the vertices strictly between $h$ and $u_h$, excluding $u_h$. \textbf{Right:} The distance from $h$ to the nearest leaf of $P_h$ in forward direction is shorter than $\ell$, so $u_h$ is chosen to be that nearest leaf of $P_h$ (i.e. $0 \leq \Mdist(h, u_h) < \ell$). In this case, $Q_h$ consists of the vertices following $h$ up to and including $u_h$.}
    \label{fig:uhdef}
\end{figure}

    {Note that $|V(Q_h)| \leq \ell$ and so any vertex $v \in V_F$ satisfies $v \in V(Q_h)$ for at most $\ell$ distinct $h \in V_F$.} Thus, the property R2 is violated by at most $\ell \cdot |W| \leq \frac{|V_F|}{10}$ vertices. Now, the property R1 consist of the following requirements
    \begin{itemize}
        \item $h \in S$;
        \item if $\Mdist(h, u_h) = \ell$ then $u_h  \in S$.
    \end{itemize}
    As $|S| \geq 0.8|V_F| - 1$, both the former and the latter properties are violated by at most $(0.2|V_F|+1)$ vertices $h \in V_F$. Combining all three bounds we conclude that at most $0.5|V_F|+2$ vertices $h \in V_F$ are forbidden for us, {concluding the existence of $h \in V_F$ satisfying R1 and R2.}


    Fix an arbitrary such $h \in V_F$ satisfying R1 and R2. Remove $S'$ from $F$ and restrict $\map$ correspondingly. Let us set $\numb_{S'}$ equal to $\numb$ on the set $V_F \setminus V(Q_h)$. Notice that $\numb_{S'}$ is {an} $\ell$-proper labelling of $V_F \setminus V(Q_h)$. It remains for us to extend $\numb_{S'}$ to $V(Q_h)$ in a way that keeps $S'$ $\ell$-proper.

     Let $I \subseteq {M}$ be an arbitrary segment of length $|V(Q_h)|$ with $\Mundist(I, \numb(V_F)) \geq \ell$. $I$ exists as ${|V(Q_h)|} \leq \ell$, $|F| \leq \frac{n}{10 \ell}$, and $|M| {=} n+1$. Then, let us set $\numb_{S'}\colon {V({Q_h})} \to I$. Hence, {$Z_{S'}$} is $\ell$-proper trivially. {For an illustration of the update, see Figure~\ref{fig:relabel}.}
    

\begin{figure}[h]
    \centering
    \begin{tikzpicture}[scale=0.6]

        \begin{scope}
            \node[scale=1.2] at (-2.5, 0) {$F$};
            \node[scale=1.2] at (-2.5, -3) {$M$};

            \foreach \i/\x in {0/0, 2/3, 3/4.5, 4/6, 6/9} {
                \node[graph-vert = {black}{0.09cm}] (v\i) at (\x, 0) {};
            }
            \node[graph-vert = {VioletRed}{0.09cm}, label={above:\small $h$}] (v1) at (1.5,0) {};
            \node[graph-vert = {VioletRed}{0.09cm}, label={above:\small $u_h$}] (v5) at (7.5,0) {};

            \foreach \i in {0,...,5} {
                \pgfmathtruncatemacro{\j}{\i + 1}
                \draw[thick] (v\i) -- (v\j);
            }
            \draw[thick, path fading = west] (v0) -- ++(-1,0);
            \draw[thick, path fading = east] (v6) -- ++(1,0);

            \draw[dashed, RoyalBlue, thick] (v1) to [bend left=35] node[above, text=black] {\small $\ell$} (v5);

            \draw[thick] (-0.75, -3) -- (9.75, -3);
            
            \draw[thick, path fading = west] (-0.75, -3) -- ++(-1, 0);
            \draw[thick, path fading = east] (9.75, -3) -- ++(1, 0);

            \foreach \x in {-0.75, 0.75, 2.25, 3.75, 5.25, 6.75, 8.25, 9.75} {
                \draw[thick] (\x, -3) -- (\x, -2.85);
            }

            \foreach \i/\x in {0/0, 1/1.5, 2/3, 3/4.5, 4/6, 5/7.5, 6/9} {
                \draw[-{Stealth[scale=1.2]}, dashed, RoyalBlue, thick, shorten >=2pt, shorten <=2pt] (v\i) -- (\x, -2.85);
            }
        \end{scope}

        \draw[ultra thick, black, -{Stealth[scale=1.5]}] (11, -1.5) -- (12.5, -1.5);

        \begin{scope}[xshift=14.5cm, >=latex]
            \node[scale=1.2] at (-2.5, 0) {$F$};
            \node[scale=1.2] at (-2.5, -3) {$M$};

            \draw[thick] (-0.75, -3) -- (9.75, -3);
            
            \draw[thick, path fading = west] (-0.75, -3) -- ++(-1, 0);
            \draw[thick, path fading = east] (9.75, -3) -- ++(1, 0);
            
            \foreach \x in {-0.75, 0.75, 2.25, 3.75, 5.25, 6.75, 8.25, 9.75} {
                \draw[thick] (\x, -3) -- (\x, -2.85);
            }

            \node[graph-vert = {black}{0.09cm}] (r_v0) at (0,0) {};
            \draw[thick, path fading = west] (r_v0) -- ++(-1,0);
            
            \draw[-{Stealth[scale=1.2]}, dashed, RoyalBlue, thick, shorten >=2pt, shorten <=2pt] (r_v0) -- (0, -2.85);

            \node[graph-vert = {black}{0.09cm}] (r_v2) at (3,0) {};
            \node[graph-vert = {black}{0.09cm}] (r_v3) at (4.5,0) {};
            \node[graph-vert = {black}{0.09cm}] (r_v4) at (6,0) {};
            
            \draw[thick] (r_v2) -- (r_v3) -- (r_v4);
            
            \draw[black, thick, decorate, decoration={brace, amplitude=6pt, mirror}] 
                (2.8,-0.2) -- (6.2,-0.2) node [midway, below=8pt] {\small $Q_h$};

            \draw[thick] (2.25, 2.65) -- (6.75, 2.65);
            
            \draw[thick, path fading = west] (2.25, 2.65) -- ++(-1, 0);
            \draw[thick, path fading = east] (6.75, 2.65) -- ++(1, 0);
            
            \foreach \x in {2.25, 3.75, 5.25, 6.75} {
                \draw[thick] (\x, 2.65) -- (\x, 2.5);
            }
            \node at (4.5, 3.1) {\small $I$};
            
            \draw[-{Stealth[scale=1.2]}, dashed, RoyalBlue, thick, shorten >=2pt, shorten <=2pt] (r_v2) -- (3, 2.5);
            \draw[-{Stealth[scale=1.2]}, dashed, RoyalBlue, thick, shorten >=2pt, shorten <=2pt] (r_v3) -- (4.5, 2.5);
            \draw[-{Stealth[scale=1.2]}, dashed, RoyalBlue, thick, shorten >=2pt, shorten <=2pt] (r_v4) -- (6, 2.5);

            \node[graph-vert = {black}{0.09cm}] (r_v6) at (9,0) {};
            \draw[thick, path fading = east] (r_v6) -- ++(1,0);
            
            \draw[-{Stealth[scale=1.2]}, dashed, RoyalBlue, thick, shorten >=2pt, shorten <=2pt] (r_v6) -- (9, -2.85);

        \end{scope}

    \end{tikzpicture}
    \caption{Illustration of the graph modification and relabelling process. \textbf{Left:} The initial state before modification. The top path belongs to the graph $F$ and the bottom infinite ruler represents the target mapping space $M$. The dashed downward arrows indicate the initial labelling $Z$, mapping vertices from $F$ into consecutive slots on $M$. The inner path $Q_h$ spans the vertices strictly between the focal vertices $h$ and $u_h$ (separated by distance $\ell$). \textbf{Right:} The state after the update. The focal vertices $h$ and $u_h$ are removed from $F$, fragmenting the graph (leaving completely empty gaps where they previously connected the fragments). The labelling $Z$ is updated such that the vertices of the inner path $Q_h$ are mapped (relabelled) to a new space $I$ as indicated by the upward dashed arrows.}
    \label{fig:relabel}
\end{figure}
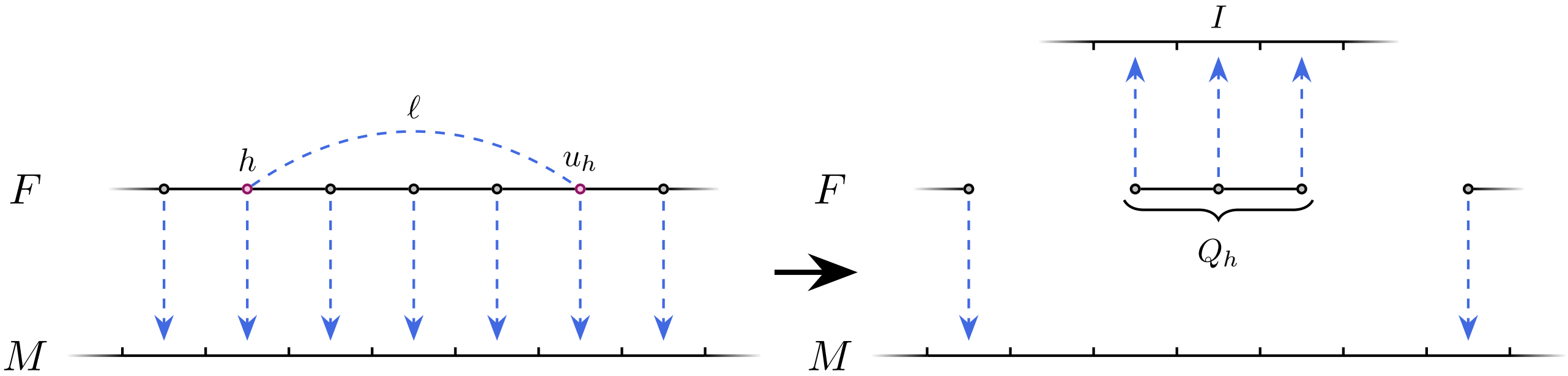
    
\end{proof}

\section{Graph Framework. Proofs}
\label{sec:graph-framework-proofs}

This section is dedicated to the proofs of all claims and theorems stated in Section~\ref{sec:graph-framework}. We start with useful properties of the surplus function in Section~\ref{sec:surplus-facts}. In Section~\ref{sec:base-operations-proofs} we prove the above-mentioned
claims and theorems.

\subsection{Surplus Properties}
\label{sec:surplus-facts}

\begin{fact}[\cite{DKN21}, Submodularity of surplus]
    \label{fc:surplus-submodular}
    $\surp$ is a submodular function. Namely,
    \[
        \forall A, B \subseteq V,\quad \surp(A \cup B) + \surp(A \cap B) \le \surp(A) + \surp(B).
    \]
\end{fact}

{Below, we state Facts \ref{fc:surplus-union}---\ref{fc:maximal-critical} that will be proved in Appendix \ref{sec:missed-proofs}.}

\begin{restatable}{fact}{SurplusUnion}
    \label{fc:surplus-union}
    For any $A, B \subseteq V$ we have: $\surp(A \cup B) \ge \surp(A) - (D + 1) |B|$.
\end{restatable}

Next, we note that if a set $X$ has bounded surplus $\surp(X) \leq \beta |X|$, then its size is bounded
by $|V_F| / (c - D - \beta - 1)$, where $c$ is the expansion parameter of the outer graph and $D$ is
the maximum degree of the graph $F$.

\begin{restatable}{fact}{SizeofDeficit}
    \label{fc:size-deficit}
    Let graph $G \coloneqq (V, E)$ be an $(r, c)$-expander, let $\beta \ge 0$, let $F \coloneqq (V_F,
    E_F)$ be a graph of degree at most $D < c - \beta - 1$ embedded in $G$. If $X \subseteq V$ satisfies
    $|X| \le r$ and $\surp(X) \le \beta |X|$.
    Then 
    \[
        |X| \le \frac{|V_F|}{c - D - \beta - 1}.
    \]
\end{restatable}

Next, we show a discrete continuity property of the surplus function with respect to the graph $F$. Intuitively, this property ensures that removing a single vertex from $F$ changes the surplus by only a bounded amount.

\begin{restatable}{fact}{DeleteVertexSurplus}
    \label{fc:deleting-set}
    Let $G \coloneqq (V, E)$ be a graph, and let $F \coloneqq (V_F, E_F)$ be a graph with maximum degree
    at most $D$. Let $\map\colon F \hookrightarrow G$ be an embedding, and let $u \in V_F$. Let $\tilde\map$ denote the restriction of $\map$ to the subgraph $F \setminus
    \{u\}$. Then, for every subset $X \subseteq V$, we have:
    \[
        \surp[D, \tilde\map](X) \in [\surp[D, \map](X) - 2D, \surp[D, \map](X) + 2].
    \] 
    
    Furthermore, if $\map(\neig_{F}(u) \sqcup \{u\}) \cap X = \varnothing$, then deleting $u$ yields the tighter bound:
    \[
        \surp[D, \tilde\map](X) \in [\surp[D, \map](X), \surp[D, \map](X) + 2].
    \]
\end{restatable}

Next, we introduce the notion of critical sets. Roughly, a set is called critical if its surplus achieves the
lowest possible value, i.e. $|X| \le r$ and $\surp(X) = -d(X)$. 
We show that these sets exhibit good structural properties: the
union of any two critical sets is also critical, and we can determine the surplus of their intersection.

\begin{restatable}{fact}{MaximalCritical}
    \label{fc:maximal-critical}
    Let $G \coloneqq (V, E)$ be an $(r, D + 3)$-expander, let $U \subseteq V$, and let $d$ be a
    $p$-defect for $p \ge 0$. Let $F \coloneqq (V_F, E_F)$ be a graph with maximum degree at most $D$ and
    size $|V_F| \le r$. Let $\map\colon F \hookrightarrow G$ be an $(r, D, U, d)$-acceptable
    embedding. If $X$ and $Y$ are critical sets, then:
    \begin{itemize}
        \item $X \cup Y$ is also a critical set;
        \item $\surp(X \cap Y) = \max(\surp(X), \surp(Y))$.
    \end{itemize}
\end{restatable}

\subsection{Basic Operations}
\label{sec:base-operations-proofs}

\subsubsection{Add an arbitrary vertex to the image of the embedding. Proof of~\autoref{th:extend_by_isolated_vertex}}

Recall the statement of~\autoref{th:extend_by_isolated_vertex}.

\addisolatedvertex*

    Let $F'$ be the union of $F$ and an isolated vertex $h$. We show that there exists a vertex $u \in V \setminus \map(V_F)$ such that the
    extended mapping $\map_u$ (defined by $\map_u(h) = u$) remains {$(r, D, I^s_{\map}, 0)$}-acceptable for $F'$. Assume, for the sake of contradiction, that no such vertex exists. This means that for every
    candidate $u \in V \setminus \map(V_F)$, the extension $\map_u$ fails to be {$(r,D, I^s_{\map}, 0)$}-acceptable. Consequently,
    for each such $u$, there must exist a witness set $X_u \subseteq {I_{\map_u}^s \subseteq I_\map^s}$ of size at most $r$ whose surplus drops below zero: $\surp[D, \map_u](X_u) < 0$. Let us fix an arbitrary such set $X_u$ for every $u \in V \setminus \map(V_F)$.
    
    Recall that $F'$ is a union of $F$ and an isolated vertex.
    \begin{itemize}
        \item $\surp[D, \map](X_u) \leq \surp[D, \map_u](X_u) + 2$;
        \item If $\surp[D, \map](X_u) = \surp[D, \map_u](X_u) + 2$ then $u \in X_u$;
        \item {If $\surp[D, \map](X_u) > \surp[D, \map_u](X_u)$ then $u \in X_u \sqcup \neig_G(X_u)$.}
    \end{itemize}

    {The first inequality follows from Fact~\ref{fc:deleting-set}. The third inequality holds since if $u \notin X_U \sqcup \neig_G(X_u)$, then $\surp[\map](X_u) = \surp[\map_u](X_u)$. The second equality holds since the only way surplus can increase by $2$ after removal of $u$ from $F'$ is if only both terms $|\Gamma_G(X_u) \setminus \map(F')|$ and $|\map(F') \cap X_u|$ increased by $1$. The latter term increases if and only if $u \in X_u$.}
    
    Combining these observations with $\surp[D, \map_u](X_u) \le -1$, we get
    $\surp[D, \map](X_u) \leq 1$. Also, $u$ lies in $X_u \sqcup \neig_G(X_u)$, and if $u \notin X_u$, then $\surp[D, \map](X_u) = 0$.

    By the pigeonhole principle, either the set of vertices $u$ with $\surp[D, \map](X_u) = 0$ or the
    set of vertices  with $\surp[D, \map](X_u) = 1$ has size at least $(n - |V_{F'}|)/2 \ge n/2 - r{/2}$.
 
    First, suppose there are at least $n / 2 - r{/2}$ vertices $u \in V \setminus \map(V_F)$ satisfying
    $\surp[D, \map](X_u) = 0$. Let $Y_0$ be the union of these specific witness sets: 
    \[
        Y_0 \coloneqq \bigcup_{\substack{u \in V \setminus \map(V_F) \\ \surp[D, \map](X_u) = 0}} X_u.
    \]
    As we proved above, every such $u$ satisfies $u \in X_u \sqcup \neig_G(X_u)$. Thus, the set of
    vertices $u \in V \setminus \map(V_F)$ that satisfy $\surp[D, \map](X_u) = 0$  is contained in $Y_0 \sqcup \neig_G(Y_0)$. 
    
    Recall the definition of a critical set from~\autoref{fc:maximal-critical} for $d = 0$. As $Y_0$ is a union of critical sets $X_u$, $Y_0$ is also  critical due to~\autoref{fc:maximal-critical}. In other words, $|Y_0| \leq r$ and $\surp[D, \map](Y_0) = 0$. Expanding the
    definition of surplus, we conclude
    \begin{align*}
        \frac{n}{2} -\frac{r}{2} &\leq |Y_0 \sqcup \neig_G(Y_0)| \leq |Y_0| + |\neig_G(Y_0)| \\
                        &\leq|Y_0| + |\Gamma_G(Y_0) \setminus \map(F)| + r \\
                        &\leq |Y_0| + \left( \surp[D, \map](Y_0) + D|Y_0| + |Y_0| \right) + r \\
                        &= 0 + (D+2)|Y_0| + r \leq (D+4)r,
    \end{align*}
    so $n \leq (2D+{9})r$, which contradicts the statement of~\autoref{th:extend_by_isolated_vertex}.

    Lastly, assume that there are at least $n/2 - r{/2}$ vertices $u \in V \setminus \map(V_F)$
    satisfying $\surp[D, \map](X_u) = 1$. Let $u_1, \ldots, u_r$ be arbitrary $r$ such vertices {(note that $r \leq n/2 - r/2$ as $(2D+9)r < n$)}. Let us define
    \[
        Y_1 \coloneqq \bigcup_{i=1}^{r} X_{u_i}.
    \]
    As $\surp[D, \map](X_{u_i}) = 1 \neq 0$, we proved above that $u_i \in X_{u_i}$
    for all $i\in [r]$. Hence, $\{u_1, \ldots, u_r\} \subseteq Y_1$ and thus $|Y_1| \geq r$.  In order to conclude a contradiction, it remains for us to prove by induction on $k \in [r]$ that the partial union $S_k
    \coloneqq \bigcup_{i=1}^{k} X_{u_i}$ satisfies $|S_k| \le r/2$ and $\surp[D, \map](S_k) \le
    k$.
    
    \begin{itemize}
        \item \emph{The Base of Induction ($k=1$):} By definition, $\surp[D, \map](S_1) = \surp[D, \map](X_{u_1}) = 1$. Combining that with Fact~\ref{fc:size-deficit} we get $|S_1| = |X_{u_1}| \le r / 2$.
        \item \emph{The Inductive Step ($k \to k + 1$):} Assume $|S_k| \le r/2$ and $\surp[D, \map](S_k) \le
            k$. By submodularity of surplus (Fact~\ref{fc:surplus-submodular}) we have
            \begin{align*}
              \surp(S_{k + 1})
                &= \surp(S_k \cup X_{u_{k + 1}}) \\
                &\le \surp(S_k) + \surp(X_{u_{k + 1}}) - \surp(S_{k} \cap X_{u_{k + 1}}) \\
                &\le k + 1 - \surp(S_{k} \cap X_{u_{k + 1}}).
            \end{align*}
            For any $u \in V \setminus \map (V_F)$, it holds $|X_{u}| \le r$, so the size of $S_{k} \cap X_{u_{k + 1}}$ is at most $r$ as well. So, $\surp[D, \map](S_{k} \cap X_{u_{k + 1}}) \geq 0$, as $\map$ is $(r, D, I_\map^s, 0)$-acceptable. Thus, 
            $\surp(S_{k + 1}) \le k + 1$.

            Now let us bound the size of $S_{k+1}$. By induction hypothesis it holds that $|S_k| \leq r/2$. Also, by Fact~\ref{fc:size-deficit} we have $|X_{u_{k+1}}| \leq r/2$ due to $|X_{u_{k+1}}|, |V_F| \leq r$ and $ \surp[D, \map](X_{u_{k+1}}) = 1$. So $S_{k+1} = S_k \cup X_{u_{k+1}}$ has size at most $r$. As $u_i \in X_{u_i}$ for all $i \in [k]$, the set $S_{k+1}$ contains $\{u_1,
            \ldots, u_{k+1}\}$. So, $k+1 \leq |S_{k+1}| \leq r$ and $\surp[D,
            \map](S_{k+1}) \leq k+1 \le |S_{k+1}|$. Hence, applying~\autoref{fc:size-deficit} for $\beta = 1$ we conclude
            that $|S_{k + 1}| \le r / 2$.
    \end{itemize}

\subsubsection{Attach a Leaf. Proof of~\autoref{th:embedding-add-leaf}}

Recall the statement of~\autoref{th:embedding-add-leaf}.

\attachaleaf*

Let $h \in \map(V_F) \cap U$ and let $F'$ be the graph obtained by attaching a leaf $u$ to $\mapinv(h)$ in $F$. We need to show that there exists $a \in \neig(h) \setminus \map(V_F)$ such that the extension $\map'\colon F' \hookrightarrow G$ given by
$$\begin{cases}
    \map'(w) = \map(w), \quad \text{for all } w \in V_F\\
    \map'(u) = a.
\end{cases}$$
is $(r, D, U, d)$-acceptable.

Let us first show that $\neig(h) \setminus \map(V_F)$ is not empty, meaning that there is at least one candidate to play the role of $a$. As $h \in U$, we have $\surp{}_{, \map}(\{h\}) \ge -d(h) \geq -p$. Hence, 
\[|\Gamma_{G}(\{h\}) \setminus  \map(V_F)| - \bigl(D-\deg_F \mapinv (h)\bigl) - |\map(V_F)  \cap \{h\}| \geq -p.\] 
Recall that the maximal degree in $F$ is at most $D -p$, thus $(D - \deg_F \mapinv(h)) \geq p$, and hence
\[|\Gamma_{G}(\{h\}) \setminus  \map(V_F)| \geq |\map(V_F) {\cap} \{h\}|.\]
Since $\Gamma_{G}(\{h\}) \setminus \map(V_F) = \neig(\{h\}) \setminus \map(V_F)$ and $|\map(V_F) \cap \{h\}| =
1$, we conclude that
$|\neig(h) \setminus \map(V_F)| \geq 1$.

Next, consider an arbitrary vertex $a \in \neig(h) \setminus \map(V_F)$ and set $\map'(u) = a$.
If $\map'$ is $(r, D, U, d)$-acceptable, then we are done. So, we can assume for a contradiction that $\map'$ is not $(r, D, U, d)$-acceptable. Hence, there exists a set $X \subseteq U$ of size at most $r$ such that $\surp{}_{, \map'}(X) < -d(X)$. Let us call that set {\it $a$-critical}. Let us prove below that every $a$-critical set $X$ satisfies 
\begin{equation}
    h \not\in  X \text{ and }a \in \Gamma(X).
    \label{eq:_property_of_X}
\end{equation}

Recall that for every $X \subseteq U$ of size at most $r$ we have $\surp(X) \geq -d(X)$. Hence, it is sufficient for us to show~\eqref{eq:_property_of_X} for every $X$ for which {$\surp{}_{, \map'}(X) - \surp{}_{, \map}(X) < 0$ holds.}

Let us give a lower bound on $\surp{}_{, \map'}(X) - \surp{}_{, \map}(X)$ for an arbitrary $X \subseteq U$ of size at most $r$. In Table~\ref{tb:add-vertex}, we bound the change of the quantities $|\Gamma(X) \setminus \map(V_F)|$, $- \sum\limits_{v \in X} (D - \deg_F(\mapinv(v)))$, $-|\map(V_F) \cap X|$, and $\surp(X)$ that happens when $\map$ is substituted by its extension $\map'$. Note that in the columns for $- \sum\limits_{v \in X} (D - \deg_F(\mapinv(v)))$ and $-|\map(V_F) \cap X|$ we calculate the change exactly, while in the column for $|\Gamma(X) \setminus \map(V_F)|$ we lower bound it. Hence, the surplus $\surp$ decreases by at most $1$ in all cases, and that may only happen only for sets $X$ that do not contain $h$. Moreover, note that a surplus may decrease for a set $X$ only if $a \in
\Gamma(X)$. Indeed, if $a \notin \Gamma(X)$, then  $|\Gamma(X) \setminus \map(V_F)|$ does not decrease at all, implying $\surp[D, \map'](X) \geq -d(X)$ due to the Table~\ref{tb:add-vertex}. 

\begin{table}[h]
    \centering
    \begin{tabularx}{1.0\textwidth}{
        | p{2.5cm}
        | >{\centering\arraybackslash}X
        | >{\centering}p{4.2cm}
        | >{\centering\arraybackslash}X
        | >{\centering\arraybackslash}X|}
        \hline %
          & $|\Gamma(X) \setminus \map(V_F)|$ & $ -\sum\limits_{v \in X} (D - \deg_F(\mapinv(v)))$
          & $-|\map(V_F) \cap X|$ & $\surp(X)$ \\
        \hline
        $h, a \in X$ & $\geq-1$ & $=2$ & $=-1$ & $\geq~~ ~0$ \\
        \hline
        $h \in X, a \notin X$ & $\geq-1$ & $=1$ & $=~~~0$ & $\geq~~~0$ \\
        \hline
        $h \notin X, a \in X$ & $\geq-1$ & $=1$ & $=-1$ & $\geq -1$ \\
        \hline
        $h, a \notin X$ & $\geq-1$ & $=0$ & $=~~~0$ & $\geq -1$ \\
        \hline
    \end{tabularx}
    \caption{The changes of different quantities after the extension of the embedding.}
    \label{tb:add-vertex}
\end{table}

Let us show that every $a$-critical set is also critical for $\map$, as defined in~\autoref{fc:maximal-critical}. Indeed, by~\autoref{tb:add-vertex} $\surp{}_{, \map'}(X) - \surp{}_{, \map}(X) \geq -1$ for all $X \subseteq U$ of size at most $r$. Also, for every $a$-critical set $X$ we have $\surp{}_{, \map'}(X)< -d(X) \leq \surp{}_{, \map}(X)$. Hence, $\surp{}_{, \map}(X) = -d(X)$.

Let $X_a$ denote the union of all $a$-critical sets. By~\autoref{fc:maximal-critical}, $X_a$ is critical. As all $a$-critical sets satisfy~\eqref{eq:_property_of_X}, the set $X_a$ satisfies~\eqref{eq:_property_of_X} as well.

The above analysis can be applied to all $a \in \neig(h) \setminus \map(V_F)$. Let $Y \coloneqq \cup_{a \in \neig(h) \setminus \map(V_F)} X_a$. Then, by~\autoref{fc:maximal-critical} $Y$ is critical. Moreover, $h \not\in Y$ and $(\neig(h) \setminus \map(V_F)) \subseteq \Gamma(Y)$. 

By~\autoref{fc:size-deficit}, $|Y| \leq r/2$ and, hence, the set $Y' \coloneqq Y \cup \{h\}$ satisfies $Y' \subseteq U$ and $|Y'|\leq r$. It remains for us to show a contradiction --- let us prove that $\surp{}_{, \map}(Y') < -d(Y')$. Indeed, notice that
\begin{align*}
&\bullet \quad \Gamma_{G}(Y') \setminus \map(V_F) = \Gamma_{G}(Y) \setminus \map(V_F) && \textcolor{gray}{\text{(the neighbourhood of $Y'$ in the unembedded}} \\
& && \textcolor{gray}{\text{part is the same as the neighbourhood of $Y$);}} \\
&\bullet \quad \map(V_F) \cap Y' = \bigl(\map(V_F) \cap Y\bigr) \sqcup \{h\} && \textcolor{gray}{\text{($Y'$ is $Y$ plus $h$, moreover $h \in \map(V_F)$).}}
\end{align*}
Hence, 
\begin{align*}
\surp[D, \map](Y')
&= \surp[D, \map](Y) - \bigl(D - \deg_F(\mapinv(h))\bigr) - 1 && \textcolor{gray}{\text{(expanding the contribution of $h$ to the surplus)}} \\
&\leq - \bigl(D -\deg_F(\mapinv(h))\bigr) - 1 && \textcolor{gray}{\text{(due to $\surp[D, \map](Y) \leq 0$)}} \\
&\leq - p - 1 && \textcolor{gray}{\text{(bound on the degree from the theorem statement)}} \\
&< -d(Y') && \textcolor{gray}{\text{(by definition $d(\ldots) \leq p$)}}.
\end{align*}

\subsubsection{Remove a Leaf. Proof of~\autoref{thm:embedding-delete-leaf}}

Recall the statement of \autoref{thm:embedding-delete-leaf}.

\deletealeaf*

Denote $u \in V_F$ to be the adjacent vertex to $v$ in $F$.

For any $X \subseteq V$, we will show that $\surp{}_{, F'}(X) \geq \surp{}_{, F}(X)$. Unfolding the definition of the surplus, we obtain
\begin{align*}
    \surp{}_{, F'}(X) - \surp{}_{, F}(X) & = |\Gamma_G(X) \setminus \map(F')| - |\Gamma_G(X) \setminus \map(F)| \\
    &\quad - \left(\sum_{x \in X} (D - \deg_{F'} x) + |\map(F') \cap X|\right) \\
    &\quad +  \left(\sum_{x \in X} (D - \deg_{F} x) + |\map(F) \cap X|\right) \\
    &= \mathds{1}[\map(v) \in \Gamma_G(X)] + \sum_{x \in X} (\deg_{F'} x - \deg_F x) + \mathds{1}[\map(v) \in X] \\ 
    &= \mathds{1}[\map(v) \in \Gamma_G(X)] - \mathds{1}[\map(u) \in X] - \mathds{1}[\map(v) \in X] + \mathds{1}[\map(v) \in X] \\ 
    &= \mathds{1}[\map(v) \in \Gamma_G(X)] - \mathds{1}[\map(u) \in X] \geq 0,
\end{align*}
where the last inequality holds as $u$ and $v$ are adjacent and, so, $\map(u) \in X$ implies $\map(v) \in \Gamma(X)$.

\subsubsection{Connect by a Path. Proof of~\autoref{th:embedding-add-path}}

Recall the statement of \autoref{th:embedding-add-path}.

\connectvertices*

By iteratively applying~\autoref{th:embedding-add-leaf} to $F$, we can attach a leaf $w$ to $t$, as well as a path of length $z - (2h+2) \geq 1$ starting at $t'$ and ending at a new vertex $w'$. It then remains to show that we can connect $w$ and $w'$ with a path of length $2h+1$, where
\begin{itemize}
    \item $w$ and $w'$ are leaves in $F$ and
    \item $|V_F| \leq r/4$.
\end{itemize}

Let $T$ denote an arbitrary  rooted tree such that
\begin{itemize}
    \item the root of $T$ has degree at most $D - p - 1$;
    \item every non-root vertex has degree at most $D - p$;
    \item every leaf that is not the root of $T$ is at height $h$ from the root;
    \item the number of leaves in $T$ is $\lceil \varepsilon n\rceil$.
\end{itemize}
Notice that such a tree exists as $\lceil \varepsilon n\rceil \leq (D - p - 1)^h$.

We build two isomorphic copies of $T$ rooted at $w$ and $w'$. We can do so by repeatedly applying~\autoref{th:embedding-add-leaf} that attaches leafs, growing the isomorphic copy of $T$ out of $w$
and $w'$ layer-by-layer. Let  $T$ and $T'$ denote these subtrees in $F$ correspondingly. Let $L$ and $L'$
denote the sets of leaves of $T$ and $T'$, respectively.

Notice that $|\map(L)| = |\map(L')| = \lceil \varepsilon n \rceil$. Since $G$ is $\varepsilon$-good there
is at least one edge between $\map(L)$ and $\map(L')$. Choose an arbitrary pair $u \in L$, $u' \in L'$
such that $(\map(u), \map(u')) \in E(G)$. Then, add an edge $(u, u')$ to the graph $F$ and notice that
this does not decrease the surplus $\surp(X)$ for all $X \subseteq V$, hence our embedding is still $(r,
D, U, d)$-acceptable. Now vertices $t, t'$ are connected via a path
\[
    P \coloneqq (t \overset{1}{\to} w \overset{h}{\to} u \overset{1}{\to} u' \overset{h}{\to} w'
    \overset{z-(2h+2)}{\longrightarrow} t')
\]
of length $z$.

\begin{figure}[h]
    \centering
    \begin{tikzpicture}
    \pic[shift = {(-9, 2.8)}] {af-tree = {s}{0.15cm}};

    \foreach \v in {s, s1, s2, s11, s12, s21, s22}{
        \ifthenelse{\equal{\v}{s11}}{}{ \draw[thick] (\v) -- (\v1); }
        \draw[thick] (\v) -- (\v2);
    }

    \node at (-11, 2.4) {$T$};
    \path (s222) ++(-0.2, -0.2) coordinate (st);
    \path (s112) ++(0.2, -0.2) coordinate (en);
    \draw[
        decorate,
        decoration = {brace, amplitude = 3pt, mirror}]
        (st) -- (en)
        node[midway, below = 5pt] {$\varepsilon n$};

    \draw[thick, scale = 1, shift = {(1, 0)}]
        plot[smooth, tension = 0.7] coordinates {
            (-4, 2.5) (-3, 3) (-2, 2.8) (-0.8, 2.5) (-0.5, 1.5) (0.5, 0)
            (0, -2) (-1.5, -2.5) (-4, -2) (-3.5, -0.5) (-5, 1) (-4, 2.5)
        };
    \node at (1, -0.16) {\small $G$};

    \pic[shift = {(-1.3, 1.3)}, scale = 0.25] {af-tree = {a}{0.09cm}};
    \node[above right] at (a) {\small $w$};
    
    \node[graph-vert = {black}{0.09cm}] (f1) at (-2, 2) {};
    \node[graph-vert = {black}{0.09cm}] (f2) at (-2.2, 2.5) {};
    \node[graph-vert = {black}{0.09cm}] (f3) at (-1.5, 2.3) {};
    \node[graph-vert = {black}{0.09cm}] (f4) at (-0.3, 2.2) {};
    \node[above] at (f3) {\small $t$};

    \draw[thick] (f1) -- (f2);
    \draw[thick] (f2) -- (f3);
    \draw[thick] (f3) -- (f4);
    
    \draw[good-path] (f3) -- (a);
    
    \draw[good-path] (a) -- (a2);
    \draw[good-path] (a2) -- (a21);
    \draw[good-path] (a21) -- (a211);

    \foreach \v in {a1, a11, a12, a22}{
        \ifthenelse{\equal{\v}{a11}}{}{ \draw[RoyalBlue, densely dashed] (\v) -- (\v1); }
        \draw[RoyalBlue, densely dashed] (\v) -- (\v2);
    }
    \draw[RoyalBlue, densely dashed] (a) -- (a1);
    \draw[RoyalBlue, densely dashed] (a2) -- (a22);
    \draw[RoyalBlue, densely dashed] (a21) -- (a212);

    \pic[yscale = -1, shift = {(-0.5, 1.8)}, scale = 0.25] {af-tree = {b}{0.09cm}};
    \node[below right] at (b) {\small $w'$};

    \node[graph-vert = {black}{0.09cm}] (f5) at (-1, -2) {};
    \node[below] at (f5) {\small $t'$};
    \node[graph-vert = {black}{0.09cm}] (f6) at (-1.8, -1.7) {};
    \node[graph-vert = {black}{0.09cm}] (f7) at (-2, -2) {};
    \node[graph-vert = {black}{0.09cm}] (f8) at (-1.9, -2.2) {};

    \draw[thick] (f5) -- (f6);
    \draw[thick] (f5) -- (f7);
    \draw[thick] (f5) -- (f8);
    
    \draw[good-path] (f5) -- (b);
    
    \draw[good-path] (b) -- (b1);
    \draw[good-path] (b1) -- (b12);
    \draw[good-path] (b12) -- (b122);

    \draw[good-path] (b122) -- (a211);

    \foreach \v in {b2, b11, b21, b22}{
        \ifthenelse{\equal{\v}{b11}}{}{ \draw[RoyalBlue, densely dashed] (\v) -- (\v1); }
        
        \draw[RoyalBlue, densely dashed] (\v) -- (\v2);
    }
    \draw[RoyalBlue, densely dashed] (b) -- (b2);
    \draw[RoyalBlue, densely dashed] (b1) -- (b11);
    \draw[RoyalBlue, densely dashed] (b12) -- (b121);

    \node[below] at (a211) {\small $u$};
    \node[above] at (b122) {\small $u'$};
\end{tikzpicture}
    \caption{The tree $T$ and the image of $\map(F)$ the moment we find the path $P$.}
    \label{fig:connect-vertices}
\end{figure}
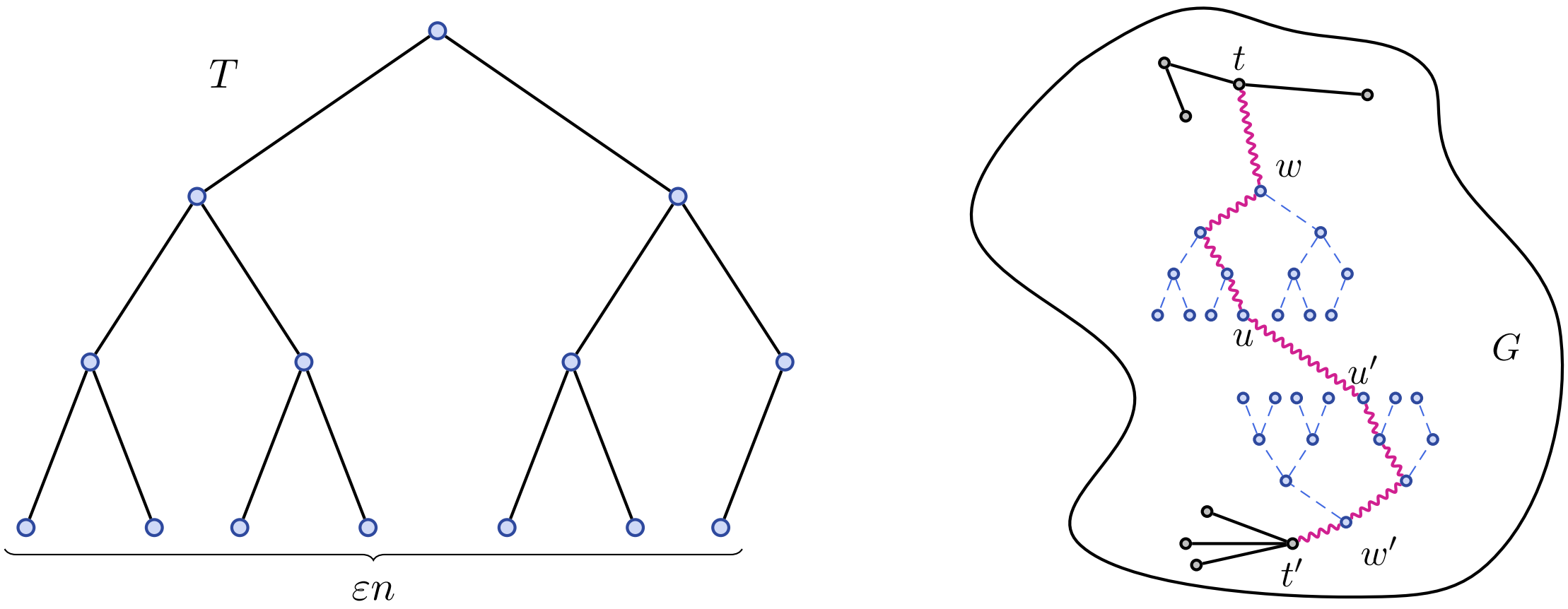
To conclude the proof, we repeatedly apply \autoref{thm:embedding-delete-leaf} to truncate all auxiliary branches from trees $T$ and $T'$. Starting from leafs, we cut the trees down to the root until all that remains is the path $P$. The theorem guarantees that our embedding remains $(r, D, U, d)$-acceptable.



\subsubsection{%
    Add a Specified Vertex to the Image of the Embedding.
    Proofs of~\autoref{th:embedding-add-vertex} and~\autoref{cl:embedding-add-vertex}
}
\label{proof:addvertex2image}
Recall the statements of \autoref{th:embedding-add-vertex} and \autoref{cl:embedding-add-vertex}.

\addvertextoimage*

\claddvertextoimage*

\paragraph{{Proof of Theorem~\ref{th:embedding-add-vertex}.}} Notice that of $w \in \operatorname{Im} \map$ we can set $F_w = F$ and $\map_w = \map$ and we are done. So, assume that $w \not \in \operatorname{Im} \map$.

Let us start with a simple case $|V_F| \leq s$. Let $F_w$ be obtained by adding an isolated vertex $w'$ to $F$ and set $\map_w$ to be the extension of $\map$ to $F_w$ given by $\map(w') \coloneqq w$. From the definition of the surplus and expansion, for every non-empty $X$ of size at most $r$ we have $\surp[D, \map_w](X)\geq (c - (D+1))|X| - 2|V_{F_w}| > 0$, as needed. Below, we assume that $|V_F| \geq s+1$.

We would like to introduce a new isolated vertex $w'$ in $F$ and set $\map(w') \coloneqq w$. However, as
we add $w$ to the embedding the surplus of some sets may decrease. As a consequence, some 
subsets may attain negative surplus, meaning that $\map$ is not $(r, D)$-acceptable anymore. To fix
that we construct the graph $F_w$ in a way that all these subsets will contain some vertex outside of $I_{\map_w}$, ensuring that $\map_w$ is $(r,D)$-acceptable. 

Let us now describe our plan. We construct both graph $F_w \coloneqq (V_{F_w}, E_{F_w})$ and embedding
$\map_{w}$ iteratively. At the start of the process we set $\map^0 \coloneqq \map$ and $F^0 \coloneqq
F$. At the beginning of $i$-th iteration step we maintain $\map^{i-1}$ to be $(r, D, I_{\map^{i-1}}, d^{i-1})$-acceptable
for the defect function $d^{i-1}$ that is zero everywhere except for at most one vertex $u_i \in I_{\map^{i-1}}$. At the beginning of the process, this property is satisfied for $u_1 = w$. 

Recall that $s$-star is the tree whose only non-leaf vertex has degree $s$. During the $i$-th iteration step, we construct {$(\map^i, F^i, d^i, u_{i+1})$ from $(\map^{i-1}, F^{i-1}, d^{i-1}, u_i)$} by
\begin{itemize}
    \item adding a new $s$-star $Q$ to $F^{i-1}$,
    \item extending $\map^{i-1}$ to $Q$ in a way that $u_i$ is the inner vertex of $\map^i(Q)$,
    \item choosing a vertex $u_{i+1}$ and constructing the new defect function $d^{i}$ that is zero everywhere except $u_{i+1}$.
\end{itemize}


{We stop the process at the end of step $i$ if one of the following conditions holds.}
\begin{itemize}
    \item $\map^i$ is {$(r, D, I^s_{\map^i}, 0)$}-acceptable.  
    \item $u_{i+1}$ lies in the image of the embedding $\map^i(V_{F^i})$. 
    \item None of the above conditions is satisfied and $i = \left\lfloor \frac {|V_F|}{s+1}\right\rfloor$.
\end{itemize}

We will show that the third stopping condition is never achieved. If the process stops due to the first or the second condition, we set $\varphi_w \coloneqq \varphi^i, F_w \coloneqq F^i$. Notice that if the process stopped due to the first stopping condition then both $w \in \Img \map_{w}$ and $|V_{F^i}| \leq 2\cdot|V_F|$ hold and, hence, the proof of~\autoref{th:embedding-add-vertex} is completed.
On the other hand, the special case when the process stops due to the second stopping condition needs a small additional work. We use~\autoref{th:embedding-add-leaf} to attach leaves to $u_{i+1}$ until its degree in $F_w$ is at least $s$, which implies that $u_{i+1}$ is not a part of $I_{\map_w}^s$. Since $u_{i+1}$ was the only vertex with positive defect, all vertices from $I_{\map_w}^s$ has zero defect and, hence, the embedding $\map_{w}^s$ is $(r, D)$-acceptable. Then both $w \in \Img \map_{w}$ and $|V_{F^i}| \leq 2\cdot|V_F|+s$ hold and, hence, the proof of~\autoref{th:embedding-add-vertex} is completed.

\paragraph{Initialization.} Initially, set $F^0 \coloneqq F$, $\map^0 \coloneqq \map$, $u_1 \coloneqq w$,
and the defect function $d^0$ is zero everywhere except $d^0(u_1) = 1$.

\paragraph{Iteration assumption.} At the beginning of the $i$-th iteration we assume that the following
properties hold 
\begin{itemize}
    \item $|V_{F^{i-1}}| \le 2 |V_F|$;
    \item there exists $u_i \in I_{\map^{i-1}}^s \setminus \map(V_{F^{i-1}})$ such that $d^{i-1}(u_i) = 1$;
    \item $d^{i-1}(v) = 0$ for all $v \in I_{\map^{i-1}}^s \setminus \{u_i\}$;
    \item $\map^{i-1}$ is $(r, D, I_{\map^{i-1}}^s, d^{i-1})$-acceptable.
\end{itemize}

\paragraph{$i$-th iteration.}
First, we set $\map^{i} \coloneqq \map^{i-1}, F^i \coloneqq F^{i-1}$ and update $F^i$, $\map^i$: we introduce a new isolated vertex $v_i$ in $F^i$ and set $\map^i(v_i)
\coloneqq u_i$. Note that, for a set $X \subseteq I_{\map^i}^s$: 
\begin{itemize}
    \item $|\Gamma_{G}(X) \setminus \map^i(V_{F^i})|$ decreases by $1$ iff $u_i \in \Gamma_{G}(X)$;
    \item $\sum\limits_{v \in X} (D - \deg_F((\map^i)^{-1}(v)))$ does not change, since we do not change
        the edge set of $F^i$;
    \item $|\map^i(F) \cap X|$ increases by $1$ iff $u_i \in X$.
\end{itemize}
Summarising:
\begin{itemize}
    \item $\surp[D, \map^i](X) \ge 0$ for all $X \subseteq I_{\map^i}^s \setminus (\{u_i\} \sqcup \neig_G(u_i))$ of size at most $r$.
    \item $\surp[D, \map^i](X) \ge -1$ for all $X \subseteq I_{\map^i}^s \setminus \{u_i\}$ of size at most $r$ satisfying $u_i \in \neig_G(X)$. 
    \item $\surp[D, \map^i](X) \ge -3$ for all $X \subseteq I_{\map^i}^s$ of size at most $r$ containing $u_i$.
\end{itemize}

Due to the above bounds on $\surp$, the sets $X \subseteq I_{\map^i}^s$ that do not contain $u_i$ satisfy
$\surp[D, \map^i](X) \ge -1$. Notice that $\map^i$ is $(r, D, I_{\map^i}^s, \tilde d)$-acceptable with 3-defect $\tilde d$ defined by
$$\tilde d(v) = \begin{cases}
    3, \quad v = u_i\\
    1, \quad v \in \neig(u_i) \\
    0, \quad \text{otherwise.}
\end{cases}$$

Let us choose $u_{i+1}$ below.
Let $X_1, \ldots, X_k \subseteq I_{\map^i}^s \setminus \{u_i\}$, $k\geq0$, be all sets with $\surp(X) =
-1$. If $k = 0$, let $u_{i+1} \in \neig(u_i) \cap I_{\map^i}^s$ be an arbitrary vertex. This set is not
empty as
\[
    |\neig(u_i) \cap I_{\map^i}^s| \geq |\neig(u_i) \setminus \Img{\map^i}| = |\Gamma(u_i) \setminus
    \Img{\map^i}| \geq \surp(\{u_i\}) + (D - \deg ((\map^i)^{-1}(u_i))) \geq p-1 \geq 2.
\] 
Otherwise, recall the definition of a critical set from~\autoref{fc:maximal-critical}. Notice that $X_1,
\ldots,  X_k$ are critical in that sense for $U = I_{\map^{i}}$ and $d = \tilde d$. Hence, $\surp(X_1
\cap \ldots \cap X_k) = -1$. As $\surp(\varnothing) = 0$, we conclude that the intersection $X_1 \cap
\ldots \cap X_k$ is not empty. Let us define $u_{i+1}$ to be an arbitrary vertex from $X_1 \cap \ldots
\cap X_k$. 

Recall that $\map^i$ is $(r, D, I_{\map^i}^s,
\tilde d)$-acceptable. However, $\tilde d$ has $|\neig(u_i)|+1$ non-zero values.
Let $d^i$ be the $p$-defect that has just two non-zero values: $d^i(u_i) \coloneqq 3$ and
$d^i(u_{i + 1}) \coloneqq 1$. Then, $\map^i$ is $(r, D, I_{\map^i}^s,
d^i)$-acceptable. 

To finish the iteration of our process we simply attach $s$ leaves to the vertex $u_i$ using~\autoref{th:embedding-add-leaf} for embedding $\map^i$ and defect function $d^i$. We can apply the
theorem as $|V_{F^i}| \le 2|V_F| \leq r/10$ since we did at most $|V_F| / (s+1)$
iterations of the process and every iteration adds at most $s$ vertices, each having degree at most $s\leq D$.
Theorem~\ref{th:embedding-add-leaf} updates the embedding $\map^i$ keeping it $(r, D, I_{\map^i}^s,
d^i)$-acceptable and the vertex $u_i$ attains degree $s$ in $F^i$ and, hence, $u_i \notin I_{\map^i}^s$. Note that the defect function $d^i$ restricted on $I_{\map^i}^s$ now has just one vertex $u_{i + 1}$
with the non-zero value $1$. So, we reach the required conditions that we had before the iteration. The
number of vertices in $F^i$ increased by $s+1$ compared to $F^{i-1}$.


Informally, we proceed to the next iteration if $u_{i + 1} \notin \map^i(V_{F^i})$. The formal stopping conditions are as follows.

\paragraph{Stopping conditions.} If after $i$-th iteration is completed, one of the following conditions is satisfied, then we stop the process.
\begin{itemize}
    \item $\map^i$ is $(r, D)$-acceptable. (In this case we set $F_w \coloneqq F^i, \map_w \coloneqq \map^i$, and the proof is finished.)
    \item $u_{i + 1}$ lies in $\map^i(V_{F^i})$. (This is a special case that we
        will consider at the end of the proof.)
    \item None of above conditions is satisfied and $i = \left\lfloor \frac {|V_F|}{s+1}\right\rfloor$. (However, the next claim shows that this stopping condition never happens.)
\end{itemize}
 
\begin{claim}
\label{cl:bounded_number_of_steps}
    The third stopping condition never happens.
\end{claim}

\begin{proof}[Proof of~\autoref{cl:bounded_number_of_steps}]
    Let us note here that~\autoref{cl:bounded_number_of_steps} will also be used later to conclude~\autoref{cl:embedding-add-vertex}.

    {For the sake of contradiction, assume that after completing $t \coloneqq \lfloor|V_F| / (s+1)\rfloor \in\{1, \ldots, \lfloor \frac{r}{20(s+1)} \rfloor\} $ iterations, neither the first nor the second stopping condition has been met.}
    
    Consider the end of $t$-th iteration. Note that the sequence of embeddings $\map^0, \map^1, \map^2, \ldots, \map^t$ constructed in the process satisfies the following monotonicity property that is a corollary of~\autoref{cl:add-3-path} proved in the appendix.

\begin{claim}
    \label{cl:mono}
    For any $0 \leq i \leq t-1$ and $X \subseteq V$,
    \[
        \surp[D, \map^i](X) \geq \surp[D, \map^{i+1}](X).
    \]
(Here $\map^i$ and $\map^{i+1}$ are the embeddings constructed at the end of steps $i$ and $i + 1$, respectively.)
\end{claim}


    In order to prove~\autoref{cl:bounded_number_of_steps}, it is enough for us to show that
    there exists a set $H \subseteq {I_{\map}^s}$ such that
    \begin{itemize}
        \item $t \le |H| \leq r$ and
        \item $\surp[D, \map^t](H) < 0$
    \end{itemize}
    (notice that the set ${I_\map^s}$ is used here instead of ${I_{\map^t}^s}$). Indeed, the process had $t$ iterations, so $|V_{F^t}| =|V_F| + (s+1)t$ and $|V_F| \leq (s+1)t + s \leq (2s+1)t$. Thus,~\autoref{fc:size-deficit} applied with $\map^t$ and $\beta=0$ gives 
    \[|H| \le \frac{|V_F| + (s+1)t}{c - D - 1}  \leq \frac{(3s+2)t}{3s+7}< t,\] which is a contradiction.

    At the end of step $1 \leq i \leq t$ there exists a set $Y_i \subseteq {I_{\map^{i}}^s}$ of size at most $r$, containing $u_{i+1}$, and with negative surplus $\surp[D, \map^{i}](Y_{i})<0$, since otherwise the process would stop\footnotemark\footnotetext{Note that for $i = 0$ even though there are no sets with negative surplus $\surp[D, \map^{i}]$ inside ${I_{\map^{i}}^s}$, we still run the first iteration, so that the vertex $w$ gets into the embedding.} ~by the end of step $i$ with the first stopping condition. We define 
    \[H_j \coloneqq \bigcup\limits_{i = 1}^{j} Y_i.\] 
    
    Notice that
    $|H_t| \geq t$ as $u_2, \ldots, u_{t+1}\in H_t$. Also, $|Y_i| \leq r/2$, for every $i \in [t]$ by~\autoref{fc:size-deficit}. As $t < r/2$, there exists $1 \leq k \leq t$ such that $t \leq |H_k| \leq r$. Let us set $H \coloneqq H_k$. Hence, it remains for us to show that $\surp[D, \map^t](H_k)<0$. By~\autoref{cl:mono}, it suffices to show $\surp[D, \map^{k}](H_k)<0$. Let us show by induction on $j \in [k]$ that $\surp[D, \map^{j}](H_j)<0$:

    \emph{Base $j = 1$}. As $H_1 = Y_1$, we have $\surp[D, \map^1](H_1) = -1$. 

    \emph{Induction step $j \to j + 1$}. By induction hypothesis, $\surp[D, \map^{j}](H_j) < 0$. So, by Fact~\ref{fc:size-deficit}, $|H_j| \leq r/2$. Also, due to~\autoref{cl:mono}, the same inequality holds for step $j+1$, i.e. $\surp[D, \map^{j+1}](H_j) < 0$. As $\map^j$ is $(r, D, {I_{\map^{j}}^s}, d^j)$-acceptable, for every subset, $X \subseteq
    Y_{j+1}$ it holds that $\surp[D, \map^{j+1}](X) \ge -1$. Applying that to $X = H_j \cap Y_{j+1}$ we get $\surp[D, \map^{j+1}](Y_{j+1}) - \surp[D, \map^{j+1}](H_j \cap Y_{j+1}) \leq 0${, since $\surp[D, \map^{j+1}](Y_{j+1}) < 0$}. Combining that with~\autoref{fc:surplus-submodular} we conclude
    \begin{align*}
    \surp[D, \map^{j+1}](H_{j + 1}) 
    &{= \surp[D, \map^{j+1}](H_{j} \cup Y_{j+1})} \\
    &\le \surp[D, \map^{j+1}](H_{j}) + \surp[D, \map^{j+1}](Y_{j + 1}) - \surp[D, \map^{j+1}](H_{j} \cap Y_{j + 1}) \\
    &\le \surp[D, \map^{j+1}](H_{j}) < 0.
\end{align*}
\end{proof}

\paragraph{Concluding the proof of Theorem~\ref{th:embedding-add-vertex}. The special case.}

To finish the proof we need to deal with the special case when after $i$-th iteration we have $u_{i + 1}
\in \map^i(V_{F^i})$. Set $\map_w \coloneqq \map^i$ and $F_w \coloneqq F^i$. We need to make a last specific update to the graph $F_w$ and
embedding $\map_w$, so {that} they satisfy all the needed requirements of~\autoref{th:embedding-add-vertex}.
We attach $s - \deg_{F_w}(\mapinv_w(u_{i + 1}))$ leaves to $\mapinv_w(u_{i + 1})$ using~\autoref{th:embedding-add-leaf} and extend embedding
$\map_w$ correspondingly. We can do that, as $u_{i + 1} \in {I_{\map_w}^s}$. Attaching the leaves achieves $u_{i + 1} \notin {I_{\map_w}^s}$. Also, by~\autoref{th:embedding-add-leaf},
$\map_w$ remains $(r, D, {I_{\map_w}^s}, d^i)$-acceptable where $d^i$ is zero everywhere except for $u_{i + 1}$. Therefore,
$\map_w$ is {$(r, D, I_{\map_w}^s, 0)$}-acceptable and that concludes the proof. 

\paragraph{Proof of~\autoref{cl:embedding-add-vertex}.}
To prove~\autoref{cl:embedding-add-vertex} we start the process from the proof of~\autoref{th:embedding-add-vertex}. By~\autoref{cl:bounded_number_of_steps}, the process takes $i \leq |V_F|/3$ steps until
reaching either the first or the second stopping conditions. We set $\map_w \coloneqq \map^i$ and $F_w \coloneqq F^i$. At this
stage, $F_w$ is the disjoint union of $F$ and $i$ 3-vertex paths $Q_1, \ldots, Q_i$. Recall that
$|V_F| \le \frac{n}{20 \ell}$, $\ell = \lceil 2\log_2 n + 5 \rceil$ and $n$ is large. So, by pigeonhole principle there exist disjoint segments
$S_1, S_2, \ldots, S_i \subseteq M$ such that 
\begin{itemize}
    \item $|S_j| = 3$, for every $j \in [i]$;
    \item $\Mundist(S_j, S_k) \geq \ell$, for every distinct $j, k \in [i]$;
    \item $\Mundist(S_j, \numb(V_F)) \geq \ell$, for every $j\in [i]$; 
\end{itemize}
One can clearly extend $\numb$ to $F_w$ in a way that maps $V_{Q_j}$ to $S_j$ for all $j \in[i]$. Also, this extension is $\ell$-proper due to the definition of sets $S_1, \ldots, S_i$. So, if the process from~\autoref{th:embedding-add-vertex} stops due to the first stopping condition, then we are done. In what remains we solve the case when it stops due to the second stopping condition.

Assume that the process stopped and the vertex
$u_{i+1}$ lies in $ \map_w(V_{F_w})$. In that case we describe a different strategy compared to~\autoref{th:embedding-add-vertex}.

{Denote $v \coloneqq \mapinv_w(u_{i+1})$. As $u_{i + 1} \in I_{\map_{w}}^2$ then $v$ has at most $1$ neighbour in $F_w$.} So,
wlog, we assume that there is no vertex $b \in V_{F_w}$ attached to $v$ such that $\Mdist(v, b) = 1$. 
As $\numb$ is $\ell$-proper, then for every $h \in V_{F_w}$ we have either $\Mdist(v, h) \ge \ell$ or $\Mdist(v, h) \leq 0$. {Note that $\deg_{F_w} v \in \{0, 1\}$. First, let us deal with the case $\deg_{F_w} v = 1$.}

Consider two cases.
\begin{enumerate}
    \item There are no vertices ${q} \in V_{F_w}$ such that $\Mdist(v, {q}) = \ell$, then attach a leaf $h$ to
        $v$ by~\autoref{th:embedding-add-leaf}. Hence, $\map_w$ is $(r, D)$-acceptable now, as in the proof of~\autoref{th:embedding-add-vertex}. Also, we
        set $\numb(h) \coloneqq a$ where $a = \numb(v) + 1$ if $\numb(v) < m$ or $a = 1$ if $\numb(v) =
        m$. Hence, there are no vertices $r \in V_{F_w}$ such that $\Mdist(h, r) < \ell$.
    \item There is a vertex $r \in V_{F_w}$ such that $\Mdist(v, r) = \ell$. Let us add a path of length $\ell$ between $v$ and $r$ by~\autoref{th:embedding-add-path}. As a result, the mapping $\map_w$ will be $(r,
        D)$-acceptable. Also, we extend $\numb$ to the path in a natural way, for a vertex $z$ on the path set $\numb(z) \coloneqq \numb(v) + \Mdist(v, z)$. 
\end{enumerate}
    In both cases, the size of $V_{F_w}$ is at most $2|V_F|
        + \ell$.

Finally, in the remaining case where $\deg_{F_w} \mapinv_w(u_{i+1}) = 0$, we simply apply the preceding strategy independently in both directions. Consequently, the size of the resulting graph is bounded by $|V_{F_w}| \leq 2|V_F| + 2\ell$.

\subsubsection{Clean-up. Proof of Theorem \ref{th:embedding-cleanup-framework}}

Recall the statement of the \autoref{th:embedding-cleanup-framework}.

\embeddingcleanup*


We begin by analyzing the effect of removing a subset $A \subseteq V_F$ from $F$. Observe that ${I_{\map_{A}}^s \setminus I_{\map}^s} \subseteq \map(\neig_{F}(A) \sqcup A)$. Suppose that $\surp[D, \map_A](X_A) < 0$ for some subset $X_A \subseteq {I_{\map_{A}}^s}$. This yields three properties. First, $\vert{}X_A \setminus {I_\map^s}\vert{} \leq \vert{}\map(\neig_F(A) \sqcup A)\vert{} \leq (D+1)\vert{}A\vert{}$. Second, by~\autoref{fc:deleting-set}, we have $\surp[D, \map](X_A) < 2D \vert{}A\vert{}$. Third, \autoref{fc:deleting-set} also implies that $\surp[D, \map](X) \leq \surp[D, \map_A](X)$ for any $X \subseteq V$ disjoint from $\map(\neig_{F}(A) \sqcup A)$. Consequently, we must have $X_A \cap \map(\neig_{F}(A) \sqcup A) \neq \varnothing$. Otherwise, we would have $X_A \subseteq {I_\map^s}$ and $\surp[D, \map](X_A) < 0$, which contradicts the assumption that $\map$ is {$(r, D, I_\map^s, 0)$}-acceptable.

Motivated by these observations, we construct the set $S$ as follows. We call a vertex $u \in V_F$ \textit{bad} if there exists a set $X_u \subseteq V$ of size at most $r$ satisfying:
\begin{itemize}
    \item $X_u \cap \map(\neig_{F}(u) \sqcup \{u\}) \neq \varnothing$;
    \item $\surp[D, \map](X_u) < 2D k$;
    \item $|X_u \setminus {I_{\map}^s}| \le (D + 1) k$.
\end{itemize}

In what follows, we show that the set $S \coloneqq \{u \in V_F \mid u \text{ is not bad}\}$, satisfies all the properties required by~\autoref{th:embedding-cleanup-framework}.

Let us show that, for every subset $S' \subseteq S$ of size at most $k$, $\map_{S'}$ is {$(r,D, I^s_{\map_{S'}}, 0)$}-acceptable. Assume for a contradiction that there exists a set $X \subseteq {I_{\map_{S'}}^s}$ satisfying $|X| \leq r$ and $\surp[D, \map_{S'}](X) < 0$. As shown at the beginning of this proof, this negative surplus implies that $|X \setminus {I_{\map}^s}| \le (D + 1) k$, $X \cap \map(\neig_{F}(S') \sqcup S') \neq \varnothing$, and $\surp[D, \map](X) < 2D k$. Since $X \cap \map(\neig_{F}(S') \sqcup S') \neq \varnothing$, there exists a vertex $u \in S'$ satisfying $X \cap \map(\neig_{F}(u) \sqcup \{u\}) \neq \varnothing$. Thus, $u$ is bad witnessed by the set $X_u \coloneqq X$ --- this contradicts to $S' \subseteq S$, since $S$ does not contain bad vertices.

To complete the proof of~\autoref{th:embedding-cleanup-framework}, it remains to show that $|S| \geq 0.9|V_F|$. Let $u_1, \dots, u_\ell$ enumerate all bad vertices in $V_F$, and for each bad vertex $u_j$, let $X_{u_j} \subseteq V$ be the set witnessing its badness. Assume, for a contradiction, that $\ell \geq |V_F| / 10$. 

For every $i \in [\ell]$, we define
\[Y_i \coloneqq \bigcup_{j=1}^{i} X_{u_j}.\]
Observe that for all $j \le i$, the intersection $Y_i \cap \map(\neig_{F}(u_j) \sqcup \{u_j\})$ is non-empty. {Note that $\deg_F h \leq D$ for any $h \in V_F$. Thus, for any $h \in \mapinv(Y_i) \cap V_F$, there are at most $D + 1$ distinct $j \leq i$, such that $h \in \neig_F(u_j) \sqcup \{u_j\}$, implying}
\begin{equation}
    |Y_i| \ge \frac{i}{D + 1}.
    \label{eq:size_of_Y_s}
\end{equation}
In particular, for $i=\ell$,  we get $|Y_\ell| \ge \frac{\ell}{D+1} \ge \frac{|V_F|}{10(D + 1)}$. 

It is sufficient for us to prove $\surp(Y_\ell) \le 2(D + 1)^2 k {\ell}$. Indeed, if this upper bound holds, then~\eqref{eq:size_of_Y_s} gives
$$\surp(Y_\ell) \le 2(D + 1)^2 k \ell \le 2(D + 1)^3 k |Y_\ell|.$$
By Fact~\ref{fc:size-deficit}, that restricts the size of the set to $|Y_\ell| < \frac{|V_F|}{10(D + 1)}$ --- a contradiction.

We prove a stronger statement by induction on $i \in [\ell]$: $|Y_i| \le r / 2$ and $\surp(Y_i) \le 2(D+1)^2 k i$.

\

\emph{The Base of Induction ($i=1$):} We have $Y_1 = X_{u_1}$. By the definition of a bad vertex, $\surp(X_{u_1}) < 2Dk < 2(D+1)^2 k$. By~\autoref{fc:size-deficit} we have $|Y_1| \leq \frac{r}{c - D - 2(D+1)^2 - 1} \leq \frac{r}{3(D + 1)^3 k - D - 2(D+1)^2 - 1} \leq r/2$.

\

\emph{The Inductive Step ($i \to i+1$):} Assume that $|Y_i| \le r / 2$ and $\surp(Y_i) \le 2(D + 1)^2 k i$. By~\autoref{fc:size-deficit}, we also have $|X_{u_{i + 1}}| \le r / 2$. Using the submodularity of the surplus function (~\autoref{fc:surplus-submodular}), we obtain:
\begin{align*}
  \surp(Y_{i + 1}) &= \surp(Y_i \cup X_{u_{i + 1}}) \\
                  &\le \surp(Y_i) + \surp(X_{u_{i + 1}}) - \surp(Y_i \cap X_{u_{i + 1}}) \\
                  &< 2(D+1)^2 k i + 2Dk - \surp(Y_i \cap X_{u_{i + 1}}) \\
                  &\le 2(D+1)^2 k i + (D+1)^2 k - \surp(Y_i \cap X_{u_{i + 1}}).
\end{align*}

Note that the surplus $\surp(Y_i \cap X_{u_{i + 1}})$ may actually be negative. As $Y_i \cap X_{u_{i + 1}}$ does not necessarily lie in $I_\map^s$ and so the fact that $\map$ is $(r, D, I^s_\map, 0)$-acceptable does not guarantee $\surp(Y_i \cap X_{u_{i + 1}}) \ge 0$. However, we will show that the part of $Y_i \cap X_{u_{i + 1}}$  outside of $I_\map^s$ is small.

Consider the partition of $Y_i \cap X_{u_{i + 1}}$ into two disjoint sets: $T_1 \coloneqq Y_i \cap X_{u_{i + 1}} \cap I_{\map}^s$ and $T_2 \coloneqq (Y_i \cap X_{u_{i + 1}}) \setminus I_{\map}^s$. Since the embedding $\map$ is $(r, D, I_\map^s, 0)$-acceptable, we know $\surp(T_1) \ge 0$. Furthermore, by the definition of $X_{u_{i + 1}}$ for a bad vertex, we have $|T_2| \le |X_{u_{i+1}} \setminus I_\map^s| \le (D + 1) k$. Applying~\autoref{fc:surplus-union}, we deduce
\[\surp(Y_i \cap X_{u_{i + 1}}) \ge \surp(T_1) - (D+1)|T_2| \ge 0 - (D + 1)^2 k = -(D + 1)^2 k.\]

Substituting this lower bound back into our inequality for $\surp(Y_{i + 1})$ gives
\begin{align*}
  \surp(Y_{i + 1}) &\le 2(D + 1)^2 k i + (D + 1)^2 k - \bigl(-(D + 1)^2 k\bigr) \\
                  &= 2(D + 1)^2 k i + 2(D + 1)^2 k \\
                  &= 2(D + 1)^2 k (i + 1).
\end{align*}

It remains only to verify that $|Y_{i+1}| \leq r/2$. By ~\eqref{eq:size_of_Y_s}, we have
\[\surp(Y_{i + 1}) \le 2(D + 1)^2 k (i + 1) \stackrel{\eqref{eq:size_of_Y_s}}{\le} 2(D + 1)^3 k |Y_{i + 1}|.\]
By~\autoref{fc:size-deficit}, this implies $|Y_{i + 1}| \le \frac{r}{3(D + 1)^3 k - D - 2(D+1)^3 \cdot k - 1} \leq r/2$, which completes the inductive step.

\section{Proof of~\autoref{th:ham-path-bipartie-res-lower-bound}}
\label{sec:extended_theorem}

{In this section we prove the lower bound on the size of the resolution refutation of the $\THam[G][n]$ formula, where $G$ is a bipartite graph with the following properties. $G$ has $n$ vertices, $G$ is a $(10^{-4} \cdot n, 3 \cdot 10^3)$-vertex expander, and for any two subsets of vertices in different parts of $G$ of size at least $10^{-5} \cdot n$, there is an edge between them.}

{The proof is a little modification of the proof of \autoref{th:main-res-lower-bound}.}

\begin{proof}[Proof of~\autoref{th:ham-path-bipartie-res-lower-bound}]
    We would like to apply Delayer's strategy from the proof of~\autoref{th:main-res-lower-bound} to the graph $G$ from~\autoref{th:ham-path-bipartie-res-lower-bound}. Notice that $G$ satisfies a weaker property than needed in the proof of~\autoref{th:main-res-lower-bound}: for any two subsets of vertices $X, Y \subseteq V(G)$ of size at least $10^{-5} \cdot n$ there exist an edge between $X$ and $Y$ only under additional assumption that $X$ and $Y$ actually lie in the different parts of $G$. So it is sufficient for us to show that every time Delayer needs to apply that property, the sets $X$ and $Y$ are actually from different parts. Notice that this property is only needed to apply~\autoref{th:embedding-add-path}. 
    
    Consider any time step Delayer applies~\autoref{th:embedding-add-path} to build a path of length $s$ between two vertices $u, v \in V(F)$, where $s = \Mundist(\numb(u), \numb(v))$.
    Then, inside the proof of~\autoref{th:embedding-add-path} we build balanced trees $T_u$ and $T_v$ rooted at $u$ and $v$ respectively. We set $L_u$ and $L_v$ to be the leaves of the corresponding trees and, in the proof of~\autoref{th:embedding-add-path} Delayer wants to find an edge between $X \coloneqq \map(L_u)$ and $Y \coloneqq \map(L_v)$. Notice that, for all $x \in L_u$, the distance from $x$ to $u$ in $T_u$ is the same. Similarly, for all $y \in L_v$, the distance from $y$ to $v$ in $T_v$ is the same. Moreover, 
    \[d_{T_u}(u, X) + d_{T_v}(v, Y)= s-1.
    \]
    So, $\map(X)$ and $\map(Y)$ indeed lie in different parts of $G$ if the following property holds: $s$ is even iff $\map(u)$ and $\map(v)$  lie in the same part of $G$.
    Hence, denoting $V_1$ and $V_2$ to be the two vertex parts of $V(G)$, as
    \[s = \Mundist(\numb(u), \numb(v)) = |\numb(u) - \numb(v)| \bmod 2,\] it is sufficient for us to show that delayer can maintain the following property throughout the game: 
    \begin{equation}
        \text{for every }w \in V_F\text{, }\numb(w)\text{ {is even if and only if} }\map(w) \in V_2.
        \label{eq:1.4_property}
    \end{equation}
    In what remains we show that Delayer can additionally maintain~\eqref{eq:1.4_property} throughout her winning strategy on $G$. 

    Notice that Delayer only adds vertices to $F$ as a part of her query-specific responses. First, in the case Prover queries position $i \in [m]$, Delayer can add new vertices to $F$ in several different ways. If she adds vertices to $F$ by attaching a leaf (i.e.~\autoref{th:embedding-add-leaf}) or connecting two vertices by a path (i.e.~\autoref{th:embedding-add-path}) then~\eqref{eq:1.4_property} is maintained automatically as $G$ is bipartite and $\numb$ is $\ell$-proper. So, it remains to consider the case when Delayer adds an isolated vertex $h$ to $F$. In that case, Delayer extends $\map$ to $h$ by~\autoref{th:extend_by_isolated_vertex}. In order to maintain~\eqref{eq:1.4_property}, Delayer needs that $\map(h) \in V_{i \bmod 2}$. If that is not the case, let us slightly change the Delayers strategy --- Delayer attaches a leaf $h'$ to $h$ in $F$ extends $\map$ to it by~\autoref{th:embedding-add-leaf}. As $G$ is bipartite, $\map(h') \in V_{i \bmod 2}$. Notice that $h$ is also a leaf to $h'$, so let Delayer remove $h$ from $F$ and contract $\map$ correspondingly, due to~\autoref{thm:embedding-delete-leaf}. This makes $h'$ to be the new isolated vertex in $F$, instead of $h$. However, Delayer also achieves $\map(h') \in V_{i \bmod 2}$, preserving~\eqref{eq:1.4_property}, and, thus, continues the rest of her response as usual --- as described in the proof of~\autoref{th:main-res-lower-bound}. 
    
    Now, suppose that Prover queries some vertex. Then, Delayer uses~\autoref{cl:embedding-add-vertex} to extend $F$, $\map$, and $\numb$. Let us explain that inside of the proof of~\autoref{cl:embedding-add-vertex} we can additionally achieve that the extended $\numb$ satisfies \eqref{eq:1.4_property}. Recall that $F$ is extended by a set of isolated 3-vertex paths and, possibly, a leaf. As $\numb$ is $\ell$-proper and $G$ is bipartite, extending $\numb$ to the new leaf {maintains}~\eqref{eq:1.4_property}. So, we only need to extend $\numb$ to the disjoint paths of length $3$ in a way that maintains~\eqref{eq:1.4_property}. {In~\autoref{cl:embedding-add-vertex}, we argue that we can map $|V_F|/3$ 3-vertex paths to $M$, so that they are $\ell$ distance apart from each other and from $\Img \numb$. Let us show that we can map them in a way that satisfies \eqref{eq:1.4_property} as well. We embed 3-vertex paths one by one. At each step, there are at least $n - 2|V_F| \cdot (2\ell) \geq \frac{4}{5}n$ vertices at distance $\ell$ from already embedded path-graph. As $\frac{4}{5} n > \frac{3}{4}n$, there is a free segment $[i, i + 3]$. We map the current path to either $[i, i + 2]$ or $[i + 1, i + 3]$ in a way that maintains~\eqref{eq:1.4_property}, and this completes the proof.}

    Lastly, consider the final clean-up from~\autoref{th:main-res-lower-bound}. Notice that during that step Prover possibly deletes some vertices and relabels the indices of some path $Q_h$ of length less than $\ell$. Thus, our aim is to slightly change the relabeling step in a way that guarantees~\eqref{eq:1.4_property}. This can be achieved in the same way as in the paragraph above. Namely, we are searching for a segment $S$ of $|Q_h|+1$ subsequent unoccupied indices of $M$. Due to the Pigeonhole principle, such a segment exists as $n$ is large, $|Q_h|+1 \leq \ell$, and $|F| \leq n/(10\ell)$. Then, based on the desired parity of the indices of $I(Q_h)$, we either map the path $Q_h$ to the first $|Q_h|$ indices of the segment $S$ or to the last $|Q_h|$ indices.
\end{proof}

\section{Efficient Proofs}
\label{sec:some-bounds}

In this section, we prove upper bounds on the index-width and the size of a resolution refutation. For this, we use a standard connection between the index-width and the size of a resolution refutation:

\begin{restatable}{proposition}{IndexWidthSize}
  \label{prop:index-width-size}
  If~$\THam[G][m]$ (or $\DHam[G][m]$, $\IHam[G][m]$) admits an index-width-$w$ resolution refutation, then it admits a
  size-$\poly(n, m)^w)$ resolution refutation where $n$ is the number of vertices in $G$.
\end{restatable}

Hence, when index-width is constant, we have a resolution refutation of polynomial size. This proposition is stated in some form in \cite{Kraj95-book, Pud00}. For completeness, we also prove it in Section~\ref{sec:indexwidthsize}.

Let us prove an upper bound on the index-width of a resolution refutation of $\DHam[G][n]$ where $G$ is a bipartite graph with an odd number of vertices. 

\begin{proposition}
    Let $G \coloneqq (V, E)$ be a bipartite graph with $n$ vertices, where $n$ is odd. Then, $\DHam[G][n]$ admits a resolution refutation of index-width $3$.
\end{proposition}
\begin{proof}
 As we described in Section~\ref{sec:prover--delayer}, it is sufficient to devise a winning strategy for Prover with memory $3$ in the game for $\DHam[G][n]$. The idea behind the proof is that two adjacent vertices of the cycle lie in different parts of $G$, so because the length of the cycle is odd, the parity check fails.

Prover starts by querying variables that encode $D(1)$ and $D(2)$. If there is no edge between $D(1)$ and $D(2)$, then Prover immediately wins. Otherwise, Prover iterates $i=3, 4, \ldots, n$ and does the following each step. First, it queries $D(i)$. If there is no edge between $D(i)$ and $D(i - 1)$, then he wins. If there is an edge, then he forgets $D(i - 1)$ and continues. By induction we have that $D(i)$ lies in the same part as $D(1)$ if and only if $i$ is odd. Thus, after completing iterations, $D(n)$ and $D(1)$ are in the same parts of $G$, implying that there is no edge between them, yielding a win for Prover.
\end{proof}

Using Proposition~\ref{prop:index-width-size}, we immediately obtain

\begin{corollary}
\label{cor:oddpolysize}
    Let $G \coloneqq (V, E)$ be a bipartite graph with $n$ vertices, where $n$ is odd. Then, $\DHam[G][n]$ admits a resolution refutation of polynomial size.
\end{corollary}

{Note that the trivial upper bound on index-width for the formula $\THam[G][m]$ is $\max\{n, m\}$. We observe that in some situations we can improve it to $O(n/\log n)$ or even constant.}

Let us first show that in the Prover-Delayer game on a disconnected graph for $\THam$ Prover has efficient strategy. A similar result was proved in \cite{1925663}, Theorem $10.4.3$.

\begin{proposition}
    \label{prop:fham-disconnected}
    Let $G \coloneqq (V, E)$ be a disconnected graph. Then {$\THam[G][m]$} admits a resolution refutation of index-width $4$ for any $m \geq 2$. 
\end{proposition}

\begin{proof}
    We show a Prover's winning strategy in Prover-Delayer game on $G$ with memory $4$, as defined in Section~\ref{sec:formulas-proofs}.

    Let $u, v\in V$ belong to different components inside $G$. Let $H$ denote the component containing $u$.

    \begin{enumerate}
        \item Prover queries a pointer $I(u)$, Delayer replies with $\ell$ and Prover stores $(u, \ell)$ in his memory. Similarly, Prover queries a pointer $I(v)$, Delayer replies with $r$ and Prover stores $(v, r)$ in his memory. If either $\ell = r$ then injectivity is violated. Wlog, assume $\ell < r$.
        
        \item While $\ell + 1 < r$ do the following steps.
            \begin{enumerate}
                \item Prover queries $\dir(\ell + 1)$, obtaining some vertex $x$.
                \item If $x  \in V(H)$ then, first, Prover forgets $\dir(\ell)$, and, second, we update $\ell \coloneqq \ell + 1$; otherwise
                    there is no edge between $\dir(\ell)$ and $\dir(\ell + 1)$ and the edge-consistency
                    axiom is falsified.
            \end{enumerate}
        \item {Upon reaching $r = \ell + 1$, we have}
            $\dir(\ell) \in V(H)$ and $\dir(r) \not\in V(H)$. Since $(\dir(\ell), \dir(r)) \notin E$, the
            edge-consistency axiom for the consecutive positions $\ell, \ell + 1$ is falsified.
    \end{enumerate}
    
    During the first step Prover remembers $4$ values. While position $\ell$ shifts to the right,
    Prover needs to remember at most $3$ values at the same time. Hence the index-width is $4$.
\end{proof}

As a consequence, Proposition~\ref{prop:index-width-size} gives us

\begin{corollary}
\label{cor:discon}
    Let $G \coloneqq (V, E)$ be a disconnected graph. Then {$\THam[G][m]$} admits a resolution refutation of polynomial size for any $m \geq 2$. 
\end{corollary}
A similar corollary was also obtained in \cite{1925663}, Corollary $10.4.4$.

In contrast, for the direct encoding $\DHam$ Delayer can always keep the play inside a single connected
component, and the complexity of refuting the formula is exactly the maximum complexity of refuting it on
one of the components. This intuition is formalized in the next proposition.

\begin{proposition}
    \label{prop:dham-components}
    Let $G$ be a graph on $n$ vertices that is a disjoint union of graphs
    $G_1$ and $G_2$. Let $w \geq 4$ be integer. For every {$m \geq 2$} if formula $\DHam[G][m]$ has a
    resolution refutation of index-width at most $w$ then  both $\DHam[G_1][m]$ and $\DHam[G_2][m]$ have a resolution
    refutation of index-width at most $w+1$. Also, if both $\DHam[G_1][m]$ and $\DHam[G_2][m]$ have a resolution
    refutation of index-width at most $w$ then $\DHam[G][m]$ has a
    resolution refutation of index-width at most $\max(3, w+1)$.
\end{proposition}

\begin{proof}
    Let us first show that if $\DHam[G][m]$ has a resolution
    refutation of index-width $w$ then both $\DHam[G_1][m]$ and $\DHam[G_2][m]$ have a resolution refutation of
    index-width $w$.
    
    For contradiction, assume that either $\DHam[G_1][m]$ or $\DHam[G_2][m]$ does not have a resolution
    refutation of index-width $w$. Wlog assume that $\DHam[G_1][m]$ does not have a resolution refutation of
    index-width $w$. Thus, Delayer has a winning strategy for $\DHam[G_1][m]$ that allows her to play
    infinitely long against any Prover's strategy in Prover-Delayer game for $\DHam[G]$ with memory size $w$.  In contrast to Prover-Delayer game for $\THam$, in Prover-Delayer game for $\DHam$ Prover does not have queries that can specify a vertex in the graph. In other words, Delayer is the only player, who specifies vertices of the graph during queries. Thus, in Prover-Delayer game for $\DHam[G]$, Delayer can simply
    apply her strategy on the subgraph $G_1$, ignoring the subgraph $G_2$. Thus, $\DHam[G][m]$
    does not have a resolution refutation of index-width $w$. 

    For the other direction assume that Prover with memory $w \geq 4$ has winning strategies for
    $\DHam[G_1][m]$ and $\DHam[G_2][m]$. We describe Prover's strategy with the same memory for $\DHam[G][m]$.

    Prover starts by querying the pointer $\dir(i)$. Wlog Delayer replies with a vertex from $G_1$. Prover simulates the winning strategy for $\DHam[G_1]$ until either a
    contradiction is reached or, at some point of time, Delayer replied with some vertex $u$ from $G_2$. In the
    latter case, consider the moment that happens for the first time. As $w \geq 4$, we can assume that, at this point of time, there are $i \in [M]$ and $v \in V_{G_1}$ stored in the pair $D(i) = v$ is stored in the partial mapping $\rho_D$. In other words, the partial mapping $\rho_D$ contains a vertex from both $G_1$ and $G_2$. Thus, Prover can apply the same strategy as in the proof of
    \autoref{prop:fham-disconnected} (see steps 2 and 3) to find a contradiction in the axioms.
\end{proof}

In the next lemma we observe that if the number of cycles of length  at most $2 \ell$ in $G$ is small then
$\DHam[G][m]$ admits a resolution proof of index-width $O(m / \ell)$. In
\autoref{cor:upp-girth} and \autoref{cor:random-upper} we will apply this result to high girth graphs with
$\ell = \Omega(\log n)$. In particular, we show some non-trivial upper bounds on index-width for some random graphs. Also, the construction of expanders with girth
$\Omega(\log n)$ can be found in \cite{LPS88, Margulis1988, Morgenstern1994,
    ArzhantsevaBiswas2022,Chiu1992,DSV2003,HLW06}.

\begin{lemma}
    \label{lem:upper-bound-no-cycle}
    Let $G \coloneqq (V, E)$ be a graph on $n$ vertices. Let $\ell >0$ be integer, let $\varepsilon>0$, and let $S \subseteq V$ be a set of
    size at most $n^{1 - \varepsilon}$ such that for every $v, u \in V
    \setminus S$ the number of paths of length $\ell$ between $v$ and $u$ is at most $1$. Then, {for
    every $m \geq 3$, such that there is no simple cycle of length $m$ in $G$,} the formula $\DHam[G][m]$ admits a resolution refutation of index-width
    $O((n^{1 - \varepsilon}+1) \cdot \ell + m / \ell)$.
\end{lemma}

\begin{proof}
    Prover starts by querying the pointers $D(1), D(\ell + 1), D(2 \cdot \ell + 1), \ldots, D(t \cdot \ell + 1)$ where
    $t$ is the maximal integer satisfying $t \cdot \ell + 1 \le m$. Next, for every $i \in [t]$, if either $D((i-1) \cdot \ell + 1) \in S$ or $D(i \cdot \ell + 1) \in S$, then
    Prover queries all values $D(j)$ for all $ j \in \{(i-1) \ell + 2 , \ldots, i \ell\}$. Lastly, Prover queries all $D(j)$ for all $j \in \{t \cdot \ell + 2, \ldots, m\}$. Since $D(1)$ and $D(m)$ are stored in Prover's memory, Prover also verifies that they are adjacent by an edge in $G$. Notice that {Prover has engaged at most $O((n^{1 - \varepsilon} + 1) \cdot \ell + m/\ell)$ memory slots so far.} 
    

    Let us notice that at this point, the only indices $j \in [M]$ whose pointer $D(j)$ is not stored in the memory $\rho_D$ are described as follows: $j \in [(i-1)\ell+2, \ldots , i\ell]$, where $i \in [t]$ and both $D((i-1)\ell+1)$ and $D(i\ell+1)$ do not lie in $S$. The fact that $D((i-1)\ell+1)$ and $D(i\ell+1)$ are not in $S$ implies that there is at most $1$ path of length $\ell$ between $D((i-1)\ell+1)$ and $D(i\ell+1)$. In other words, there is at most one way to fill the values of $D(j)$ over indices $j \in [(i-1)\ell+2, \ldots , i\ell]$ that does not contradict {the edge axioms}. Let us call those sets of unassigned vertices $D(j)$ over indices $j \in [(i-1)\ell+2, \ldots , i\ell]$ a {\it gap}. If one tries to fill all the gaps in a way that does not contradict {the} axioms, one will end up with a {simple} path of length $m$, {which does not exist}. That means that it is impossible to fill all the gaps with vertices in a way that does not contradict the axioms. As every gap can be filled with at most one path of vertices, there are three possible reasons why all gaps cannot be filled with vertices:
    \begin{enumerate}
        \item There exists $i \in [t]$ such that both $D((i-1)\ell+1)$ and $D(i\ell+1)$ are not in $S$ and there is no path of length $\ell$ between $D((i-1)\ell+1)$ and $D(i\ell+1)$;
        \item There exist $i \in [t]$ such that both $D((i-1)\ell+1)$ and $D(i\ell+1)$ are not in $S$ and the only path of length $\ell$ between $D((i-1)\ell+1)$ and $D(i\ell+1)$ contains an inner vertex that already lies stored in the memory, and, hence, cannot be used to fill the gap between $D((i-1)\ell+1)$ and $D(i\ell+1)$;
        \item There exist $i, k \in [t]$ such that all $D((i-1)\ell+1)$,  $D(i\ell+1)$, $D((k-1)\ell+1)$, and $D(k\ell+1)$ are not in $S$ and the only path of length $\ell$ between $D((i-1)\ell+1)$ and  $D(i\ell+1)$ has an inner vertex that belongs to the only path of length $\ell$ between $D((k-1)\ell+1)$ and  $D(k\ell+1)$.
    \end{enumerate}
    To find one of the above discrepancies, Prover performs the following checks. He iterates over $i \in [t]$ such that both $D((i-1)\ell+1)$ and $D(i\ell+1)$ are not in $S$ and queries $D(j)$ for all $j \in \{ (i-1)\ell+2, \ldots,  i\ell \}$. If there is a violation of an axiom, he wins. If not, he then forgets the queried values and continues with the next $i$. Note that this procedure requires remembering at most $\ell - 1$ additional memory slots at the same time. This check catches the $1$st and the $2$nd discrepancy. 

    To catch the $3$rd discrepancy, Prover iterates over $i \in [t]$ and $k \in [t], k \neq i$ such that $D((i-1)\ell+1)$, $D(i\ell+1)$, $D((k-1)\ell+1)$, $D(k\ell+1)$ are not in $S$ and queries $D(j)$ for all $j \in \{ (i-1)\ell+2, \ldots,  i\ell \} \sqcup \{ (k-1)\ell+2, \ldots,  k\ell \}$. If the paths $D((i-1)\ell+1) \overset{\ell}{\rightarrow} D(i\ell+1)$, $D((k-1)\ell+1) \overset{\ell}{\rightarrow} D(k\ell+1)$ share a vertex, then he witnesses that. If there is no contradiction, then he forgets the queried values and continues with the next values of $i$ and $k$. In this case he remembers at most $2(\ell - 1)$ additional memory slots. If there is at least one discrepancy of the $3$rd type, then he will catch it, concluding the proof.
    
    
\end{proof}

Using the lemma above, we immediately obtain the following corollary:

\begin{corollary}
    \label{cor:upp-girth}
    Let $G$ be a graph of girth $g$ with {no simple cycle of length $m$}, then $\DHam[G][m]$ admits a resolution refutation of index-width
    $O(g + m / g)$. 
\end{corollary}

\begin{proof}
    Apply \autoref{lem:upper-bound-no-cycle} with $\varepsilon = 1$, $S = \emptyset$, and $\ell = g / 3$.
\end{proof}

We can also apply \autoref{lem:upper-bound-no-cycle} to show the following result for random graphs.

\begin{corollary}
    \label{cor:random-upper}
    Let $c>0$ be constant. Let $G \sim \ERd(n, p)$ for $p = c / n$. Whp, 
    {$\DHam[G][n + 1]$} formula admits a resolution refutation of index-width $O(n / \log n)$. 
\end{corollary}

The corollary follows from \autoref{lem:upper-bound-no-cycle} combined with the following structural claim.

\begin{claim}
    \label{claim:unique}
    Let $c>0$ be constant. Let $G \sim \ERd(n, p)$ for $p = c / n$. There exist constants
    $\varepsilon, \delta > 0$ such that, whp, there exists a set $S
    \subseteq V$ of size at most $n^{1 - \varepsilon}$ such that for every $a, b \in V \setminus S$ there
    is at most one simple path of length
    \[
        \ell\ \coloneqq\ \Bigl\lfloor \delta \cdot \log n \Bigr\rfloor
    \]
    between $a$ and $b$.
\end{claim}

\begin{proof}
    Consider $v , u \in V_G$. Suppose that there exist two distinct simple $\ell$-paths between $u$ and $v$. Then, the union of the paths contains a simple cycle of
    length at most $2\ell$. Hence, vertex $v$ satisfies the following event $A(v)$: there exist $i \in [2\ell]$, $j \in [i]$ and $v_2, \ldots, v_i \in V_G$ such that, for $v_1 \coloneqq v$, the edges $\{v_1, v_2\}, \{v_2, v_3\}, \ldots, \{v_{i-1}, v_i\}, \{v_i, v_j\}$ lie in $E_G$. Let $S$ be the set that of all vertices $v \in V_G$ that satisfy $A$. It remains for us to prove that $|S| \leq n^{1-\varepsilon}$ whp. In order to do that, by Markov's inequality, it is sufficient for us to show that, for a given vertex $v \in V_G$, we have $\Pr[A(v)] = o(n^{-\varepsilon})$. Notice that, for every $i \in [2\ell]$, $j \in [i]$ and $v_2, \ldots, v_i \in V_G$, we have
    \[
    \Pr[\{v_1, v_2\}, \{v_2, v_3\}, \ldots, \{v_{i-1}, v_i\}, \{v_i, v_j\} \in E_G] = p^{i}.
    \]
    So, taking a union bound over all $i\in [2\ell]$, $j \in [\ell]$, and $v_2, \ldots, v_i \in V_G$ we get
    \begin{align*}
        \Pr[A(v)] &\leq \sum_{i =3}^{ 2\ell} \sum_{j =1 }^{i-2} \sum_{v_2, \ldots, v_i \in V_G} p^{i} \\
        &= \sum_{i =3}^{ 2\ell} \sum_{j =1 }^{i-2} (n- 1)_{i-1} p^{i}  \\
        &\leq \sum_{i =3}^{ 2\ell} \sum_{j =1 }^{i-2} n^{i-1} p^{i}  \\
        &\leq  (2\ell) (c + c^2 + \ldots + c^{2\ell}) / n = o( n^{-\varepsilon}), \\
    \end{align*}
    where the last equality holds by taking $\delta > 0$ and $\varepsilon > 0$ small enough.

\end{proof}

    \section*{Acknowledgments}
    The authors are grateful to Maksim Zhukovskii for useful discussions.
    Work was initiated while DS was at EPFL, supported by the Swiss State Secretariat for Education, Research, and Innovation (SERI) under contract number MB22.00026. This research was conducted while GZ was supported by Hill Foundation Scholarship.
    \section*{AI disclosure}
    GPT-6 was used to assist with writing and to double-check calculations. All novel mathematical ideas were developed by the authors, who take full responsibility for the correctness of the arguments.
    \printbibliography

    \appendix

\section{Missed Proofs}
\label{sec:missed-proofs}
\SurplusUnion*

\begin{proof}
    \begin{align*}
      \surp(A \cup B) &= |\Gamma(A \cup B) \setminus \map(F)| - \sum_{x \in A \cup B} (D - \deg_F
                        (\mapinv(x))) - |(A \cup B) \cap \map(F)| \\
                      &\ge |\Gamma(A) \setminus \map(F)| - \left(\sum_{x \in A} (D - \deg_F(\mapinv(x))) +
                        D |B|\right) - \left(|A \cap \map(F)| + |B \cap \map(F)|\right) \\
                        &\ge |\Gamma(A) \setminus \map(F)| - \sum_{x \in A} (D - \deg_F(\mapinv(x))) - |A \cap \map(F)| - (D+1)|B| \\
                      &= \surp(A) - (D + 1) |B|. 
    \end{align*}
\end{proof}

\SizeofDeficit*

\begin{proof}
    Let $\map\colon F \hookrightarrow G$ denote the considered embedding. Then,

    \begin{align*}
      \beta |X|
           & \ge \surp(X) \\
           & = |\Gamma_{G}(X) \setminus \map(V_F)| - \left(\sum_{v \in X} (D - \deg_F(\mapinv(v))) +
             |\map(V_F) \cap X|\right) \\
           & \ge c |X| - |V_F| - \left(\sum_{v \in X} (D - \deg_F(\mapinv(v))) + |X|\right)
               & \text{(using vertex-expansion)}  \\
           & \ge (c - 1) |X| - |V_F| - \sum_{v \in X} (D - \deg_F(\mapinv(v))) \\
           & \ge (c - 1 - D) |X| - |V_F|.\\
    \end{align*}

    Hence $|X| \le |V_F| / (c - D - \beta - 1)$.
\end{proof}

\DeleteVertexSurplus*

\begin{proof}
    
    Fix some $X \subseteq V$. Recall that $\surp[D, \varphi](X) = |\Gamma_G(X) \setminus \map(V_F)| - \sum_{v \in X} (D - \deg_F (\mapinv (v))) - |X \cap V_F|.$ Let us analyze how each of three summands change when we go from $\map$ to $\tilde\map$. The first summand $\Gamma_G(X) \setminus \map(V_F)$ stays the same if $\map(u) \notin \Gamma_G(X)$ and increases by $1$ if $\map(u) \in \Gamma_G(X)$. The last summand $-|X \cap V_F|$ stays the same if $\map(u) \notin X$ and increases by $1$ if $\map(u) \in X$.
    
    Now, let us analyze the change of the middle sum. If $v \in \map(\neig_F (u))$, then $(D - \deg_F (\mapinv(v)))$ increases by $1$. If $v = \map(u)$, then $(D - \deg_F (\mapinv (v)))$ increases to just $D$. If $v \notin \map(\{u\} \sqcup \neig_F(u))$, then $(D - \deg_F(\mapinv(v)))$ does not change. Therefore, as we go from $\map$ to $\tilde\map$, the middle term $ - \sum_{v \in X} (D - \deg_F (\mapinv(v)))$ does not increase and may decrease by at most $2D$. As a result, the surplus may drop by at most $2D$ and may increase by at most $2$. Lastly, note that if $\map(\neig_F(u) \sqcup \{u\}) \cap X = \emptyset$, then the middle term does not change at all, so the surplus does not decrease.
\end{proof}

\MaximalCritical*

\begin{proof}
    By~\autoref{fc:size-deficit}, the sizes of $X$ and $Y$ are bounded by $|X|, |Y| \le
    \frac{|V_F|}{(D + 3) - D - 1 - 0} = \frac{|V_F|}{2} \le r / 2$. Consequently, both $X \cup Y$ and $X
    \cap Y$ are subsets of $U$ of size at most $r$. Since $\map$ is an $(r, D, U, d)$-acceptable embedding, this size
    bound guarantees that $\surp(X \cup Y) \geq -d(X \cup Y)$ and $\surp(X \cap Y) \geq -d(X \cap
    Y)$. Using the submodularity of the surplus function (Fact~\ref{fc:surplus-submodular}), we obtain the
    following sequence of inequalities:
    \begin{align}
      \surp(X \cup Y) &\le \surp(X) + \surp(Y) - \surp(X \cap Y) \notag\\
                      &= -(d(X) + d(Y)) - \surp(X \cap Y) \notag\\
                      &\le -(d(X) + d(Y)) + d(X \cap Y) \notag\\
                      &= -\max(d(X), d(Y)) - \bigl(\min(d(X), d(Y)) - d(X \cap Y)\bigr) \notag \\
                      &\le -\max(d(X), d(Y)) \notag\\
                      &= -d(X \cup Y).
      \label{eq:critical}
    \end{align}

    Combining this upper bound with our earlier observation that $\surp(X \cup Y) \geq -d(X \cup Y)$, we
    conclude that $\surp(X \cup Y) = -d(X \cup Y)$. Thus, $X \cup Y$ is critical, which proves the first
    statement.

    For the second statement, observe that since $\surp(X \cup Y) = -d(X \cup Y)$, every inequality in
    the chain~\eqref{eq:critical} must actually be an equality. In particular, the first inequality
    becoming an equality implies $\surp(X \cup Y) = \surp(X) + \surp(Y) - \surp(X \cap Y)$. Furthermore,
    we know that:
    \begin{itemize}
        \item $\surp(X \cup Y) = -d(X \cup Y) = -\max(d(X), d(Y))$,
        \item $\surp(X) = -d(X)$, and
        \item $\surp(Y) = -d(Y)$.
    \end{itemize}
    Substituting these values yields $\surp(X \cap Y) = -\min(d(X), d(Y)) = \max(\surp(X), \surp(Y))$,
    completing the proof.
\end{proof}

\begin{claim}
    \label{cl:add-3-path}
    Let $G \coloneqq (V, E)$ and $F \coloneqq (V_F, E_F)$ be graphs, $\map\colon F
    \hookrightarrow G$ be an embedding. Let $Q_k$ be the $k$-star graph, i.e. the tree with the only
    non-leaf vertex $q_0$ and $k$ leaves $q_1, \ldots, q_k$ attached to it. Then, {any extension of
        $\map$ to $F \sqcup Q_k$} does not increase the value of $\surp(X)$ for all $X 
    \subseteq V$.
\end{claim}

\begin{proof}
    Fix some $X \subseteq V$. Let $\tilde F \coloneqq F \sqcup Q_k$ and let $\tilde\map \colon \tilde
    F\hookrightarrow G$ be an arbitrary extension of $\map$. Denote
    \begin{itemize}
        \item $a \coloneqq |\Gamma_{G}(X) \setminus \map(V_F)|$;
        \item $b \coloneqq \sum_{v \in X}(D - \deg_F(\mapinv(v))$, for $v \in V$;
        \item $c \coloneqq |\map(V_F) \cap X|$.
    \end{itemize}

    Similarly define $\tilde a, \tilde b_v$, and $\tilde c$ to be the same quantities for $\tilde\map$ replacing $\map$ and $\tilde F$ replacing $F$. Recall that
    \[\surp{}_{, \map}(X) = a - \left(b +c \right), \quad \surp{}_{, \tilde \map}(X) = \tilde a - \left(\tilde b + \tilde c \right),\]
    so our aim is to prove that $(\tilde a - a) - (\tilde b - b) -   (\tilde c - c) \leq 0$.
    
    Notice that
    \begin{itemize}
        \item $(\tilde a - a) = -\sum_{i \in \{0, \ldots, k\}}\mathds{1}\bigl[\tilde \map (q_i) \in \Gamma(X)\bigr]$;
        \item for $v \in V$, we have $-(\tilde b  - b) = \sum_{i \in [k]} \mathds{1}\bigl[\tilde\map(q_i) \in X\bigr] + k \cdot \mathds{1}\bigl[\tilde\map(q_0) \in X\bigr]$;
        \item $-(\tilde c - c) = -\sum_{i \in \{0, \ldots, k\}}\mathds{1}\bigl[\tilde \map (q_i) \in X\bigr]$.
    \end{itemize}
      So, we conclude
      \begin{align*}
          \surp[D, \tilde \map](X) - \surp[D, \map](X) &= (\tilde a - a) - (\tilde b - b) -   (\tilde c - c) \\
          &= -\sum_{i \in \{0, \ldots, k\}}\mathds{1}\bigl[\tilde \map (q_i) \in \Gamma(X)\bigr] +  \sum_{i \in [k]} \mathds{1}\bigl[\tilde\map(q_i) \in X\bigr] \\
          &\quad+ k\cdot\mathds{1}\bigl[\tilde\map(q_0) \in X\bigr] -\sum_{i \in \{0, \ldots, k\}}\mathds{1}\bigl[\tilde \map (q_i) \in X\bigr]\\
          &= -\sum_{i \in \{0, \ldots, k\}}\mathds{1}\bigl[\tilde \map (q_i) \in \Gamma(X)\bigr] + k\cdot\mathds{1}\bigl[\tilde\map(q_0) \in X\bigr] -\mathds{1}\bigl[\tilde \map (q_0) \in X\bigr]\\
          &\leq -\mathds{1}\bigl[\tilde \map (q_0) \in \Gamma(X)\bigr] -\mathds{1}\bigl[\tilde \map (q_0) \in X\bigr] \leq 0,
      \end{align*}
      where the first inequality in the last line uses that $\tilde \map (q_0) \in X$ implies that $\tilde \map (q_i) \in \Gamma (X)$ for all $i \in [k]$.
\end{proof}

\section{Expander Graphs}
\label{sec:expander-graphs}

\begin{theorem}[\cite{DBLP:journals/combinatorica/LubotzkyPS88}]
\label{thm:example}
    Let $p$ and $q$ be unequal primes congruent to $1$ modulo $4$. Then, there is a $(p + 1)$-regular graph $X^{p, q}$ on $q(q^2 - 1)$ vertices with second largest normalised eigenvalue at most $\frac{2 \sqrt{p}}{p + 1}$. Moreover, $X^{p, q}$ is bipartite with equally-sized parts if $\left(\frac{q}{p}\right) = -1$, where $\left(\frac{\cdot}{\cdot}\right)$ is the Legendre symbol.
\end{theorem}

\begin{theorem}[\cite{DBLP:books/algebraicgraphtheory}]
\label{thm:blowup}
    Let $G = (V, E)$ be a bipartite graph on $n$ vertices with equally-sized parts $V_1 \sqcup V_2 = V$ and second largest eigenvalue $\lambda_2$. Then, replacing each vertex in one of the parts with two copies yields a bipartite graph with the second largest eigenvalue $\sqrt{2} \cdot \lambda_2$.
\end{theorem}

\begin{lemma}[Mixing Lemma \cite{AlonC88}]
    Let $G \coloneqq (V, E)$ be an $\alpha$-algebraic expander on $n$ vertices and degree $\Delta$. For
    any two subsets $A, B \subseteq V$ the following holds:
    $$
        \left| E(A, B) - \frac{\Delta|A||B|}{n}\right| \le \alpha \Delta \sqrt{|A||B|}.
    $$
\end{lemma}

\begin{lemma}[Bipartite Mixing Lemma \cite{pub:12979}]
    Let $G \coloneqq(V = V_1 \sqcup V_2, E)$ be a $(\Delta_1, \Delta_2)$-biregular bipartite graph with the second largest eigenvalue $\lambda_2$. Then, for any two subsets $A\subseteq V_1, B \subseteq V_2$ the following holds
    $$
        \left| E(A, B) - \frac{\sqrt{\Delta_1 \Delta_2} |A||B|}{\sqrt{|V_1| |V_2|}}\right| \le \lambda_2 \sqrt{|A||B|}.
    $$
\end{lemma}

\begin{theorem}[Tanner \cite{Tanner84}, see also \cite{HLW06}]
    \label{th:alg-to-vertex}
    Let $G \coloneqq (V, E)$ be an $\alpha$-algebraic expander. Then $G$ is $(\rho |V|, c)$-expander
    where $c \coloneqq 1 / (\rho (1 - \alpha^2) + \alpha^2) - 1$.
\end{theorem}

\begin{theorem}[Tanner \cite{Tanner84}]
    \label{th:alg-to-vertex-bipartite}
    Let $G \coloneqq (V = V_1 \sqcup V_2, E)$ be a bipartite $(\Delta_1, \Delta_2)$-biregular graph with $||V_1| - |V_2|| \leq |V|/3$. Let $\lambda_2$ be the second largest eigenvalue of is adjacency matrix, and define the normalized parameter $\alpha \coloneqq \lambda_2 / \sqrt{\Delta_1 \Delta_2}$. Then $G$ is a $(\rho |V|, c)$-expander where $c \coloneqq \min(c_1, c_2) - 1$, and the absolute vertex expansion factors $c_1, c_2$ for subsets in $V_1, V_2$ respectively are given by:
    \[
        c_1 \coloneqq \frac{\Delta_1 / \Delta_2}{\alpha^2 + \rho (1 - \alpha^2) \left(1 + \frac{\Delta_1}{\Delta_2}\right)}, \quad 
        c_2 \coloneqq \frac{\Delta_2 / \Delta_1}{\alpha^2 + \rho (1 - \alpha^2) \left(1 + \frac{\Delta_2}{\Delta_1}\right)}.
    \]
\end{theorem}

\begin{lemma}
    \label{lm:alg-to-comb-expansion}
    If $G \coloneqq (V, E)$ is an $10^{-6}$-algebraic expander, then:
    \begin{itemize}
        \item $G$ is an $(10^{-4} \cdot n, 3 \cdot 10^3)$-expander;
        \item $G$ is $10^{-5}$-good.
    \end{itemize}
\end{lemma}

\begin{proof}
    By~\autoref{th:alg-to-vertex} {applied with $\rho = 10^{-4}$ and $\alpha = 10^{-6}$}, we have that $G$ is an $(10^{-4} \cdot n, 3 \cdot 10^3)$-expander.
    Consider two sets $A, B \subseteq V$ of size at least $\varepsilon n$, where $\varepsilon = 10^{-5}$. By Mixing Lemma:
    \[
        \left| E(A, B) - \frac{\Delta|A||B|}{n}\right| \le \alpha \Delta \sqrt{|A||B|}.
    \]
    where $\Delta$ is a degree of $G$.
    Hence:
    \[
        E(A, B) \ge \frac{\Delta|A||B|}{n} - \alpha \Delta \sqrt{|A||B|} \ge \Delta
        (\varepsilon^2 n - \alpha \varepsilon n).
    \]
    {This is positive since $\varepsilon > \alpha$.}
\end{proof}

\begin{lemma}
\label{lem:bipcalc}
Let $G$ be a $(\Delta_1, \Delta_2)$-biregular bipartite graphs on $n$ vertices with second largest eigenvalue at most $10^{-6} \cdot \sqrt{\Delta_1 \Delta_2}$ and each part having size at least $\frac13 n$. Then, it is a $(10^{-4} \cdot n, 3 \cdot 10^{3})$-vertex expander and there is an edge between any subsets $X, Y \subseteq V(G)$ that lie in different parts of $G$ and have size at least $10^{-5} \cdot n$.
\end{lemma}

\begin{proof}
    We first prove that $G$ is a $(10^{-4} \cdot n, 3 \cdot 10^3)$-vertex expander by applying Theorem \ref{th:alg-to-vertex-bipartite}. Let $\rho \coloneqq 10^{-4}$. We are given that $\lambda_2 \le 10^{-6} \cdot \sqrt{\Delta_1 \Delta_2}$, which implies the normalized  parameter is $\alpha \coloneqq \lambda_2 / \sqrt{\Delta_1 \Delta_2} \le 10^{-6}$. 

    Because $G$ is $(\Delta_1, \Delta_2)$-biregular, the number of edges satisfies $|E| = \Delta_1 |V_1| = \Delta_2 |V_2|$. Therefore, the degree ratio is equivalent to the part size ratio: $\Delta_1 / \Delta_2 = |V_2| / |V_1|$. 
    We are given that each part has size at least $n/3$, meaning $n/3 \le |V_1|, |V_2| \le 2n/3$. Thus, the ratio $x \coloneqq \Delta_1 / \Delta_2$ satisfies:
    \[
        \frac{1}{2} = \frac{n/3}{2n/3} \le x \le \frac{2n/3}{n/3} = 2.
    \]
    We evaluate the absolute vertex expansion factor $c_1$ for subsets in $V_1$:
    \[
        c_1 = \frac{x}{\alpha^2 + \rho(1-\alpha^2)(1+x)}.
    \]
    Since $\alpha^2 \le 10^{-12}$ and $1 - \alpha^2 \le 1$, we can lower bound this expression by checking the minimum of the function $f(x) \coloneqq \frac{x}{10^{-12} + 10^{-4}(1+x)}$ on the interval $[1/2, 2]$. 
    The derivative $f'(x) = \frac{10^{-12} + 10^{-4}}{(10^{-12} + 10^{-4}(1+x))^2}$ is strictly positive, meaning $f(x)$ is minimized at $x = 1/2$. Substituting $x = 1/2$:
    \[
        c_1 \ge \frac{0.5}{10^{-12} + 10^{-4}(1.5)} \ge 3 \cdot 10^3+1.
    \]
    By symmetric reasoning for $y \coloneqq \Delta_2 / \Delta_1 \in [1/2, 2]$, we identically obtain $c_2 \geq 3 \cdot 10^3+1$. 
    Thus, the overall expansion factor is $c = \min(c_1, c_2) - 1 \ge 3 \cdot 10^3$. Hence, $G$ is a $(10^{-4} \cdot n, 3 \cdot 10^3)$-vertex expander.

    Next, we verify that there is at least one edge between any subsets $X \subseteq V_1$ and $Y \subseteq V_2$ of size at least $10^{-5} \cdot n$. Applying the Bipartite Mixing Lemma, the number of edges $E(X, Y)$ is bounded below by:
    \[
        E(X, Y) \ge \frac{\sqrt{\Delta_1 \Delta_2} |X||Y|}{\sqrt{|V_1| |V_2|}} - \lambda_2 \sqrt{|X||Y|}.
    \]
    Factoring out $\sqrt{\Delta_1 \Delta_2} \sqrt{|X||Y|}$ and substituting $\alpha = \lambda_2 / \sqrt{\Delta_1 \Delta_2}$, we get:
    \[
        E(X, Y) \ge \sqrt{\Delta_1 \Delta_2} \sqrt{|X||Y|} \left( \frac{\sqrt{|X||Y|}}{\sqrt{|V_1| |V_2|}} - \alpha \right).
    \]
    To prove $E(X, Y) > 0$, we should show that the term in the parentheses is strictly positive. 
    By the AM-GM inequality (or noting the maximum of a parabola), the product of the part sizes $|V_1||V_2|$ subject to $|V_1| + |V_2| = n$ is maximized when $|V_1| = |V_2| = n/2$. Hence, $\sqrt{|V_1| |V_2|} \le n/2$.
    Using the given bounds $|X| \ge 10^{-5} \cdot n$ and $|Y| \ge 10^{-5} \cdot n$, we evaluate the main term:
    \[
        \frac{\sqrt{|X||Y|}}{\sqrt{|V_1||V_2|}} \ge \frac{10^{-5} \cdot n}{n/2} = 2 \cdot 10^{-5}.
    \]
    Since $\alpha \le 10^{-6}$, we have:
    \[
        \frac{\sqrt{|X||Y|}}{\sqrt{|V_1| |V_2|}} - \alpha \ge 2 \cdot 10^{-5} - 10^{-6} = 1.9 \cdot 10^{-5} > 0.
    \]
    Since the lower bound on $E(X, Y)$ is strictly greater than $0$ and the number of edges must be an integer, there is at least one edge between $X$ and $Y$.
\end{proof}

\begin{lemma}
    \label{lm:random-to-comb-expansion}
    There exists big enough constant $\Delta$ such that if $G \sim \ERd(n, \Delta \log n / n)$, then whp:
    \begin{itemize}
        \item $G$ is an $(10^{-4} \cdot n, 3 \cdot 10^3)$-expander;
        \item $G$ is $10^{-5}$-good;
        \item degree of $G$ is bounded by $O(\log n)$.
    \end{itemize}
\end{lemma}

\begin{proof}
    Let $p \coloneqq \Delta \log n / n, r \coloneqq 10^{-4} \cdot n, c \coloneqq 3 \cdot 10^3$. For the
    sake of contradiction assume that expansion is violated. Then there exists a set $A$ of size at most
    $r$ such that all edges from $A$ go to $A \cup B$ where $B$ is a set of vertices of size $c
    |A|$ disjoint of $A$. Hence there are no edges from $A$ to $C$ {$= V \setminus (A \cup B)$}. Note that
    $\Pr[E(A, C) = 0] \le (1 - p)^{|A| (n - (c + 1)|A|)}$. Hence,
    \begin{align*}
        \Pr[\exists A, B \subseteq V \text{ s.t. } E(A, C) = 0]
            & \le \sum_{i = 1}^{r} \binom{n}{i} \binom{n}{c i} (1 - p)^{i (n - (c + 1)i)} \\
            & \le \sum_{i = 1}^{r} n^{(c + 1) i} (1 - p)^{i (n - (c + 1)i)} \\
            & \le \sum_{i = 1}^{r} (n^{c + 1} (1 - p)^{n / 2})^i \\
            & \le \sum_{i = 1}^{r} \left(n^{c + 1} \exp\left(-{\frac12}\Delta \log n\right)\right)^i.
    \end{align*}
    By {choosing large $\Delta$}, we can make this sum {arbitrarily close to $0$}. Hence, whp we satisfy the expansion property.
    
    Now let us verify that $G$ is $\varepsilon$-good where $\varepsilon \coloneqq 10^{-5}$. Let $A, B$ be
    the sets of vertices of size {at least} $\varepsilon n$. Note that $\Pr[E(A, B) = 0] \le
    (1 - p)^{\varepsilon^2 n^2 /3}$ for large $n>0$. Hence,
    \begin{align*}
        \Pr[\exists A, B \subseteq V {\text{of size } \geq \varepsilon n} \text{ s.t. } E(A, B) = 0]
            &  \le 2^{2 n}
              \left(1 - \frac{\Delta \log n}{n} \right)^{\varepsilon^2 n^2/ 3} \\
            & \le 2^{2 n}
              \exp\left(-{\frac13}\varepsilon^2 n \Delta \log n \right) \\
            & \le 2^{\left(2 - {\frac13}\varepsilon^2 \Delta \log n\right) n} = o(1). \\
    \end{align*}

    For the last condition recall the Chernoff bound: for $X \coloneqq \sum\limits_{i} X_i$ being a sum of independent identically distributed random variables taking values in
    $\{0, 1\}$ we have
        $\Pr[X \ge 2 \Exp[X]] \le (0.9)^{\Exp[X]}$.
    Hence for any vertex $v$:
    \[
        \Pr\left[\deg(v) > 2 \Delta \left(1- \frac{1}{n}\right)\log n\right] \le (0.9)^{\Delta \left(1- \frac{1}{n}\right) \log n},
    \]
    that is $o(1/n)$ for large enough $\Delta$. So, a union bound over all vertices of the graph concludes
    \[
        \Pr[\exists v \in V, \deg(v) > 2 \Delta \log n] = o(1).
    \]
\end{proof}

\begin{lemma}
    \label{lm:random-to-comb-expansion-bipartite}
    Let $G$ be a random bipartite graph on $n$ vertices with one part $V_1$ of size $\delta n$ and the other part $V_2$ of size $(1-\delta)n$ for $1/3 \leq \delta \leq 2/3$. Suppose that each edge of the graph is present independently and with probability $\Delta \log n/n$ for a large constant $\Delta$. Then, whp:
    \begin{itemize}
        \item $G$ is an $(10^{-4} \cdot n, 3 \cdot 10^3)$-expander;
        \item for any two sets $X \subseteq V_1$ and $Y \subseteq V_2$ of size at least $10^{-5} \cdot n$, there is at least one edge between them;
        \item degree of $G$ is bounded by $O(\log n)$.
    \end{itemize}
\end{lemma}

\begin{proof}
    Let $p \coloneqq \Delta \log n / n, r \coloneqq 10^{-4} \cdot n, c \coloneqq 3 \cdot 10^3$. For the
    sake of contradiction assume that expansion is violated. Note that since $G$ is bipartite, it is sufficient to show that every set $A \subseteq V_1$ and every set $A \subseteq V_2$ of size $s \le r$ expands by $c+1$. If so, then  for any set $A = A_1 \cup A_2$ with $A_1 \subseteq V_1, A_2 \subseteq V_2$ we have $|N(A_1)|\geq (c+1)|A_1|$ and $|N(A_2)|\geq (c+1)|A_2|$. Thus,
    the neighborhood $N(A)$ is the disjoint union of $N(A_1) \subseteq V_2$ and $N(A_2) \subseteq V_1$ has size
    \[|N(A)|\geq |N(A_1)| + |N(A_2)| - |A| \geq c(|A_1| + |A_2|) = c|A|,\]
    as needed.

    Suppose there exists a set $A$ entirely in one part (say $V_1$) of size $s \le r$ such that $|N(A)| \le (c+1) s$. Then all edges from $A$ go to a set $B \subseteq V_2$ of size $(c+1)s$. Thus there are no edges from $A$ to $C = V_2 \setminus B$. Because $1/3 \le \delta \le 2/3$, the opposite part has size at least $n/3$, meaning $|C| \ge n/3 - (c+1) s$. 
    Given $s \le 10^{-4}\cdot n$ and $c = 3 \cdot 10^3$, we have $cs \le 0.3n$, yielding $|C| \ge n/31$.
    Note that $\Pr[E(A, C) = 0] \le (1 - p)^{s(n/31)}$. Taking a union bound over subsets $A$ in either $V_1$ or $V_2$:
    \begin{align*}
        \Pr[\exists A, B \text{ s.t. } E(A, C) = 0]
            & \le 2 \sum_{s = 1}^{r} \binom{n}{s} \binom{n}{(c+1) s} (1 - p)^{s (n/31)} \\
            & \le 2 \sum_{s = 1}^{r} n^{(c + 2) s} (1 - p)^{s n/31} \\
            & \le 2 \sum_{s = 1}^{r} \left(n^{c + 2} \exp \left(-\frac{1}{31}\Delta \log n\right) \right)^s,
    \end{align*}
    which tends to zero for large enough $\Delta$. Hence, whp we satisfy the expansion property.
    
    Now let us verify the second condition for $\varepsilon \coloneqq 10^{-5}$. Let $X \subseteq V_1$ and $Y \subseteq V_2$ be
    sets of vertices of size at least $\varepsilon n$. The number of possible edges between them is exactly $|X||Y| \ge \varepsilon^2 n^2$. Note that $\Pr[E(X, Y) = 0] = (1 - p)^{|X||Y|} \le (1 - p)^{\varepsilon^2 n^2}$. Hence,
    \begin{align*}
        \Pr[\exists X \subseteq V_1, Y \subseteq V_2 \text{ of size } \geq \varepsilon n \text{ s.t. } E(X, Y) = 0]
            & \le 2^{|V_1|} \cdot 2^{|V_2|} \cdot (1 - p)^{\varepsilon^2 n^2} \\
            & \le 2^{n} \left(1 - \frac{\Delta \log n}{n} \right)^{\varepsilon^2 n^2} \\
            & \le 2^{n} \exp\left(-\varepsilon^2  \Delta n \log n \right) \\
            & \le \exp\left(n \ln 2 - \varepsilon^2 \Delta n \log n\right) = o(1)
    \end{align*}
for large enough $\Delta$.

    For the last condition recall the Chernoff bound: for $X \coloneqq \sum\limits_{i} X_i$ being a sum of independent identically distributed random variables taking values in $\{0, 1\}$ we have $\Pr[X \ge 2 \Exp[X]] \le (0.9)^{\Exp[X]}$. 
    For any vertex $v$, its expected degree is bounded from above by 
    \[p \max(|V_1|, |V_2|) \le pn = \Delta \log n\]
    and bounded from below by 
    \[p \min(|V_1|, |V_2|) \ge \frac{1}{3}pn = \frac{1}{3}\Delta \log n\]
    Hence for any vertex $v$:
    \[
        \Pr[\deg(v) > 2 \Delta \log n] \le (0.9)^{\frac{1}{3}\Delta \log n},
    \]
    that is $o(1/n)$ for large enough $\Delta$. So, a union bound over all vertices of the graph concludes
    \[
        \Pr[\exists v \in V, \deg(v) > 2 \Delta \log n] = o(1).
    \]
\end{proof}

\begin{lemma}
    \label{lm:random-regular-expansion}
    Let $C>0$ be large enough. Let $r\coloneq r(n) \geq C$ be such that $rn$ is even. Then, the uniformly random $r$-regular graph is whp a $10^{-6}$-algebraic expander.
\end{lemma}

\begin{proof}
    For a graph $G$, let $\lambda(G)$ denote the second largest absolute eigenvalue of the adjacency matrix of $G$. 
    
    Let $G$ be the uniformly random $r$-regular graph. Due to Theorem~15 from~\cite{IsMaMcBrPrTaZhu26}, if $3 \leq r \leq n/2$ then whp $\lambda(G) \leq (2 + o(1)) \sqrt{r(1-r/n)}$ (also, see \cite{BHKY20}, \cite{He24}, and \cite{Sa23}). Thus, for sufficiently large $C>0$, the second largest normalised eigenvalue of the adjacency matrix of the graph satisfies whp \[\frac{\lambda(G)}{r} \leq \frac{3}{\sqrt{r}} \leq \frac{3}{\sqrt{C}} < 10^{-6}.\]
    For $r > n/2$, we consider the complementary graph $G^c$ to $G$. Notice that $G^c$ is uniformly random $(n-1-r)$-regular graph. It is easy to see that $\lambda(G) \leq 1 + \lambda(G^c)$. If $r \leq n-4$ then, applying Theorem~15 from~\cite{IsMaMcBrPrTaZhu26} to $G^c$, we conclude that whp
    \[\frac{\lambda(G)}{r} \leq \frac{1+\lambda(G^c)}{n/2} \leq \frac{1+3\sqrt{r}}{n/2}  \leq \frac{1+3\sqrt{n}}{n/2} < 10^{-6},\]
    for large enough $n$. For $r \geq n-3$, a simpler bound $\lambda(G^c) \leq (n-1)-r \leq 2$ concludes $\lambda(G)/r< 10^{-6}$ deterministically for large enough $n$.
\end{proof}

\section{Resolution Index-Width and Size}
\label{sec:indexwidthsize}

In this section we prove the following fact.

\IndexWidthSize*

In Section~\ref{sec:prover--delayer} we observed that the memory in the Prover-Delayer game for $\THam$ characterizes index-width of resolution. Now, let us see that the number of nodes in a \emph{Branching Program} characterizes resolution size. 

\paragraph{Definition of a Branching Program.} Let $\varphi$ be an arbitrary unsatisfiable CNF formula over $N$ variables $x_1, \ldots, x_N$. A Branching Program solving the falsified clause search for $\varphi$ is a directed acyclic graph in which every node $v$ is equipped with a partial assignment $\rho_v \in \{0, 1, *\}^N$ and that satisfies the following properties. There is a designated root node $r$ and the assignment of this node is empty $\rho_r = *^N$. Any node $v$ of the branching program satisfies the conditions:

\begin{enumerate}[align=left]
    \item[1. (\textit{Clause})] If node $v$ has no outgoing edges, then the partial assignment $\rho_v$ is semantically equivalent to a negation of some clause of $\varphi$ (i.e. $\rho_v \simeq \neg C$ where $C$ is a disjunct of $\varphi$).
    \item[2. (\textit{Forget})] If node $v$ has exactly $1$ outgoing edge to a node $u$, then there should exist an index $i$, such that $\rho_v(i) \neq *$, and the assignment $\rho_u$ is obtained by setting $\rho_v(i) \leftarrow *$.
    \item[3. (\textit{Query})] If node $v$ has exactly $2$ outgoing edges, then one edge is labelled by $0$ and the other by $1$. Denote by $u_0$ and $u_1$ the corresponding nodes incident to these edges. There should exist an index $i$, such that $\rho_v(i) = *$, and $\rho_{u_0}$ is obtained by setting $\rho_v(i) \leftarrow 0$ and $\rho_{u_1}$ is obtained by setting $\rho_v(i) \leftarrow 1$.
\end{enumerate}

Branching programs and resolution proofs are equivalent in the sense that any resolution refutation can be viewed as a branching program and vice versa (see \cite{Kraj95-book}). For example, a clause $C = x \lor y \lor \neg{z}$ in a resolution refutation corresponds to a node in a branching program equipped with a partial assignment $\{x \leftarrow 0, y \leftarrow 0, z \leftarrow 1\}$, which is basically the negation $\neg C$. The resolution rule corresponds to a node in which we make a query, while the weakening is a node in which we forget, and a sink node corresponds to a clause of $\varphi$. The equivalence gives us the following.

\begin{proposition}[\cite{Kraj95-book}]
\label{prop:bpresequiv}
    For an unsatisfiable formula $\varphi$, there is a resolution refutation of size $S$ if and only if there is a branching program solving the falsified clause search for $\varphi$ with $S$ nodes.
\end{proposition}

Using the language of branching programs, let us prove upper bounds on the size of the resolution refutation of $\THam[G][n]$ where $G$ is a bipartite graph with an odd number of vertices. 

\begin{proposition}
    Let $G \coloneqq (V, E)$ be a graph with $n$ vertices and $m \geq 2$. Let $\varphi$ be one of the
    formulas $\THam[G][m], \IHam[G][m]$, or $\DHam[G][m]$. Then, if Prover wins game on $\varphi$ with
    index-width $w$, then there is a resolution refutation of $\varphi$ of size $\poly(n, m)^w$.
\end{proposition}
\begin{proof}
Let $N$ be the number of variables in $\varphi$. These variables are partitioned into $k$ blocks $B_1 \sqcup B_2 \sqcup \ldots \sqcup B_k = [N]$, where each block encodes either a vertex at a specific position, or a position for a specific vertex. Consequently, each block has size at most $\lceil \log_2 \max(n, m) \rceil$. In a winning strategy with index-width $w$, the Prover remembers the values of variables from at most $w$ blocks at any point in the game.

By Proposition~\ref{prop:bpresequiv}, it suffices to construct a branching program of size $\poly(n,
m)^w$ that solves the falsified clause search for $\varphi$. Since any two nodes in a branching program
with the exact same partial assignment can be merged, we can uniquely identify each node by its partial
assignment $\rho \in \{0, 1, *\}^N$. We construct this branching program by directly simulating the
Prover's winning strategy, treating the Prover's current memory as the partial assignment at a node. The
root of the program naturally corresponds to the empty assignment (the initial state of the game).

We map the Prover's actions to the branching program as follows:
\begin{itemize}
    \item \textbf{Query:} If the Prover is in a state $\sigma$ and queries a block $b \in [k]$, the branching program must query the variables of $b$ sequentially. This creates a decision tree of \textit{Query} nodes rooted at $\sigma$, branching on all possible boolean assignments to the variables in $b$.
    \item \textbf{Forget:} If the Prover forgets a block $b$, the branching program sequentially applies \textit{Forget} nodes to erase the assigned values of all variables in $b$. 
    \item \textbf{Winning state:} When the Prover reaches a winning state $\sigma$ that falsifies some axiom (clause) $C$ of $\varphi$, the assignment $\sigma$ must contain the negation of $C$ as a subassignment. In the branching program, we simply append a sequence of \textit{Forget} nodes to erase all variables in $\sigma$ except those belonging to $C$, arriving at a valid \textit{Clause} sink node where the assignment is exactly $\neg C$.
\end{itemize}

The correctness of this branching program follows directly from the correctness of the Prover's strategy. It remains to bound the size of the program, which equals the total number of distinct partial assignments (including intermediate substates during block-wise queries and forgets) generated by this simulation. 

At any point, the Prover's memory consists of variables from at most $w$ blocks. There are $\binom{k}{w} \le k^w$ ways to choose which $w$ blocks are currently in memory. Since each block contains at most $\lceil \log_2 \max(n, m) \rceil$ variables, a memory state involves at most $w \lceil \log_2 \max(n, m) \rceil$ variables. Because variables can be actively queried, forgotten, or unassigned, the number of possible partial assignments to these specific variables is at most $3^{w \lceil \log_2 \max(n, m) \rceil}$. 

Since $k \le N \le \poly(n, m)$, the total number of distinct nodes in the branching program is bounded by
$$
k^w \cdot 3^{w \lceil \log_2 \max(n, m) \rceil} = \poly(n, m)^w.
$$
This concludes the proof.
\end{proof}




\end{document}